\documentclass[a4paper]{article}
\usepackage{amsmath,amssymb,amsthm,tikz,mleftright,orcidlink,CJKutf8}
\usepackage{hyperref}
\usepackage{microtype}
\usepackage[osf,varbb,slantedGreek]{newpx}
\usepackage[noabbrev]{cleveref}
\usepackage[british]{babel}
\hypersetup{pdftitle={Domain Walls and Dynamical Chern-Simons Levels in Adjusted Higher Gauge Theory},pdfauthor={Hyungrok Kim}}
\renewcommand\pi\piup
\renewcommand\delta\deltaup
\renewcommand\Omega\Omegaup
\newcommand\acton{\mathbin\vartriangleright}
\crefformat{section}{#2\S#1#3}
\Crefformat{section}{Section~#2#1#3}
\crefrangeformat{section}{\S\S#3#1#4--#5#2#6}
\Crefrangeformat{section}{Sections~#3#1#4--#5#2#6}
\crefmultiformat{section}{\S\S#2#1#3}{ and~#2#1#3}{, #2#1#3}{, and~#2#1#3}
\Crefmultiformat{section}{Sections~#2#1#3}{ and~#2#1#3}{, #2#1#3}{, and~#2#1#3}
\newtheorem{proposition}{Proposition}
\newtheorem{corollary}[proposition]{Corollary}

\begin{document}

\title{Domain Walls and Dynamical Chern--Simons Levels in Adjusted Higher Gauge Theory}
\author{Hyungrok Kim (\begin{CJK*}{UTF8}{bsmi}金炯錄\end{CJK*})\textsuperscript{\orcidlink{0000-0001-7909-4510}}}
\maketitle
\vspace{-2em}
\begin{center}
\normalsize{\itshape Research Centre for Mathematics and Theoretical Physics, Department of Physics, Astronomy, and Mathematics, University of Hertfordshire, Hatfield \textsc{al10 9ab}, U.K.}\\[1ex]
\href{mailto:h.kim2@herts.ac.uk}{\texttt{h.kim2@herts.ac.uk}}
\end{center}
\vskip1em

\begin{abstract}
We study domain walls in three-dimensional adjusted higher gauge theories. In three dimensions, the electric flux of a two-form potential is a quantised constant, which labels superselection sectors. We show that the adjustment turns this flux into a dynamical Chern--Simons level: a single theory contains Yang--Mills--Chern--Simons theories at an infinite series of levels as its sectors; the theta angle of the two-form potential selects the one of lowest energy. A charged wall is therefore both a Brown--Teitelboim membrane and a level-changing interface: the flux jumps by the charge and the level by the 't~Hooft anomaly of the worldsheet theory, so that the level can relax by bubble nucleation. We construct such worldsheet theories from the 2-group data. For the string 2-group of \(\operatorname{SU}(2)\) at level one, the walls with chiral fermions between consecutive levels are expected to carry consecutive unitary minimal models (plus a free boson). If the one-form gauge group is disconnected, the flux also determines the unbroken gauge group and the discrete part of the level; a level-changing wall can then end on a vortex. For instance, if \(\operatorname{SU}(2)\) is broken to its centre, the sectors alternate between the toric code and the double semion model although the two-form potential and the gauge field no longer interact locally. Further examples are the T-duality 2-group and a doubled string 2-group, whose walls separate discrete gauge theories of different order and Turaev--Viro theories, respectively. As a by-product, we show that a gauge 2-group with compact one-form gauge group admits an adjustment if and only if its connected part does and that the extension is essentially unique.
\end{abstract}

\tableofcontents

\section{Introduction and summary}\label{sec:intro}

\paragraph{Background.}
Domain walls in three-dimensional gauge theories offer a rich proving ground for various physical effects:
\begin{itemize}
    \item In the presence of a Kalb--Ramond field \(B\), the strings charged under \(B\) are domain walls. The field \(B\) has no local degrees of freedom, but its electric flux is a quantised constant that labels superselection sectors, or `universes', and that jumps across a wall by the charge of the latter, cf.~\cite{Brown:1988kg}.
    \item In the presence of a Chern--Simons theory with gauge group \(G\), the level can jump across a domain wall. By anomaly inflow \cite{Callan:1984sa}, the wall then carries degrees of freedom whose 't~Hooft anomaly equals the jump.
    \item In the presence of a discrete gauge group \(\Gamma\), a domain wall can separate theories with different Dijkgraaf--Witten twists \cite{Dijkgraaf:1989pz,Fuchs:2013gha}; a wall between two vacua that are related by a gauge transformation can end on a vortex \cite{Alford:1992yx}. More generally, a theory with a finite gauge 2-group decomposes into Dijkgraaf--Witten theories whose twists can differ \cite{Kapustin:2013uxa,Perez-Lona:2023llv}.
\end{itemize}
Adjusted higher gauge theory \cite{Samann:2019eei,Kim:2019owc,Rist:2022hci,Borsten:2024gox} offers a set-up in which these three ingredients interact. An adjusted gauge 2-group comes with both a two-form potential \(B\) and a one-form potential \(A\), which is non-Abelian in general and whose gauge group can have several connected components. These ingredients cannot be combined at will but must satisfy a collection of compatibility conditions.

The prototypical example is the string 2-group, for which \(B\) has the field strength \(H=\mathrm{d}B-\operatorname{CS}(A)\) of the Green--Schwarz mechanism \cite{Green:1984sg}, where \(\operatorname{CS}(A)\) is the Chern--Simons Lagrangian. One expects that the flux of \(B\) sets the Chern--Simons level of \(A\) and that the charged walls are interfaces across which this level changes. This paper works out this expectation for a general Lie 2-group with adjustment and derives the matching conditions across a charged wall.

\paragraph{Results.}
Let \(\mathcal G\) be a gauge Lie 2-group with an adjustment \cite{Borsten:2024gox}. Physically, its homotopy group \(\pi_0(\mathcal G)\) is the gauge group of the one-form potential that is visible at low energies; \(\pi_1(\mathcal G)\) is the Abelian group in which the surviving two-form potentials take values. Let \(\pi_0(\mathcal G)\) be compact, and let \(\bar B^a\), \(a\in\{1,\dotsc,r\}\), be the two-form potentials for the maximal torus \(\operatorname{U}(1)^r\) of \(\pi_1(\mathcal G)\). \Cref{ssec:levelforms,ssec:fluxsectors} show that a field redefinition brings their field strengths into the Green--Schwarz form
\begin{equation}\label{eq:intro_levelform}
 \bar H^a=\mathrm{d}\bar B^a-\operatorname{CS}_{P^a}(\bar A),
\end{equation}
where \(\bar A\) is the connection for \(\pi_0(\mathcal G)\) induced by \(A\). The \emph{level shifts} \(P^a\) of the 2-group are invariant symmetric bilinear forms on the Lie algebra of \(\pi_0(\mathcal G)\). The axioms of the 2-group and of the adjustment imply that they are quantised like Chern--Simons levels.

The Chern--Simons level then becomes dynamical. For connected \(\pi_0(\mathcal G)\), the electric fluxes \(n_a\) of the \(\bar B^a\) are integers that label superselection sectors; the sector \(n\) is a Yang--Mills--Chern--Simons theory for \(\bar A\) at the effective level
\begin{equation}\label{eq:intro_level}
 K(n)=K_0-n_aP^a,
\end{equation}
where the bare level \(K_0\) is the level of an explicit Chern--Simons term, cf.~\cref{ssec:fluxsectors}. The theta angles \(\theta_a\) of the two-form potentials select the sector of lowest energy and thus the topological phase. For the string 2-group of \(\operatorname{SU}(2)\) at level one with \(K_0=0\), for instance, this sector is the confining Yang--Mills theory for \(|\theta|<\pi\), whereas it flows to the Chern--Simons theory \(\operatorname{SU}(2)_{-1}\) for \(\pi<\theta<3\pi\).

A charged wall is both a Brown--Teitelboim membrane \cite{Brown:1988kg} and a level-changing interface. Let \(n^\pm\) and \(K^\pm\) be the fluxes and effective levels on the two sides of a wall of charge \(q\) whose worldsheet theory has a 't~Hooft anomaly \(\nu\) for \(\pi_0(\mathcal G)\). Then
\begin{equation}\label{eq:intro_matching}
 n^+-n^-=q\quad\text{and}\quad K^--K^+=\nu,
\end{equation}
cf.~\cref{ssec:walls}. The adjustment ties the two jumps together: gauge invariance requires \(\nu=q_aP^a\) for a minimally coupled wall, so that the wall charge fixes both. If the walls are dynamical, the effective level can relax by bubble nucleation. The sectors and the matching conditions are exact and follow from the connection forms and large gauge transformations alone. The infrared behaviour of the sectors and of the walls, by contrast, is a dynamical question, for which we combine anomaly matching with known results on interfaces at fixed levels to identify the natural candidates.

\Cref{ssec:worldvolume} constructs worldsheet theories from the 2-group data alone. The finite gauge transformation of the two-form potential, with the gauge parameter promoted to a field on the wall, yields for every wall charge a sigma model that is gauged by \(\bar A\) and whose Wess--Zumino term cancels the anomaly of the wall. Its target is \(\pi_0(\mathcal G)\) or its quotient by a closed subgroup to which the anomaly restricts trivially. If \(\pi_0(\mathcal G)\) is not simply connected, the Wess--Zumino term requires a multiplicative gerbe, which the 2-group and its adjustment provide.

If \(\pi_0(\mathcal G)\) is disconnected, cf.~\cref{sec:disconnected}, the group \(\pi_0(\mathcal G)/\pi_0(\mathcal G)_0\) of its connected components, where \(\pi_0(\mathcal G)_0\) is the identity component, can act on \(\pi_1(\mathcal G)\) and thus on the wall charges. As for finite 2-groups, the sectors are then labelled by orbits of fluxes, the gauge group of a sector is the stabiliser of its flux, and, through the Postnikov class of the 2-group, the flux also sets the discrete part that the effective level has for a disconnected gauge group \cite{Dijkgraaf:1989pz}. A transformation that does not preserve the effective level is not a global symmetry of the Chern--Simons theory at this level, but it can be gauged here because the two-form potentials compensate the change. A wall is then either an inter-sector wall, which separates different sectors and which can be gapped if it changes the effective level by torsion only, or an intra-sector wall, which separates gauge-equivalent fluxes of one sector. The latter can end on a vortex although the effective level changes across it; \cref{ssec:vortexend} gives a classical boundary condition for the worldsheet theories of \cref{ssec:worldvolume} there. Globally, the flux term of a sector is a Chern--Simons term for the stabiliser (\cref{prop:fluxterm}); the partition function is a sum over the orbits, cf.~\eqref{eq:globalpartition}. Consistency requires the theta angles \(\theta_a\) and the bare level \(K_0\) to be invariant under the connected components only up to shifts of the \(\theta_a\) by multiples of \(2\pi\), together with \(K_0\), cf.~\eqref{eq:shiftedparameters}. With such a shift, \(\pi_0(\mathcal G)\) acts affinely on the fluxes; it can happen that no sector retains the full gauge group, as for the doubled string 2-group \(\operatorname{String}_{(k,-k)}(G\times G)\) with even \(k\) at \(\theta=\pi\).

\Cref{sec:examples} illustrates our findings by three examples. For the string 2-group of \(\operatorname{SU}(2)\) at level one, walls with chiral fermions between consecutive effective levels are expected to carry the unitary minimal models together with a free boson, as known from interfaces at fixed levels: the Ising model between the levels \(1\) and \(2\), the tricritical Ising model between the levels \(2\) and \(3\), and so on. Here, they all appear in a single theory. If \(\operatorname{SU}(2)\) is broken to its centre, the two-form potential and the flat gauge field no longer interact locally, but the parity of the flux still decides between the toric code and the double semion model. For the T-duality 2-group, the sectors flow to discrete gauge theories whose order is set by the flux; the walls carry compact bosons, like the worldsheet of a string in a toroidal compactification. For a doubled version of the string 2-group, the sectors are non-chiral, the walls carry Wess--Zumino--Witten models, and the exchange of the two factors of the gauge group can be gauged although it reverses the effective levels. For \(\operatorname{SU}(2)\), the flux then sets the cosmological constant in the Chern--Simons formulation of Euclidean three-dimensional gravity.

As a by-product, \cref{app:assumptions} shows to what extent an adjustment for the connected part of a 2-group extends to the rest of it if \(\pi_0(\mathcal G)\) is disconnected. For compact \(\pi_0(\mathcal G)\), the 2-group admits an adjustment if and only if its connected part does; a given adjustment of the connected part extends precisely if the representation that it induces on the Lie algebra in which \(A\) takes values does. The extension is then unique up to field redefinitions of \(B\) once the extension of this representation is fixed, even if elements outside the identity component act non-trivially on \(\pi_1(\mathcal G)\). In particular, the level shifts are invariants of the gauge 2-group; little is lost by the assumptions that we make on the latter.

\paragraph{Relation to the literature.}
In the literature on interfaces, the Chern--Simons levels are fixed parameters. Here, they are dynamical: a single higher gauge theory contains the Chern--Simons theories at an infinite series of levels as superselection sectors, together with the walls between them. Aspects of this have been observed before. A constant three-form field strength is known to induce a Chern--Simons term through the Green--Schwarz modification of \(H\) \cite{Kaloper:1993fg}. In string-theoretic models of three-dimensional gravity, the Chern--Simons level is set by fluxes and jumps across wrapped branes \cite{Maloney:2007ud}. In holographic set-ups, the sum of the Chern--Simons levels of the dual gauge theory is a flux \cite{Gaiotto:2009mv}; D-branes act as domain walls across which the level jumps \cite{Fujita:2009kw}.

If \(\pi_0(\mathcal G)\) acts trivially on \(\pi_1(\mathcal G)\), the mathematical structures behind \eqref{eq:intro_levelform} are also known: the bilinear form associated with an adjustment was studied in \cite{LudewigWaldorf2025}, and the relation between adjusted connections and Chern--Simons 2-gerbes in \cite{Tellez-Dominguez:2023wwr,Waldorf2026}. The quantisation of the level shifts for connected \(\pi_1(\mathcal G)\) as well as the existence and uniqueness of adjustments for compact \(\pi_0(\mathcal G)\) then follow from \cite{Tellez-Dominguez:2023wwr}. We add the coupling to charged walls, an elementary proof of the quantisation, and the case of a non-trivial action. For the latter, we reduce the flux term of each sector to the central case of \cite{Waldorf2026} (\cref{app:global}). The relation between Chern--Simons levels and 2-groups is also discussed in \cite{Kang:2023uvm}. Finally, adjusted connections appear as background fields for continuous 2-group global symmetries \cite{Cordova:2018cvg,Benini:2018reh}; see \cite{Damia:2022seq} for three dimensions. The 't~Hooft anomaly of the strings charged under them was derived in four dimensions in \cite{Cordova:2018cvg}; see also \cite{Harder:2026csj}.

\paragraph{Outlook.}
There are several directions for future work. First, anomaly matching constrains but does not fully determine the infrared behaviour of the walls. It would be interesting to study the dynamics of the worldsheet theories coupled to the bulk gauge fields directly, at least for specific 2-groups and worldsheet theories.

Second, we expect similar phenomena to persist in other dimensions. In \(d\) dimensions, domain walls are charged under a \((d-1)\)-form potential \(B\), whose curvature can again be modified by Chern--Simons terms for the potentials of lower form degree. The flux of \(B\) should then shift the level of a topological field theory of these potentials; the charged walls should be level-changing interfaces that carry the corresponding anomaly. For one-form potentials, such terms only exist for odd \(d\), but with higher-form potentials, they exist for all \(d\geq3\). They are ubiquitous in type~II supergravity, where field strengths of both even and odd degree are modified in this way. On \(\mathrm{AdS}_5\times\mathbb S^5\), for instance, the five-form flux sets the level of a five-dimensional topological field theory of two-form potentials \cite{Witten:1998wy}; D3-branes provide the walls across which this level jumps. A general treatment would involve extending the global theory of adjustments to Lie \((d-1)\)-groups, which has so far only been done for \(d\leq4\) \cite{Gagliardo:2025oio,Borsten:2026dub}. Conversely, for \(d=2\), the walls are the worldlines of charged particles; the potentials of lower form degree are scalar fields. The gauge 2-group is then replaced by a gauge groupoid, for which the theory of adjusted connections is already available \cite{Fischer:2024vak}.

Third, it would be interesting to study supersymmetric versions of our set-up, whose walls could preserve part of the supersymmetry. This first requires a general formalism for supersymmetric adjusted higher gauge theories, which has so far only been developed in special cases \cite{Samann:2019eei}.

\paragraph{Organisation of this paper.}
\Cref{sec:review} briefly reviews adjusted higher gauge theory, charged domain walls, level-changing interfaces, and disconnected gauge groups.
\Cref{sec:levelchange} discusses how these ingredients interact and obtains the matching conditions across a domain wall in a three-dimensional adjusted higher gauge theory.
\Cref{sec:disconnected} extends this to disconnected gauge groups.
\Cref{sec:examples} illustrates the general discussion by three examples.
Longer proofs and derivations are relegated to \cref{app:adjustments,app:assumptions,app:global}.

\section{Review of background}\label{sec:review}
This section briefly reviews the relevant background, referring interested readers to the literature for details.
We work on an oriented three-dimensional spacetime \(M\) with a mostly plus Lorentzian metric and equipped with a volume form \(\operatorname{vol}_M\) (in particular, \(\star\operatorname{vol}_M=-1\)).

\subsection{Adjusted higher gauge theory}\label{ssec:adjusted}
A higher gauge theory contains, in addition to the ordinary one-form gauge potential \(A\), gauge potentials of higher form degrees (in this paper, since we are in three dimensions, we only have the two-form potential \(B\)); see e.g.~\cite{Baez:2010ya,Borsten:2024gox} for reviews.
Naïvely one would start from a Lie 2-group \(\mathcal G\) as the gauge group and construct the corresponding field strengths (a two-form \(F\) and a three-form \(H\)) from the data of the Lie 2-algebra of \(\mathcal G\).
This is fine in the Abelian case (i.e.\ \(p\)-form electrodynamics);
unfortunately, in the non-Abelian case, this approach generically leads to the problem known as \emph{fake flatness} \cite{Baez:2010ya,Samann:2019eei}, in which the field strength \(F\) must be constrained to vanish lest gauge symmetry fail.
The theory then becomes essentially Abelian \cite{Samann:2019eei,Kim:2019owc}.
The solution is to introduce additional data, called \emph{adjustments} \cite{Samann:2019eei,Kim:2019owc,Rist:2022hci,Borsten:2024gox,Tellez-Dominguez:2023wwr,LudewigWaldorf2025,Waldorf2026}, that encode additional terms that appear in the field strengths,
formalising the familiar fact from higher-dimensional supergravities that higher-form field strengths often have non-canonical forms.

A strict Lie 2-group is usefully encoded as a \emph{crossed module of Lie groups} \(\mathcal G=(H\xrightarrow{\mathsf{t}}G,\acton)\), which consists of a pair of Lie groups \(G\) and \(H\), a Lie-group homomorphism \(\mathsf{t}\colon H\to G\) between them, and an action \(\acton\) of \(G\) on \(H\) by automorphisms such that
\(\mathsf t\) is \(G\)-equivariant, viz.
\begin{subequations}\label{eq:crossedmodule}
\begin{equation}\label{eq:crossedmodule-equivariance}
    g\acton\mathsf{t}(h)=\mathsf{t}(g\acton h)
\end{equation}
(where on the left-hand side \(g\acton(-)=g(-)g^{-1}\) is the action of \(G\) on itself by conjugation)
and the two obvious actions of \(H\) on itself, namely by conjugation and by pullback of the \(G\)-action through \(\mathsf t\), agree:
\begin{equation}\label{eq:peiffer}
    h\acton h'=\mathsf{t}(h)\acton h',
\end{equation}
\end{subequations}
for all \(g\in G\) and \(h,h'\in H\), where again \(h\acton(-)=h(-)h^{-1}\) is the action of \(H\) on itself by conjugation.

For instance, the Abelian 2-group \(\mathcal G=(\operatorname U(1)\to1)\) describes an Abelian two-form \(B\), i.e.\ a Kalb--Ramond field \cite{Kalb:1974yc}; a Yang--Mills connection by itself corresponds to \(\mathcal G=(1\to G)\) for a gauge group \(G\).

The zeroth and first homotopy groups of a strict 2-group \(\mathcal G\) are, respectively,\footnote{We assume that \(\mathsf{t}(H)\) is a closed subgroup of \(G\), so that \(\pi_0(\mathcal G)\) is a Lie group.}
\begin{align}\label{eq:homotopy}
    \pi_0(\mathcal G)&\coloneqq G/\mathsf{t}(H),&
    \pi_1(\mathcal G)&\coloneqq\ker\mathsf{t}.
\end{align}
The Peiffer identity \eqref{eq:peiffer} implies that \(\pi_1(\mathcal G)\) is central in \(H\) and, in particular, Abelian; \(\pi_0(\mathcal G)\) acts on \(\pi_1(\mathcal G)\). Physically, \(\pi_0(\mathcal G)\) is the part of \(G\) that is not removed by the two-form gauge symmetry; \(\pi_1(\mathcal G)\) is the part of \(H\) that does not mix with \(G\). A crossed module is called \emph{central} if \(\pi_0(\mathcal G)\) acts trivially on \(\pi_1(\mathcal G)\).

We denote the Lie algebras of \(G\) and \(H\) as \(\mathfrak g\) and \(\mathfrak h\) respectively and the Lie 2-algebra of \(\mathcal G\) as \(\mathfrak G=(\mathfrak h\xrightarrow{\mathsf t}\mathfrak g)\). The Lie algebras of the homotopy groups are
\begin{align}\label{eq:homotopyalgebras}
    \pi_0(\mathfrak G)&\coloneqq\mathfrak{g}/\mathsf{t}(\mathfrak{h}),&
    \pi_1(\mathfrak G)&\coloneqq\ker\mleft(\mathsf{t}\colon\mathfrak{h}\to\mathfrak{g}\mright).
\end{align}
Up to equivalence of 2-groups, \(\mathcal{G}\) is characterised by \(\pi_0(\mathcal G)\), by \(\pi_1(\mathcal G)\) with its action of \(\pi_0(\mathcal G)\), and by a class in the smooth group cohomology \(\operatorname H^3(\pi_0(\mathcal G);\pi_1(\mathcal G))\), the \emph{Postnikov class}. For \(\pi_1(\mathcal G)=\operatorname{U}(1)\) with trivial action and compact \(\pi_0(\mathcal G)\), the Postnikov class is an element of the fourth singular cohomology \(\operatorname H^4(\mathrm B\pi_0(\mathcal G);\mathbb{Z})\) of the classifying space \(\mathrm B\pi_0(\mathcal G)\) and thus the same kind of datum as the level of a Chern--Simons theory with gauge group \(\pi_0(\mathcal G)\) \cite{Kang:2023uvm}.

\paragraph{Adjustments.}
As mentioned above, adjustments are additional data that encode physically appropriate field strengths for the gauge 2-group \(\mathcal G\). Concretely, an \emph{adjustment} \cite{Borsten:2024gox,Rist:2022hci} is a map \(\kappa\colon G\times\mathfrak{g}\to\mathfrak{h}\) that is linear in its second argument and satisfies
\begin{equation}\label{eq:adjustment}
\begin{aligned}
    \kappa(\mathsf{t}(h),v)&=h(v\acton h^{-1}),\\
    \kappa(g'g,v)&=g'\acton\kappa(g,v)+\kappa\mleft(g',gvg^{-1}-\mathsf{t}(\kappa(g,v))\mright)
\end{aligned}
\end{equation}
for all \(g,g'\in G\), \(h\in H\), and \(v\in\mathfrak{g}\).
An adjustment can exist only if the identity component of \(G\) acts trivially on \(\pi_1(\mathcal G)\) \cite[rem.~2.2]{LudewigWaldorf2025}.
The map \(\kappa\) can be linearised into a bilinear map \(\mathfrak g\otimes\mathfrak g\to\mathfrak h\), which by abuse of notation we also denote as \(\kappa\); this linearised \(\kappa\) then satisfies
\begin{subequations}
\begin{align}
    \kappa(\mathsf{t}(y),v)&=-v\acton y,\label{eq:app_linear1}\\
    \kappa([v,v'],v'')&=v\acton\kappa(v',v'')+\kappa(v,v'\acton_\kappa v'')\notag\\
    &\quad-v'\acton\kappa(v,v'')-\kappa(v',v\acton_\kappa v''),\label{eq:app_linear2}
\end{align}
\end{subequations}
for \(v,v',v''\in\mathfrak g\) and \(y\in\mathfrak h\), where \(v\acton_\kappa v'\coloneqq[v,v']-\mathsf{t}(\kappa(v,v'))\).

Given an adjustment \(\kappa\), the adjusted curvatures are
\begin{align}\label{eq:adjusted}
    F&\coloneqq\mathrm{d}A+\tfrac12[A,A]+\mathsf{t}(B),&
    H&\coloneqq\mathrm{d}B+A\acton B-\kappa(A,F).
\end{align}
On a local patch \(U\subset M\), the infinitesimal gauge transformations
\begin{align}
    \delta A&=\mathrm{d}\alpha+[A,\alpha]-\mathsf{t}(\Lambda),&
    \delta B&=\mathrm{d}\Lambda+A\acton\Lambda-\alpha\acton B+\kappa(\alpha,F)
\end{align}
are parametrised by \(\alpha\colon U\to\mathfrak g\) and \(\Lambda\in\Omega^1(U,\mathfrak h)\). Both curvatures are invariant under the transformations parametrised by \(\Lambda\). Under a finite gauge transformation with parameter \(a\colon U\to G\), which acts on the connection as
\begin{align}\label{eq:finitegauge}
    A&\mapsto a^{-1}Aa+a^{-1}\mathrm{d}a,&
    B&\mapsto a^{-1}\acton B-\kappa(a^{-1},F),
\end{align}
they transform covariantly:
\begin{align}\label{eq:curvaturetrafo}
    F&\mapsto a^{-1}\acton_\kappa F,&
    H&\mapsto a^{-1}\acton_\kappa H,
\end{align}
where by abuse of notation \(\acton_\kappa\) signifies both of the two \(G\)-representations on \(\mathfrak g\) and \(\mathfrak h\) given as
\begin{align}\label{eq:twoactions}
 g\acton_\kappa v&\coloneqq gvg^{-1}-\mathsf{t}(\kappa(g,v)),&
 g\acton_\kappa y&\coloneqq g\acton y-\kappa(g,\mathsf{t}(y))
\end{align}
respectively for \(g\in G\), \(v\in\mathfrak g\), and \(y\in\mathfrak h\); we use the same symbol for their linearisations, \(v\acton_\kappa v'=[v,v']-\mathsf{t}(\kappa(v,v'))\) and \(v\acton_\kappa y=v\acton y-\kappa(v,\mathsf{t}(y))\).
Both representations descend to \(\pi_0(\mathcal G)=G/\mathsf t(H)\).\footnote{The axioms \eqref{eq:adjustment} imply that \(\mathsf{t}\) is a morphism of \(G\)-representations from \((\mathfrak h,\acton_\kappa)\) to \((\mathfrak g,\acton_\kappa)\) and that the subgroup \(\mathsf{t}(H)\subset G\) acts trivially on both. On the quotient \(\pi_0(\mathfrak G)\) and on the subspace \(\pi_1(\mathfrak G)\) of \eqref{eq:homotopyalgebras}, the representations reduce to the adjoint action of \(\pi_0(\mathcal G)\) and to its action on the Lie algebra of \(\pi_1(\mathcal G)\), respectively.}

The prototypical example is the string 2-group \(\operatorname{String}_k(G)\) of a compact, simple, and simply connected Lie group \(G\), for which \(\pi_0(\mathcal G)=G\), \(\pi_1(\mathcal G)=\operatorname{U}(1)\), and the Postnikov class is \(k\in\operatorname H^4(\mathrm BG;\mathbb{Z})\cong\mathbb{Z}\) \cite{Baez:2005sn}.
Although the minimal model of the string 2-group is not a strict one (i.e.\ it is not a crossed module), adjustments can be usefully defined \cite{Samann:2019eei,Kim:2019owc}; one obtains for the adjusted field strengths and gauge transformations of a \(\mathfrak{g}\)-valued one-form \(A\) and an ordinary two-form \(B\)
\begin{equation}\label{eq:string}
\begin{aligned}
 F&=\mathrm{d}A+\tfrac12[A,A],&\qquad H&=\mathrm{d}B-k\operatorname{CS}(A),\\
 \delta A&=\mathrm{d}\alpha+[A,\alpha],&\delta B&=\mathrm{d}\Lambda+k\langle\alpha,\mathrm{d}A\rangle,
\end{aligned}
\end{equation}
where \(\operatorname{CS}(A)=\langle A,\mathrm{d}A\rangle+\tfrac13\langle A,[A,A]\rangle\) is the Chern--Simons form for a suitably normalised invariant inner product \(\langle-,-\rangle\) on \(\mathfrak{g}\). These are the formulas of the Green--Schwarz mechanism \cite{Green:1984sg}; mathematically, they describe string structures \cite{Sati:2009ic,Fiorenza:2010mh}. Note that \(H\) is gauge-invariant because \(\delta\operatorname{CS}(A)=\mathrm{d}\langle\alpha,\mathrm{d}A\rangle\).

\subsection{Charged domain walls}\label{ssec:twoforms}
We now review domain walls charged under an Abelian higher gauge theory (for which adjustments are not necessary), i.e.\ for \(\mathcal G=(\operatorname U(1)\to1)\), where we have a two-form potential \(B\) with curvature \(H=\mathrm dB\) such that the integral of \(H\) is quantised as \(\int_MH\in2\pi\mathbb Z\) if \(M\) is closed. The usual action
\begin{equation}\label{eq:secondorder}
 S[B]=-\frac{1}{2g^2}\int_MH\wedge\star H+\frac{\theta}{2\pi}\int_MH
\end{equation}
with coupling constant \(g\) and theta angle \(\theta\) can be usefully reformulated in a first-order form as
\begin{equation}\label{eq:firstorder}
 S[B,n]=\int_M\left(n\,\mathrm{d}B-\varepsilon(n)\operatorname{vol}_M\right)
\end{equation}
using an auxiliary scalar \(n\), where
\begin{equation}
    \varepsilon(n)\coloneqq\frac{g^2}{2}\left(n-\frac{\theta}{2\pi}\right)^2.
\end{equation}
Dualisation corresponds to integrating out \(B\), which now functions as a Lagrange multiplier imposing local constancy of \(n\). Charge quantisation of the zero-form field strength \(n\) requires \(n\in\mathbb Z\).\footnote{
    For instance, when \(M=\mathbb R\times S\) with compact space \(S\),
    the only gauge-invariant mode of \(B\) is \(\int_SB\in\mathbb R/(2\pi\mathbb Z)\),
    and then \(n\) is the corresponding conjugate momentum valued in \(\mathbb Z\).}
The sectors of the theory are thus labelled by the electric flux \(n\in\mathbb Z\) with
\begin{equation}\label{eq:fluxsector}
    H=g^2\left(n-\frac{\theta}{2\pi}\right)\operatorname{vol}_M.
\end{equation}
The energy density is then \(\varepsilon(n)\); a shift \(\theta\mapsto\theta+2\pi\) can be absorbed by the relabelling \(n\mapsto n+1\).\footnote{See \cite{Coleman:1976uz} and \cite{Brown:1988kg} for analogous discussions in two and four dimensions.}
A shift of \(B\) by a closed two-form is a two-form global symmetry \cite{Gaiotto:2014kfa} with charge \(n\).
In general, a \((d-1)\)-form global symmetry in \(d\) dimensions defines superselection sectors or universes \cite{Hellerman:2006zs,Sharpe:2022ene}; here, they are labelled by \(n\). (For Chern--Simons theories, such sectors also arise if a one-form symmetry that does not act effectively is gauged \cite{Pantev:2022pbf}.)

Consider a domain wall \(\Sigma\subset M\) charged under \(B\) with charge \(q\), which separates \(M\) into two regions \(M_-\) and \(M_+\) and which is oriented as the boundary of \(M_-\), so that the action becomes
\begin{equation}
    S'[B,n]=S[B,n]+q\int_\Sigma B,
\end{equation}
where \(S[B,n]\) is the first-order action \eqref{eq:firstorder}. The variational equation for \(B\) now means that \(n\), which is constant on the two regions separately, jumps across \(\Sigma\) by \(q\):
\begin{equation}\label{eq:fluxjump}
    n|_{M_+}=n|_{M_-}+q.
\end{equation}
The difference in energy density \(\varepsilon(n|_{M_+})-\varepsilon(n|_{M_-})\) between the two spacetime regions produces a pressure on the domain wall.
If the domain wall is dynamical (has finite tension), then a higher-energy sector is unstable and decays by nucleation of bubbles surrounded by a closed domain wall according to the Brown--Teitelboim mechanism \cite{Brown:1988kg}. For \(\theta=\pi\), however, the sectors \(n=0\) and \(n=1\) have the same energy density, so that a wall of unit charge can be static.

\subsection{Chern--Simons levels across domain walls}\label{ssec:interfaces}
We now review the opposite case, in which there is only a one-form gauge potential \(A\) with a compact gauge group \(G\), that is, \(\mathcal G=(1\to G)\). Let \(\mathfrak g\) be the Lie algebra of \(G\).

For an invariant symmetric bilinear form \(K\) on \(\mathfrak g\), which we call the \emph{level}, one can define the Chern--Simons form
\begin{equation}\label{eq:csform}
    \operatorname{CS}_K(A)\coloneqq K(A,\mathrm{d}A)+\tfrac13K(A,[A,A]).
\end{equation}
If we fix another invariant symmetric bilinear form \((-,-)\) on \(\mathfrak g\) (this time required to be positive-definite), then we may write down the Yang--Mills--Chern--Simons action
\begin{equation}\label{eq:YMCS}
    S[A]=-\frac{1}{2e^2}\int_M(F,\star F)+\int_M\operatorname{CS}_K(A),
\end{equation}
with coupling constant \(e\). If \(K\) is non-degenerate, \(A\) acquires a topological mass \cite{Deser:1981wh}, so that at low energies the theory reduces to pure Chern--Simons theory at level \(K\).

If \(M\) does not have a boundary, the Chern--Simons term \(\int_M\operatorname{CS}_K(A)\) is well-defined modulo \(2\pi\) only if \(K\) satisfies an integrality condition. Chern--Simons theories with gauge group \(G\) are classified by \(\operatorname H^4(\mathrm BG;\mathbb{Z})\) \cite{Dijkgraaf:1989pz}; assuming \(G\) connected, this class is determined by \(K\) subject to the quantisation condition
\begin{equation}\label{eq:levelcondition}
    K(\lambda,\lambda)\in2\pi\mathbb Z
\end{equation}
for any \(\lambda\in\mathfrak g\) such that \(\exp(\lambda)=1\in G\) \cite[thm.~6]{Henriques:2016ipo}.\footnote{Here and in the following, we consider bosonic Chern--Simons theories, which do not require a spin structure. On spin manifolds, weaker conditions suffice, such as odd diagonal entries of the \(K\)-matrix below.}

If \(M\) does have a boundary, then the Chern--Simons term is no longer gauge-invariant: under a gauge transformation \(\delta A=\mathrm{d}\alpha+[A,\alpha]\), we have
\begin{equation}\label{eq:csvariation}
    \delta_\alpha\operatorname{CS}_K(A)=\mathrm{d}K(\alpha,\mathrm{d}A),
\end{equation}
so that the gauge variation of \(\int\operatorname{CS}_K(A)\) picks up a boundary term \(\int_{\partial M}K(\alpha,\mathrm{d}A)\).
By anomaly inflow \cite{Callan:1984sa}, this variation must be cancelled by the 't~Hooft anomaly for degrees of freedom living on \(\partial M\):
\begin{equation}\label{eq:anomalyform}
 \delta_\alpha W[A]=-\int_{\partial M}\nu(\alpha,\mathrm{d}A),
\end{equation}
where \(W[A]\) is the effective action of the theory living on \(\partial M\) in the background field \(A\) and where the invariant symmetric bilinear form \(\nu\), which we also call the \emph{anomaly}, characterises the 't~Hooft anomaly; here, \(\nu=K\).

Instead of considering \(M\) with a boundary, we can as before consider a domain wall \(\Sigma\) dividing \(M\) into two regions \(M_+\) and \(M_-\), across which the Chern--Simons level jumps: if the levels on \(M_\pm\) are \(K^\pm\),
then the gauge variation of the Chern--Simons term is now \(\int_\Sigma(K^--K^+)(\alpha,\mathrm{d}A)\),
so that the worldsheet theory of the domain wall carries the anomaly \cite{Fujita:2016gmu}
\begin{equation}\label{eq:levelchange}
    \nu=K^--K^+.
\end{equation}
Interfaces of this type go back to \cite{Callan:1984sa}. Similarly, interfaces across which a theta angle jumps and which support Chern--Simons theories are familiar from four-dimensional gauge theories \cite{Gaiotto:2017yup,Hsin:2018vcg}.

When \(G\) is simple and simply connected, the level is a multiple \(K=k\langle-,-\rangle\) of the basic invariant metric \(\langle-,-\rangle\), which we normalise such that \(\langle\lambda,\lambda\rangle=2\pi\) for the shortest non-zero \(\lambda\in\mathfrak g\) with \(\exp(\lambda)=1\). For \(G=\operatorname{SU}(N)\), this is \(\langle x,y\rangle=-\tfrac{1}{4\pi}\operatorname{tr}(xy)\), so that \(\operatorname{CS}_K(A)=-\tfrac{k}{4\pi}\operatorname{tr}\mleft(A\wedge\mathrm{d}A+\tfrac23A\wedge A\wedge A\mright)\) is the usual Chern--Simons Lagrangian for an anti-Hermitian gauge field \(A\). The condition \eqref{eq:levelcondition} then amounts to \(k\in\mathbb{Z}\). We also call the integer \(k\) the level and denote the Chern--Simons theory by \(G_k\). For \(k>0\), its line operators are labelled by the integrable highest weights \(\lambda\) of the affine Lie algebra \(\hat{\mathfrak g}_k\) and carry spins \(h_\lambda(k)=C_2(\lambda)/\left(2(k+h^\vee)\right)\), where \(C_2(\lambda)\) is the quadratic Casimir invariant of \(\lambda\), normalised such that \(C_2=2h^\vee\) for the adjoint representation, and \(h^\vee\) is the dual Coxeter number of \(G\).
When the Chern--Simons theory is put on a manifold with boundary, edge modes live on the two-dimensional boundary \(\partial M\). In the infrared, if the left and right central charges of the resulting two-dimensional conformal field theory on \(\partial M\) are \(c_\mathrm L\) and \(c_\mathrm R\), then the difference \(c=c_\mathrm L-c_\mathrm R\) (the chiral central charge, or equivalently the gravitational anomaly of the boundary theory) is given for \(k>0\) by \cite{DiFrancesco:1997nk}
\begin{equation}\label{eq:centralcharge}
    c(k)=\frac{k\dim G}{k+h^\vee}.
\end{equation}
Since the theory at level \(-k\) is the orientation reversal of that at level \(k\), we have \(c(-k)=-c(k)\); the chiral central charge is thus strictly monotonic in the level.
For a torus \(G=\operatorname{U}(1)^m\) with gauge potentials \(a^I\) whose magnetic fluxes are quantised in units of \(2\pi\), we have \(\operatorname{CS}_K(a)=\tfrac{1}{4\pi}K_{IJ}a^I\wedge\mathrm{d}a^J\), where \(K_{IJ}=\tfrac1\pi K(\lambda_I,\lambda_J)\) for a basis \(\lambda_I\) of the lattice \(\ker(\exp)\). The condition \eqref{eq:levelcondition} then states that this \(K\)-matrix is integral with even diagonal entries. The simplest example that we shall encounter is \(\operatorname{U}(1)^2\) with \(K\)-matrix \(\ell(\begin{smallmatrix}0&1\\1&0\end{smallmatrix})\), which is the \(\mathbb{Z}_{|\ell|}\) gauge theory \cite[\S5]{Kapustin:2014gua}.

An interface between two topological field theories can be gapped only if their chiral central charges agree \cite{Kitaev:2005hzj}; for Chern--Simons theories, see e.g.~\cite{Fliss:2020cos}. Gapped interfaces are classified by algebraic data \cite{Fuchs:2012dt,Koppen:2021kry}. If the chiral central charges differ, the wall necessarily carries gapless chiral modes. For simple \(G\), this is the case for every jump of the level unless the difference is precisely compensated by the gravitational anomaly of the worldsheet theory,\footnote{When coupling to gravity, the gravitational anomaly of a chiral worldsheet theory must be cancelled by a jump in the coefficient of a gravitational Chern--Simons term across the wall, which we leave implicit. This jump contributes to the difference of the chiral central charges of the two sides.} which does not happen for the walls that we consider. For product groups and tori, by contrast, the level can be indefinite. The chiral central charges can then agree, the worldsheet theory can be non-chiral, and the wall may be gapped. Both cases occur in \cref{sec:examples}.

For a wall between \(G_k\) and \(G_{k+\nu}\) with \(k,\nu>0\) whose worldsheet theory contains currents forming \(\hat{\mathfrak g}_\nu\), the natural candidate for the chiral algebra of the gapless modes is the coset \cite{Goddard:1986ee}
\begin{equation}\label{eq:coset}
 \frac{\hat{\mathfrak g}_k\oplus\hat{\mathfrak g}_\nu}{\hat{\mathfrak g}_{k+\nu}},\quad c=c(k)+c(\nu)-c(k+\nu).
\end{equation}
Interfaces of this type were studied in detail in \cite{Gaiotto:2017euk,Gaiotto:2026qai,Kannagi:2026zhm}; see also \cite{Cordova:2025eim} for the analogous walls between a Chern--Simons theory and its Higgs phases. For \(\operatorname{SU}(2)\) and \(\nu=1\), the cosets \eqref{eq:coset} are the unitary minimal models. A line operator with weight \(\lambda\) can cross such a wall. Since its spin differs on the two sides, the crossing point carries an operator of the worldsheet theory of dimension \(h_\lambda(k)-h_\lambda(k+\nu)\), cf.~\cite{Cordova:2025eim}.

\paragraph{Worldsheet theories.}
For simply connected \(G\), a worldsheet theory with anomaly \(\nu\) can be constructed for every jump of the level by promoting the gauge parameter to a field on the wall. Let \(g\colon\Sigma\to G\) be a field that transforms as \(g\mapsto a^{-1}g\) under a finite gauge transformation \(A\mapsto a^{-1}Aa+a^{-1}\mathrm{d}a\), where we use matrix notation for \(G\). The dressed connection
\begin{equation}\label{eq:dressed}
 A^g\coloneqq g^{-1}Ag+g^{-1}\mathrm{d}g
\end{equation}
is then gauge-invariant. For an invariant symmetric bilinear form \(P\) on \(\mathfrak{g}\), we define
\begin{equation}\label{eq:WZterm}
 \Gamma_P[g,A]\coloneqq-\int_\Sigma P\mleft(\mathrm{d}g\,g^{-1},A\mright)-\frac16\int_YP\mleft(g^{-1}\mathrm{d}g,[g^{-1}\mathrm{d}g,g^{-1}\mathrm{d}g]\mright),
\end{equation}
where \(Y\) is a three-dimensional manifold with boundary \(\Sigma\) to which \(g\) has been extended. The second term is the Wess--Zumino term \cite{Witten:1983ar}, which is well-defined modulo \(2\pi\) if \(P\) satisfies \eqref{eq:levelcondition}; the first term is its minimal coupling to \(A\). If \(A\) extends to \(Y\) as well, this functional is the change of the Chern--Simons term under a finite gauge transformation \cite{Chu:1996fr},
\begin{equation}\label{eq:WZCS}
 \Gamma_P[g,A]=\int_Y\left(\operatorname{CS}_P(A^g)-\operatorname{CS}_P(A)\right),
\end{equation}
and it therefore has the gauge variation
\begin{equation}\label{eq:WZvariation}
 \delta_\alpha\Gamma_P[g,A]=-\int_\Sigma P(\alpha,\mathrm{d}A).
\end{equation}
Since \(A^{gh}=(A^g)^h\), it also satisfies the composition rule
\begin{equation}\label{eq:composition}
 \Gamma_P[gh,A]=\Gamma_P[g,A]+\Gamma_P[h,A^g],
\end{equation}
which is a gauged version of the Polyakov--Wiegmann identity \cite{Polyakov:1984et}. By \eqref{eq:WZvariation}, the worldsheet action
\begin{equation}\label{eq:wallaction}
 W_\Sigma[g;A]=-\frac{1}{2\lambda^2}\int_\Sigma\left(A^g,\star A^g\right)+\Gamma_\nu[g,A]
\end{equation}
has the anomaly \(\nu\), where \(\star\) is now the Hodge star of the induced metric on \(\Sigma\) and \(\lambda\) is a coupling constant. This is a principal chiral model with Wess--Zumino term in which only the left action of \(G\) on itself is gauged. It is non-chiral, so that it has no gravitational anomaly. For simple \(G\), it becomes the Wess--Zumino--Witten model at level \(|\nu|\) at the infrared fixed point of its coupling \cite{Witten:1983ar}, where the currents of one chirality couple to the gauge field and account for the anomaly, while those of the other chirality generate a global symmetry of the wall.

If \(P\) is indefinite, the target space can be reduced. Let \(L\subseteq G\) be a closed subgroup whose Lie algebra \(\mathfrak{l}\) is isotropic with respect to \(P\), i.e.\ \(P(\mathfrak{l},\mathfrak{l})=0\), and let \(\mathfrak{p}\) be a complement of \(\mathfrak{l}\) in \(\mathfrak{g}\) that is invariant under the adjoint action of \(L\). Then the functional
\begin{equation}\label{eq:reducedWZ}
 \Gamma_P[g,A]+\int_\Sigma P\mleft((A^g)_{\mathfrak{l}},(A^g)_{\mathfrak{p}}\mright),
\end{equation}
where the subscripts denote the components along \(\mathfrak{l}\) and \(\mathfrak{p}\), is invariant under \(g\mapsto gh\) for all maps \(h\colon\Sigma\to L\) that are connected to the identity; it has the same gauge variation \eqref{eq:WZvariation} \cite{Chu:1996fr}. Together with a kinetic term for \((A^g)_{\mathfrak{p}}\) only, it defines a gauged sigma model with target \(G/L\). The isotropy of \(\mathfrak{l}\) is the classical condition for gauging a subgroup in the presence of a Wess--Zumino term \cite{Hull:1989jk,Witten:1991mm,Figueroa-OFarrill:1994vwl}; here, it is the right action of \(L\) that is gauged, with the composite gauge field \((A^g)_{\mathfrak{l}}\). If \(L\) is not connected, the invariance under all of \(L\) is an additional condition: the anomaly of the wall, i.e.\ the element of \(\operatorname H^4(\mathrm BG;\mathbb{Z})\) that corresponds to \(P\), must vanish upon restriction to \(L\). For simple \(G\), a non-zero level is definite; \(L\) must then be discrete. For tori and product groups with indefinite levels, however, maximal isotropic subgroups exist.

The fields \(g\) are Stückelberg fields: if the gauge field is dynamical, we can locally choose the gauge \(g=1\), in which the Wess--Zumino term vanishes and \eqref{eq:wallaction} reduces to the mass term \(-\tfrac{1}{2\lambda^2}\int_\Sigma(A,\star A)\) for the gauge field on the wall. The gauge symmetry is thus broken on the wall, either completely or, for the reduced models, to the subgroup \(L\); the fields \(g\) are the gauge modes that become physical there. This is the same mechanism that gives rise to the edge modes of a Chern--Simons theory at a boundary \cite{Elitzur:1989nr}. In particular, such a wall need not be gapped.

\paragraph{Gauge groups that are not simply connected.}
If \(G\) is connected but not simply connected, the field \(g\) need not extend to a three-dimensional manifold; both \(g\) and the gauge transformations can wind around non-contractible cycles of \(\Sigma\). The Wess--Zumino term is then defined patchwise \cite{Gawedzki:1987ak} as the holonomy of a gerbe on \(G\), i.e.\ of a locally defined two-form potential on \(G\) whose field strength is the Wess--Zumino three-form. The composition rule \eqref{eq:composition}, which governs its behaviour under finite gauge transformations, holds only if this gerbe is \emph{multiplicative}, i.e.\ compatible with the product of \(G\) \cite{Carey:2004xt,Gawedzki:2009jj}. This does not restrict the walls further because the multiplicative gerbes are precisely those that arise from the levels in \(\operatorname H^4(\mathrm BG;\mathbb{Z})\) \cite{Carey:2004xt,Waldorf2010}.

For a torus, for instance, the Wess--Zumino three-form vanishes; \(\Gamma_P[g,A]=-\int_\Sigma P(\mathrm{d}g\,g^{-1},A)\) is merely the minimal coupling. The composition rule then holds modulo \(2\pi\) for all winding configurations if and only if \(P(\lambda,\mu)\in2\pi\mathbb{Z}\) for all \(\lambda,\mu\in\ker(\exp)\). This is stronger than \eqref{eq:levelcondition} and fails, for instance, for \(\operatorname{U}(1)^2\) with \(K\)-matrix \((\begin{smallmatrix}0&1\\1&0\end{smallmatrix})\). In general, \(P\) must be replaced, both here and in the Chern--Simons term, by a bilinear form that has the symmetric part \(P\) and is integral in this sense, cf.~\cite{Ganter:2014zoa}. In the example, this amounts to writing the Chern--Simons term as \(\tfrac{1}{2\pi}a^1\wedge\mathrm{d}a^2\).

\subsection{Domain walls for disconnected gauge groups}\label{ssec:discrete}
Finally, we review domain walls in the presence of discrete gauge symmetries. The basic case is a finite gauge group, i.e.\ Dijkgraaf--Witten theory \cite{Dijkgraaf:1989pz}; adding a two-form potential leads to a finite gauge 2-group \cite{Kapustin:2013uxa}. Adding a continuous part to either leads to a Chern--Simons theory with a disconnected gauge group and to a continuous two-form potential with gauged charge conjugation, respectively. All four cases are needed in \cref{sec:disconnected}.

\paragraph{Dijkgraaf--Witten theories.}
A Dijkgraaf--Witten theory is given by a finite gauge group \(\Gamma\) together with a twist \(\omega\in\operatorname H^3(\Gamma;\operatorname{U}(1))\cong\operatorname H^4(\mathrm B\Gamma;\mathbb{Z})\). The gauge field is a flat connection, i.e.\ a map \(A\colon M\to\mathrm B\Gamma\), with the action
\begin{equation}\label{eq:DWaction}
    \exp(\mathrm iS[A])=\exp\mleft(\mathrm i\int_MA^*\omega\mright),
\end{equation}
where we write \(\operatorname U(1)\cong\mathbb R/(2\pi\mathbb Z)\) additively. The twist is analogous to the level in Chern--Simons theories, which corresponds to a class in \(\operatorname H^4(\mathrm BG;\mathbb{Z})\).\footnote{For connected \(G\), \(\operatorname H^4(\mathrm BG;\mathbb{Z})\) lacks torsion. By Chern--Weil theory, the bilinear form \(K\) defines a class in \(\operatorname H^4(\mathrm BG;\mathbb{R})\), which lies in \(\operatorname H^4(\mathrm BG;\mathbb{Z})\subset\operatorname H^4(\mathrm BG;\mathbb{R})\) due to the quantisation condition \eqref{eq:levelcondition}.} For \(\Gamma=\mathbb{Z}_2\), where \(\operatorname H^3(\mathbb{Z}_2;\operatorname{U}(1))\cong\mathbb{Z}_2\), the zero class yields the toric code \cite{Kitaev:1997wr}; the non-zero class, the double semion model \cite{Levin:2004mi}.

Like the level, the twist can jump across a domain wall. By anomaly inflow, the worldsheet theory of a wall between the twists \(\omega^-\) and \(\omega^+\) has the 't~Hooft anomaly \(\omega^--\omega^+\in\operatorname H^3(\Gamma;\operatorname{U}(1))\) \cite{Kapustin:2014zva}, which is the analogue of \eqref{eq:levelchange}. Since the chiral central charge of Dijkgraaf--Witten theories vanishes, such a wall can always be gapped by breaking \(\Gamma\) on it to a subgroup on which the anomaly vanishes \cite{Fuchs:2013gha}.

If \(\Gamma\) spontaneously breaks to a subgroup \(\Gamma_0\), a different class of domain walls separates vacua labelled by \(\Gamma/\Gamma_0\). These walls can end and are therefore not topologically protected \cite{Alford:1992yx}: going around a vortex with holonomy \(g\in\Gamma\) transforms the vacuum by \(g\), so that a vortex with holonomy outside \(\Gamma_0\) is the end of a domain wall between two gauge-equivalent vacua.

\paragraph{Finite gauge 2-groups.}
For a finite gauge 2-group \(\mathcal G\) with Postnikov class \(\beta\), a gauge field \((A,B)\) consists of a flat connection \(A\) for \(\pi_0(\mathcal G)\) and a cochain \(B\in\operatorname C^2(M;\pi_1(\mathcal G))\) satisfying \(\delta_AB=A^*\beta\), where \(\delta_A\) is the coboundary operator twisted by \(A\). In three dimensions, the topological actions are \cite{Kapustin:2013uxa}
\begin{equation}\label{eq:twogroupaction}
    \exp(\mathrm iS[A,B])=\exp\mleft(\mathrm i\int_M\left(A^*\omega_0+A^*\theta\mathbin\smile B\right)\mright).
\end{equation}
The first term is a Dijkgraaf--Witten twist \(\omega_0\in\operatorname H^3(\pi_0(\mathcal G);\operatorname U(1))\cong\operatorname H^4(\mathrm B\pi_0(\mathcal G);\mathbb Z)\).\footnote{It is defined up to the images \(\rho(\beta)\) of the Postnikov class under the invariant characters \(\rho\) of \(\pi_1(\mathcal G)\) because \(\rho(A^*\beta)=\delta\rho(B)\) is exact.} The second term contains a discrete analogue \(\theta\in\operatorname H^1\mleft(\pi_0(\mathcal G);\hom(\pi_1(\mathcal G),\operatorname{U}(1))\mright)\) of a theta angle.\footnote{Gauge invariance requires \(\delta\omega_0=\theta\mathbin\smile\beta\). For non-trivial \(\theta\), \(\omega_0\) is thus a cochain that is not closed in general rather than a class, and \(\theta\mathbin\smile\beta\) must be exact.} If we impose \(\delta_AB=A^*\beta\) by a Lagrange multiplier \(\rho\) that takes values in the characters of \(\pi_1(\mathcal G)\), the action acquires the term \(\rho\mathbin\smile(\delta_AB-A^*\beta)\), which is the analogue of \(n\,\mathrm dB\) in \eqref{eq:firstorder}. Integrating out \(B\) then yields \cite{Kapustin:2013uxa} a topological sigma model whose target is \(\hom(\pi_1(\mathcal G),\operatorname{U}(1))\), coupled to a gauge theory for \(\pi_0(\mathcal G)\) with the twist \(\omega_0-\rho(\beta)\) at the character \(\rho\).\footnote{The Lagrange-multiplier term has the same sign as in \cite[\S7]{Kapustin:2013uxa}; the dual action is stated there with the opposite sign of \(\rho(\beta)\).} The theory thus decomposes into sectors (universes) \cite{Pantev:2022kpl,Perez-Lona:2023llv} that are labelled by the orbits of \(\pi_0(\mathcal G)\) on the characters. The sector of \(\rho\) is the Dijkgraaf--Witten theory for the stabiliser \(\operatorname{Stab}(\rho)\subseteq\pi_0(\mathcal G)\) of \(\rho\) with the twist
\begin{equation}\label{eq:universetwist}
    \omega(\rho)\coloneqq\omega_0-\rho(\beta)\in\operatorname H^3(\operatorname{Stab}(\rho);\operatorname U(1))\cong\operatorname H^4(\operatorname{BStab}(\rho);\mathbb Z),
\end{equation}
where \(\omega_0\) and \(\beta\) are restricted to \(\operatorname{Stab}(\rho)\). (In particular, if \(\pi_1(\mathcal G)=1\) as for an ordinary gauge group, there is only one sector, whose twist is the parameter \(\omega_0\).) For non-trivial \(\theta\), the characters transform by an affine action whose translation part represents \(\theta\) \cite[\S7]{Kapustin:2013uxa}; \(\operatorname{Stab}(\rho)\) is the stabiliser under it. No character is then invariant under all of \(\pi_0(\mathcal G)\), which is broken in every sector.

Both classes of domain walls also arise in the gauge theory of a finite 2-group. In either case, the wall is charged under \(B\): if its charge is the character \(\sigma\), then \(\rho\) jumps by \(\sigma\), cf.~\cite{Sharpe:2022ene}. By \eqref{eq:universetwist}, the twists on the two sides then satisfy
\begin{equation}\label{eq:matchtwist}
    \omega(\rho)-\omega(\rho+\sigma)=\sigma(\beta)\quad\text{on}\quad\operatorname{Stab}(\rho)\cap\operatorname{Stab}(\rho+\sigma).
\end{equation}
Accordingly, the Wilson surface of \(\sigma\) is not gauge-invariant if \(\sigma(\beta)\) is non-trivial \cite{Kapustin:2013uxa}; the wall then must carry degrees of freedom with the anomaly \(\sigma(\beta)\), cf.~\cite{Bartsch:2022ytj}.

If \(\rho\) and \(\rho+\sigma\) lie in different orbits, the wall separates different sectors; we call it an \emph{inter-sector wall}. If they lie in the same orbit, it separates gauge-equivalent characters within a single sector; we call it an \emph{intra-sector wall}. This is the case of spontaneous symmetry breaking discussed above, with \(\Gamma=\pi_0(\mathcal G)\) and \(\Gamma_0=\operatorname{Stab}(\rho)\): the characters in the orbit of \(\rho\) take the place of the vacua labelled by \(\Gamma/\Gamma_0\). Such walls can thus end on vortices.

\paragraph{Alice two-form theory.}
The two-form potential of \cref{ssec:twoforms} admits the charge conjugation \(B\mapsto-B\), which maps \(\theta\) to \(-\theta\) and \(n\) to \(-n\). It is a global symmetry for \(\theta=0\) and, because a shift of \(\theta\) by \(2\pi\) only relabels the fluxes, also for \(\theta=\pi\), where it acts as \(n\mapsto1-n\). Gauging it yields the (trivially adjusted) gauge 2-group \(\mathcal G=(\operatorname U(1)\xrightarrow0\mathbb Z_2)\). We call its gauge theory Alice two-form theory, by analogy with Alice electrodynamics \cite{Kiskis:1978ed,Schwarz:1982ec,Bucher:1991qhl}, i.e.\ \(\operatorname O(2)\) gauge theory, around whose vortices, the Alice strings, charges change sign. Here, \(\theta\) returns with the opposite sign around a loop with non-trivial holonomy. For \(\theta=\pi\), no flux is invariant. Charge conjugation is then broken in every sector, the degenerate sectors \(n=0\) and \(n=1\) are gauge-equivalent, and a vortex bounds a wall of odd charge. This is the analogue of the breaking of charge conjugation at \(\theta=\pi\) in two dimensions \cite{Coleman:1976uz}, \cite[app.~D]{Gaiotto:2017yup}, \cite[\S2]{Komargodski:2017dmc}. In general, the parameter of the theory is \(\theta\) modulo \(2\pi\). A symmetry must preserve it but may shift the representative \(\theta\) by a multiple of \(2\pi\), in which case it relabels the fluxes.

\paragraph{Chern--Simons theories with disconnected gauge groups.}
A disconnected compact gauge group \(G\) combines the features of connected and of finite groups. The Chern--Simons level is a class \(\mathsf k\in\operatorname H^4(\mathrm BG;\mathbb{Z})\) \cite{Dijkgraaf:1989pz}, which can now have a torsion part (contributing a topological phase like \eqref{eq:DWaction} to the action) and is not fully determined by the bilinear form \(K\). In the presence of a wall, the level jumps across it by the anomaly \(\nu\) of the worldsheet theory as in \eqref{eq:levelchange},
\begin{equation}\label{eq:classchange}
    \nu=\mathsf k^--\mathsf k^+\in\operatorname H^4(\mathrm BG;\mathbb{Z}).
\end{equation}
If the gauge group is reduced to a subgroup \(D\subset G\), as in a Higgs phase, the resulting theory's level is the original level's image under the restriction map \(\operatorname H^4(\mathrm BG;\mathbb{Z})\to\operatorname H^4(\mathrm BD;\mathbb{Z})\) \cite[eq.~(2.4)]{deWildPropitius:1996gt}.

\section{Level change for domain walls in adjusted higher gauge theory}\label{sec:levelchange}
We now consider the general case with both a two-form potential \(B\) and a one-form potential \(A\), for which one requires the formalism of adjusted higher gauge theory. That is, on a three-dimensional Lorentzian spacetime \(M\), consider adjusted connections \((A,B)\) on \(M\) for the gauge 2-group \(\mathcal{G}=(H\xrightarrow{\mathsf t}G,\acton)\) with adjustment \(\kappa\). Compared with the finite 2-groups of \cref{ssec:discrete}, the coupling through the Postnikov class must now be realised on connections with local degrees of freedom, which is what an adjustment achieves. We shall find that the characters \(\rho\) are replaced by the fluxes of the two-form potentials and the twists \(\omega(\rho)\) by effective levels.

\subsection{Wall charges and level shifts}\label{ssec:levelforms}
We first show that every component of \(B\) to which a wall can couple has a field strength of the Green--Schwarz form \eqref{eq:string}, with a level shift determined by the adjustment.
Since \(B\) takes values in \(\mathfrak h\), a wall \(\Sigma\) couples to it through a term \(\int_\Sigma\chi(B)\) for a linear functional \(\chi\in\mathfrak h^*\). We require \(\chi\) to be preserved by the gauge transformations,
\begin{equation}\label{eq:invariantcharge}
 \chi(g\acton_\kappa y)=\chi(y)
\end{equation}
for all \(g\in G\) and \(y\in\mathfrak{h}\), and call such a \(\chi\) a \emph{wall charge}.
By \eqref{eq:curvaturetrafo}, \(\chi(H)\) is then a gauge-invariant three-form.

Given a wall charge \(\chi\), the bilinear form \(\chi(\kappa(-,-))\colon\mathfrak g\otimes\mathfrak g\to\mathbb R\) satisfies the cocycle condition\footnote{Infinitesimally, \eqref{eq:invariantcharge} reduces to \(\chi(v\acton y)=\chi(\kappa(v,\mathsf{t}y))\). We apply \(\chi\) to \eqref{eq:app_linear2} and use this relation for the terms of the form \(\chi(v\acton\kappa(-,-))\). The terms quadratic in \(\kappa\) then cancel, yielding \eqref{eq:app_cocycle}.}
\begin{equation}\label{eq:app_cocycle}
    \chi(\kappa([v,v'],v''))=\chi(\kappa(v,[v',v'']))-\chi(\kappa(v',[v,v''])).
\end{equation}
Hence, if we decompose \(\chi(\kappa(-,-))\) into symmetric and antisymmetric parts as
\begin{equation}\label{eq:split}
    \chi\mleft(\kappa(-,-)\mright)\eqqcolon P_\chi(-,-)+\omega_\chi(-,-),
\end{equation}
then \(P_\chi\) is invariant under the adjoint action of \(\mathfrak{g}\) and vanishes whenever one of its arguments lies in \(\mathsf{t}(\mathfrak{h})\), so it descends to an invariant symmetric bilinear form on \(\pi_0(\mathfrak G)=\mathfrak g/\mathsf t(\mathfrak h)\).\footnote{The \(\mathfrak g\)-invariance of \(P_\chi\) is the symmetrisation of \eqref{eq:app_cocycle} between \(v'\) and \(v''\). Furthermore, \eqref{eq:app_linear1} and the invariance of \(\chi\) imply \(\chi(\kappa(\mathsf{t}(y),v))=-\chi(v\acton y)=-\chi(\kappa(v,\mathsf{t}(y)))\), so that \(P_\chi\) vanishes whenever one of its arguments lies in \(\mathsf{t}(\mathfrak{h})\).}
The invariant three-form \(\chi(H)\) can be written as\footnote{
By the invariance of \(\chi\), we have \(\chi(A\acton B)=\chi(\kappa(A,\mathsf{t}(B)))\), which cancels against the corresponding term in \(\chi(\kappa(A,F))\), and therefore \(\chi(H)=\mathrm{d}\chi(B)-\chi\mleft(\kappa(A,\mathrm{d}A+\tfrac12[A,A])\mright)\).
Now \(\omega_\chi(A,\mathrm{d}A)=-\tfrac12\mathrm{d}\omega_\chi(A,A)\), and \eqref{eq:app_cocycle}, evaluated on the components of the one-form \(A\) and antisymmetrised, implies \(\tfrac12\chi(\kappa(A,[A,A]))=\tfrac13P_\chi(A,[A,A])\). This yields \eqref{eq:levelform}. Because \(P_\chi\) is invariant and vanishes on \(\mathsf{t}(\mathfrak{h})\), the Chern--Simons form depends on \(A\) only through \(\bar A\).}
\begin{align}\label{eq:levelform}
    \chi(H)&=\mathrm d\bar B_\chi-\operatorname{CS}_{P_\chi}(\bar A),&
    \bar B_\chi&\coloneqq\chi(B)+\tfrac12\omega_\chi(A,A),
\end{align}
where \(\bar A\) denotes the image of the \(\mathfrak g\)-valued connection \(A\) in the quotient \(\pi_0(\mathfrak G)=\mathfrak g/\mathsf t(\mathfrak h)\), which is an ordinary connection for the group \(\pi_0(\mathcal G)\), and \(\operatorname{CS}\) was defined in \eqref{eq:csform}. The two-form \(\bar B_\chi\) transforms as\footnote{The terms involving \(\Lambda\) cancel between \(\delta\chi(B)\) and \(\tfrac12\delta\omega_\chi(A,A)\) except for \(\mathrm{d}\chi(\Lambda)\). For the terms involving \(\alpha\), one uses \(\omega_\chi([A,\alpha],A)=-\tfrac12\chi(\kappa(\alpha,[A,A]))\), which is again a consequence of \eqref{eq:app_cocycle}.}
\begin{equation}\label{eq:btrafo}
    \delta \bar B_\chi=\mathrm d\mleft(\chi(\Lambda)+\omega_\chi(\alpha,A)\mright)+P_\chi(\alpha,\mathrm dA).
\end{equation}
For each wall charge, the pair \((\bar A,\bar B_\chi)\) is an adjusted connection of the form \eqref{eq:string} for a string 2-group of \(\pi_0(\mathcal G)\) with the bilinear form \(P_\chi\) in place of \(k\langle-,-\rangle\).\footnote{Its Lie 2-algebra is the string Lie 2-algebra given by the 3-cocycle \(P_\chi([-,-],-)\) on \(\pi_0(\mathfrak G)\). For central \(\mathcal G\), the Lie 2-group itself is the pushforward of \(\mathcal G\) along a character of \(\pi_1(\mathcal G)\) with differential \(\chi\), which exists if \(\chi\) is quantised as in \eqref{eq:chargequantisation} below. We define the Wilson surface with \(\bar B_\chi\) instead of \(\chi(B)\); the two differ by the local term \(\tfrac12\int_\Sigma\omega_\chi(A,A)\).} We call \(P_\chi\) the \emph{level shift} of the wall charge \(\chi\).

\paragraph{Quantisation.}
The global structure of the gauge 2-group quantises the wall charges and level shifts. Let \(\pi_1(\mathcal G)_0\) be the identity component of \(\pi_1(\mathcal G)\), and let \(\Pi\coloneqq\ker\mleft(\exp\colon\pi_1(\mathfrak G)\to\pi_1(\mathcal G)\mright)\), so that \(\pi_1(\mathcal G)_0\cong\pi_1(\mathfrak G)/\Pi\).\footnote{The discrete subgroup \(\Pi\) is a lattice in the Lie algebra of the maximal torus of \(\pi_1(\mathcal G)\); if \(\pi_1(\mathcal G)_0\) is a torus, it is a lattice in \(\pi_1(\mathfrak G)\).}

First, consider the gauge transformations with \(\alpha=0\) and \(\Lambda\in\Omega^1(M,\pi_1(\mathfrak G))\). Since \(\mathsf{t}\) vanishes on \(\pi_1(\mathfrak G)\) and \(\mathfrak g\) acts trivially on \(\pi_1(\mathfrak G)\), cf.~\cref{ssec:adjusted}, these gauge transformations act as \(\delta A=0\) and \(\delta B=\mathrm{d}\Lambda\), i.e.\ \(B\) transforms as an Abelian two-form potential. Its large gauge transformations shift the integral of \(B\) over a closed surface by an element of \(\Pi\). Gauge invariance of the Wilson surface \(\exp(\mathrm{i}\int_\Sigma\chi(B))\) then requires
\begin{equation}\label{eq:chargequantisation}
 \chi(\Pi)\subset2\pi\mathbb{Z}.
\end{equation}
That is, \(\chi\) defines a character \(\exp(y)\mapsto\exp(\mathrm i\chi(y))\) of \(\pi_1(\mathcal G)_0\), as one expects of a wall charge.

Second, \eqref{eq:chargequantisation} implies that the level shifts are quantised as well,
\begin{equation}\label{eq:levelquantisation}
 P_\chi(\lambda,\lambda)\in2\pi\mathbb{Z}\quad\text{for all}\quad\lambda\in\pi_0(\mathfrak G)\quad\text{with}\quad\exp(\lambda)=1;
\end{equation}
see \cref{cor:quantisation}. For compact and connected \(\pi_0(\mathcal G)\), this is precisely the quantisation condition \eqref{eq:levelcondition} for the level of a Chern--Simons theory with gauge group \(\pi_0(\mathcal G)\).\footnote{For central crossed modules with connected \(\pi_1(\mathcal G)\), the condition \eqref{eq:levelquantisation} also follows from \cite[thm.~3.4]{Tellez-Dominguez:2023wwr}, which characterises the bilinear forms arising from multiplicative gerbes with connective structure.} If \(\pi_0(\mathcal G)\) is compact, the level shifts do not depend on the choice of the adjustment but only on the gauge 2-group.\footnote{The invariant form \(P_\chi\) is then determined by its values \(P_\chi(\lambda,\lambda)\) for \(\exp(\lambda)=1\), which by the proof of \cref{cor:quantisation} and the first axiom in \eqref{eq:adjustment} only depend on the crossed module and the wall charge. In fact, \(P_\chi\) represents the image under \(\chi\) of the Postnikov class of \(\mathcal G\) in real cohomology, cf.~\cite{Tellez-Dominguez:2023wwr,LudewigWaldorf2025,Waldorf2026}.}

\paragraph{Walls that can end.}
There is a class of wall charges whose level shift vanishes. Let \(\varphi\in\mathfrak{g}^*\) be invariant under \(\acton_\kappa\). Then \(\varphi(F)\) is a gauge-invariant two-form, \(\chi=\varphi\circ\mathsf{t}\) is a wall charge, and we have\footnote{To see this, note that \(\chi(g\acton_\kappa y)=\varphi(g\acton_\kappa\mathsf{t}(y))=\chi(y)\) and \(\chi(\kappa(v,w))=\varphi([v,w])-\varphi(v\acton_\kappa w)=\varphi([v,w])\), which is antisymmetric. Hence, \(P_\chi=0\) and \(\bar B_\chi=\varphi(\mathsf{t}(B))+\tfrac12\varphi([A,A])=\varphi(F)-\mathrm{d}\varphi(A)\), which is \eqref{eq:endable}.}
\begin{align}\label{eq:endable}
    P_{\varphi\circ\mathsf{t}}&=0,&
    \omega_{\varphi\circ\mathsf{t}}&=\varphi([-,-]),&
    \bar B_{\varphi\circ\mathsf{t}}&=\varphi(F)-\mathrm d\varphi(A).
\end{align}
A wall with such a charge can end: for a surface \(D\) with boundary, the combination
\begin{equation}
    \exp\mleft(\mathrm{i}\int_D\bar B_\chi+\mathrm{i}\int_{\partial D}\varphi(A)\mright)=\exp\mleft(\mathrm{i}\int_D\varphi(F)\mright)
\end{equation}
is gauge-invariant. Such walls are not topologically protected: a closed wall can be cut open along a Wilson line of charge \(\varphi\) and shrunk to nothing; since \(\chi(H)=\mathrm{d}\varphi(F)\) is exact, there is no conserved flux that distinguishes the two sides. Since \(\varphi\circ\mathsf{t}\) vanishes on \(\pi_1(\mathfrak G)\), a protected wall is distinguished by the restriction of its charge to \(\pi_1(\mathfrak G)\), i.e.\ by a character of \(\pi_1(\mathcal G)_0\). An extreme example is the crossed module \(\mathcal G=(G\xrightarrow{\operatorname{id}}G)\) with the adjustment \(\kappa(g,v)=gvg^{-1}-v\). Since \(\mathsf t\) is the identity, every wall charge is of the form \(\varphi\circ\mathsf t\), so that every wall can end and no flux is conserved. Physically, the gauge transformations parametrised by \(\Lambda\) shift \(A\) arbitrarily, so that \(A\) is a Stückelberg field. In the gauge \(A=0\), we have \(F=B\): a kinetic term for \(F\) is a mass term for \(B\), which screens its flux. The theory is thus trivial at low energies, as one expects because \(\mathcal G\) is equivalent to the trivial 2-group.

\subsection{Flux sectors and effective levels}\label{ssec:fluxsectors}

The electric fluxes of the two-form potentials set the Chern--Simons level: each flux sector is a Yang--Mills--Chern--Simons theory whose effective level depends linearly on the fluxes through the level shifts of \cref{ssec:levelforms}, cf.~\eqref{eq:fluxlevel}. The theta angles select the sector of lowest energy and thus its effective level. To show this, we make the gauge fields dynamical. The discussion so far applies to every crossed module of Lie groups with an adjustment. From now on, we assume that \(\pi_0(\mathcal G)\) is compact\footnote{For our purposes, this restriction is mild. A positive-definite kinetic term for \(\bar A\) requires the identity component of \(\pi_0(\mathcal G)\) to be the product of a compact group and a vector group \(\mathbb R^n\) \cite[lem.~7.5]{Milnor:1976pu}. Gauge theories with gauge group \(\mathbb R\) are subtle because the gauge group has infinite volume \cite{Perez-Lona:2025add}; they are conjectured to be incompatible with quantum gravity \cite{Harlow:2018tng}.} and (until \cref{sec:disconnected}) also that it is connected, so that it acts trivially on \(\pi_1(\mathcal G)\), cf.~\cref{ssec:adjusted}. We only consider the wall charges of the maximal torus \(\operatorname{U}(1)^r\) of \(\pi_1(\mathcal G)\) because the others do not affect the effective levels.\footnote{By the proof of \cref{cor:quantisation}, \(P_\chi=0\) if \(\chi(\Pi)=0\). For a wall charge along a non-compact direction of \(\pi_1(\mathcal G)\), \(\chi(H)=\mathrm{d}\bar B_\chi\) is thus the curvature of an Abelian two-form potential with gauge group \(\mathbb R\) that decouples from \(\bar A\). The characters of the group \(\pi_1(\mathcal G)/\pi_1(\mathcal G)_0\) of connected components of \(\pi_1(\mathcal G)\) label further superselection sectors, but these do not differ in their effective levels because \(\operatorname H^4(\mathrm B\pi_0(\mathcal G);\mathbb{Z})\) is torsion-free for connected \(\pi_0(\mathcal G)\).} We choose a splitting \(\pi_1(\mathcal G)_0\cong\operatorname{U}(1)^r\times\mathbb R^s\), a complement \(\mathfrak{m}\) of \(\pi_1(\mathfrak G)\cong\mathfrak{u}(1)^r\oplus\mathbb R^s\) in \(\mathfrak{h}\cong\mathfrak{u}(1)^r\oplus\mathbb R^s\oplus\mathfrak{m}\) that is invariant under \(\acton_\kappa\),\footnote{Such a complement exists: \(\acton_\kappa\) is a representation of the compact group \(\pi_0(\mathcal G)\) on \(\mathfrak h\) that preserves \(\pi_1(\mathfrak G)\); averaging a projection of \(\mathfrak h\) onto \(\pi_1(\mathfrak G)\) over \(\pi_0(\mathcal G)\) yields an invariant projection, whose kernel we take as \(\mathfrak m\).} and a basis \(\chi^a\), \(a\in\{1,\dotsc,r\}\), of the character lattice of \(\operatorname{U}(1)^r\), i.e.\ of the lattice of linear functionals on \(\mathfrak{u}(1)^r\) that satisfy \eqref{eq:chargequantisation}. We extend the \(\chi^a\) from \(\mathfrak{u}(1)^r\) to \(\mathfrak{h}\) by zero. They are then wall charges. We abbreviate
\begin{align}\label{eq:reducedfields}
 \bar B^a&\coloneqq \bar B_{\chi^a},&P^a&\coloneqq P_{\chi^a},&\bar H^a&\coloneqq\chi^a(H)=\mathrm{d}\bar B^a-\operatorname{CS}_{P^a}(\bar A).
\end{align}
A wall of charge \(q\in\mathbb{Z}^r\), i.e.\ with \(\chi=q_a\chi^a\), has the level shift \(q_aP^a\), which satisfies \eqref{eq:levelquantisation}. Large gauge transformations shift the integrals of the \(\bar B^a\) over closed surfaces by multiples of \(2\pi\) as in \cref{ssec:twoforms}.

The two-form potentials along the non-compact directions of \(\pi_1(\mathcal G)\) decouple. The remaining components of the connection are massive in any theory with a kinetic term for \(F\): the components of \(B\) along \(\mathfrak{m}\) enter \(F\) algebraically through \(\mathsf{t}(B)\) and combine with the components of \(A\) along \(\mathsf{t}(\mathfrak{h})\) in a Stückelberg mechanism. These fields carry no conserved flux, so we drop them. For the remaining fields \((\bar A,\bar B^a)\), we consider the action
\begin{equation}\label{eq:action}
    S[\bar A,\bar B,n]=\int_M\left(n_a\bar H^a-\varepsilon(n)\operatorname{vol}_M\right)-\frac{1}{2e^2}\int_M(\bar F,\star\bar F)+\int_M\operatorname{CS}_{K_0}(\bar A)
\end{equation}
with
\begin{equation}\label{eq:energy}
    \varepsilon(n)\coloneqq\tfrac12(g^2)^{ab}\left(n_a-\frac{\theta_a}{2\pi}\right)\left(n_b-\frac{\theta_b}{2\pi}\right).
\end{equation}
Here, the \(n_a\) are auxiliary scalar fields, \((g^2)^{ab}\) is a positive-definite matrix of couplings, the \(\theta_a\) are theta angles, \(\bar F=\mathrm{d}\bar A+\tfrac12[\bar A,\bar A]\), and \(K_0\) is a level for \(\pi_0(\mathcal G)\) satisfying \eqref{eq:levelcondition}, which we call the \emph{bare level}.
Integrating out \(n_a\) yields the evident generalisation of \eqref{eq:secondorder},
\begin{equation}\label{eq:actionsecondorder}
\begin{aligned}
 S[\bar A,\bar B]={}&-\tfrac12(g^{-2})_{ab}\int_M\bar H^a\wedge\star\bar H^b+\frac{\theta_a}{2\pi}\int_M\bar H^a\\
 &-\frac{1}{2e^2}\int_M(\bar F,\star\bar F)+\int_M\operatorname{CS}_{K_0}(\bar A).
\end{aligned}
\end{equation}

We now integrate out the two-form potentials \(\bar B^a\) instead. As in \cref{ssec:twoforms}, the Lagrange multipliers \(\bar B^a\) force the \(n_a\) to be constant integers. The difference from the Abelian case is the Chern--Simons term in \eqref{eq:reducedfields}: in the sector with fluxes \(n\in\mathbb{Z}^r\), the term \(n_a\bar H^a\) contributes \(-n_a\operatorname{CS}_{P^a}(\bar A)\) to the Lagrangian, and the action reduces to
\begin{equation}\label{eq:sectoraction}
 S_n[\bar A]=-\frac{1}{2e^2}\int_M(\bar F,\star\bar F)+\int_M\operatorname{CS}_{K(n)}(\bar A)-\int_M\varepsilon(n)\operatorname{vol}_M,
\end{equation}
where
\begin{equation}\label{eq:fluxlevel}
    K(n)\coloneqq K_0-n_aP^a.
\end{equation}
In the sector with fluxes \(n\), the one-form gauge theory is thus the Yang--Mills--Chern--Simons theory \eqref{eq:YMCS} at the level \(K(n)\), which we call the \emph{effective level} of the sector; the vacuum energy density is \(\varepsilon(n)\).\footnote{For the Kalb--Ramond field of string theory, it was observed in \cite{Kaloper:1993fg} that a constant three-form field strength in three dimensions classically induces a Chern--Simons term. The four-dimensional analogue of our situation is a three-form gauge field coupled to the instanton density, which modifies the sum over instanton sectors \cite{Seiberg:2010qd,Tanizaki:2019rbk}.} The full theory is the disjoint union of these theories over all \(n\in\mathbb{Z}^r\). For instance, its Euclidean partition function on a closed manifold \(M\) is
\begin{equation}\label{eq:partitionfunction}
 Z(M)=\sum_{n\in\mathbb{Z}^r}\exp\mleft(-\varepsilon(n)\operatorname{vol}(M)\mright)Z_{K(n)}(M),
\end{equation}
where \(Z_K(M)\) denotes the partition function of the theory \eqref{eq:YMCS}.

\begin{figure}[t]
\centering
\begin{tikzpicture}[font=\small,>=stealth,x=3.15cm,y=6.4cm]
 \draw[->] (-0.65,0) -- (2.82,0) node[right] {\(\theta\)};
 \draw[->] (-0.65,0) -- (-0.65,0.63) node[above] {\(\varepsilon/g^2\)};
 \foreach \x/\lab in {-0.5/{-\pi},0/{0},0.5/{\pi},1/{2\pi},1.5/{3\pi},2/{4\pi},2.5/{5\pi}}
  \draw (\x,0) -- (\x,-0.018) node[below] {\footnotesize\(\lab\)};
 \draw (-0.65,0.125) -- (-0.675,0.125) node[left] {\footnotesize\(\tfrac18\)};
 \draw[black!30] (-0.65,0.125) -- (2.7,0.125);
 \begin{scope}
  \clip (-0.63,0) rectangle (2.7,0.56);
  \foreach \n in {-1,0,1,2,3}
   \draw[black!50,densely dashed] plot[domain=-0.63:2.7,samples=140] (\x,{0.5*(\x-\n)*(\x-\n)});
  \foreach \n in {0,1,2}
   \draw[line width=1.2pt] plot[domain=\n-0.5:\n+0.5,samples=50] (\x,{0.5*(\x-\n)*(\x-\n)});
  \draw[line width=1.2pt] plot[domain=-0.63:-0.5,samples=10] (\x,{0.5*(\x+1)*(\x+1)});
  \draw[line width=1.2pt] plot[domain=2.5:2.7,samples=10] (\x,{0.5*(\x-3)*(\x-3)});
 \end{scope}
 \foreach \x in {-0.5,0.5,1.5,2.5} \fill (\x,0.125) circle (1.6pt);
 \node[align=center] at (0,0.235) {\(n=0\)\\\(K_0\)};
 \node[align=center] at (1,0.235) {\(n=1\)\\\(K_0-P\)};
 \node[align=center] at (2,0.235) {\(n=2\)\\\(K_0-2P\)};
\end{tikzpicture}
\caption{Energy densities \(\varepsilon(n)=\tfrac{g^2}{2}(n-\tfrac{\theta}{2\pi})^2\) of the flux sectors for a single two-form potential as functions of \(\theta\). Each sector is labelled by its flux \(n\) and by the effective level of its Chern--Simons theory. The solid line is the sector of lowest energy; the other branches are dashed. At the marked points \(\theta\in\pi+2\pi\mathbb{Z}\), two sectors whose effective levels differ by \(P\) are degenerate.}
\label{fig:sectors}
\end{figure}
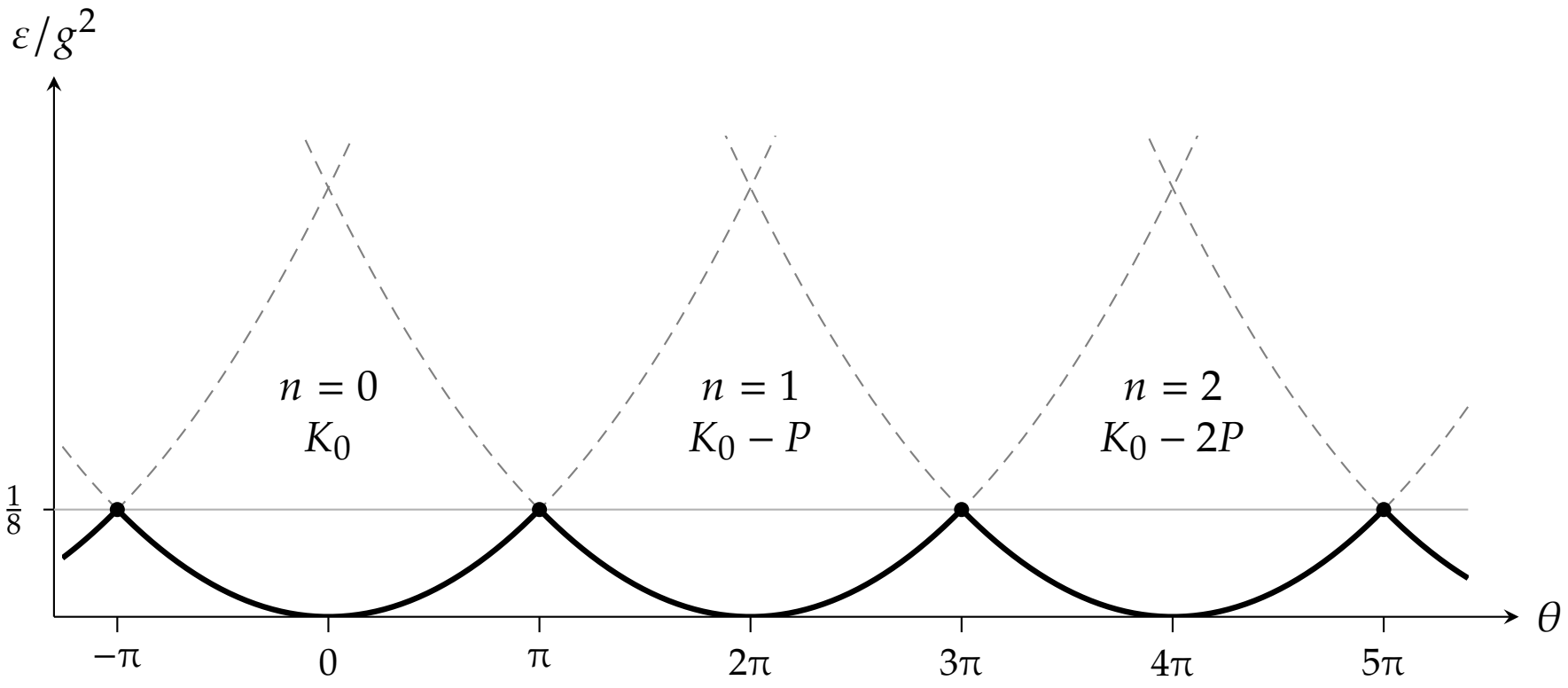

Several remarks are in order. First, the term \(\tfrac{\theta_a}{2\pi}\bar H^a\) in \eqref{eq:actionsecondorder} contains the Chern--Simons term \(-\tfrac{\theta_a}{2\pi}\operatorname{CS}_{P^a}(\bar A)\) with a coefficient that is not integral; it is rendered gauge-invariant by the accompanying \(\mathrm{d}\bar B^a\). Correspondingly, the parameters of the theory are subject to the identification
\begin{equation}\label{eq:periodicity}
    (\theta,K_0)\sim(\theta+2\pi m,K_0+m_aP^a)\quad\text{for}\quad m\in\mathbb Z^r,
\end{equation}
because the shift can be absorbed by the relabelling \(n\mapsto n+m\), which leaves both \(\varepsilon(n)\) and \(K(n)\) unchanged. The invariant combination \(K_0-\tfrac{\theta_a}{2\pi}P^a\) is therefore a real-valued level. The dynamics of the two-form potentials rounds it: the sector of lowest energy has the effective level \(K(n_*)\), where \(n_*\in\mathbb{Z}^r\) denotes the fluxes that minimise the energy density \eqref{eq:energy}. For \(r=1\), \(n_*\) is the integer closest to \(\theta/2\pi\).

Second, as the theta angles are varied, \(n_*\) jumps, and with it the effective level of the sector of lowest energy, cf.~\cref{fig:sectors}. For \(r=1\), this happens at \(\theta\in\pi+2\pi\mathbb{Z}\), where two sectors are degenerate. Whether the system can move from one sector to another depends on the existence of dynamical charged walls, to which we turn below.

Third, sectors whose fluxes differ by an element of the kernel of the map \(n\mapsto n_aP^a\) have the same effective level and differ only in their energy densities.

\subsection{Charged walls and matching conditions}\label{ssec:walls}
Across a charged wall, the flux jumps by the wall charge and the effective level by the anomaly of the worldsheet theory, cf.~\eqref{eq:matchflux} and \eqref{eq:matchlevel}. What is new compared with \cref{ssec:twoforms,ssec:interfaces} is that the two jumps are tied together: the Wilson surface is itself anomalous, so that a minimally coupled wall of charge \(q\) changes the effective level by \(q_aP^a\).

Let \(\Sigma\subset M\) be a wall as in \cref{ssec:twoforms}, separating \(M_-\) from \(M_+\) and oriented as the boundary of \(M_-\). The Wilson surface of charge \(q\in\mathbb{Z}^r\) is
\begin{equation}\label{eq:wilsonsurface}
    \mathcal{W}_q(\Sigma)=\exp\mleft(\mathrm{i}q_a\int_\Sigma\bar B^a\mright).
\end{equation}
By \eqref{eq:btrafo}, it is invariant under the transformations parametrised by \(\Lambda\) but not under those parametrised by \(\alpha\):
\begin{equation}\label{eq:wallanomaly}
    \delta_\alpha\mleft(q_a\int_\Sigma\bar B^a\mright)=q_a\int_\Sigma P^a(\alpha,\mathrm{d}\bar A).
\end{equation}
By comparison with \eqref{eq:anomalyform}, the bare Wilson surface behaves as a two-dimensional theory with a 't~Hooft anomaly \(-q_aP^a\) for \(\pi_0(\mathcal G)\).
This is the three-dimensional incarnation of the Green--Schwarz mechanism. In ten-dimensional supergravity, \(H=\mathrm{d}B-\operatorname{CS}(A)\) is the curvature of an adjusted connection for the string 2-group. The Green--Schwarz transformation of \(B\) \cite{Green:1984sg} is its gauge transformation; it compensates the anomaly of the chiral fermions on the worldsheet of the heterotic string \cite{Hull:1985jv}. Similarly, in four-dimensional theories with 2-group global symmetry, the strings charged under the two-form background field carry a 't~Hooft anomaly fixed by the 2-group \cite{Cordova:2018cvg,Harder:2026csj}.

As in \cref{ssec:interfaces}, the wall can carry a worldsheet theory with effective action \(W_\Sigma[\bar A]\) and anomaly \(\nu\); the bare level can take different values \(K_0^\pm\) on \(M_\pm\). The contribution \eqref{eq:wallanomaly} of the Wilson surface modifies the condition \eqref{eq:levelchange} to
\begin{equation}\label{eq:wallcondition}
 \nu=q_aP^a+K_0^--K_0^+.
\end{equation}

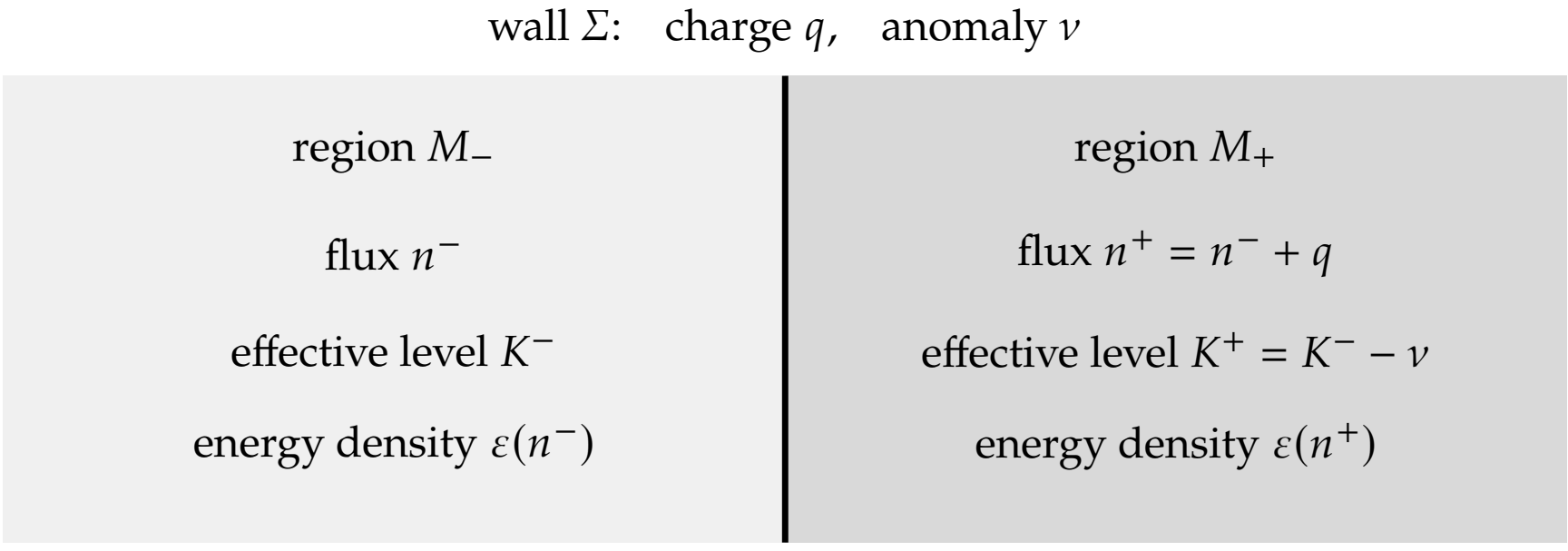
\begin{figure}[t]
\centering
\begin{tikzpicture}[font=\small,>=stealth]
 \fill[black!6] (-5.7,-1.7) rectangle (0,1.7);
 \fill[black!15] (0,-1.7) rectangle (5.7,1.7);
 \draw[line width=1.3pt] (0,-1.7) -- (0,1.7);
 \node[above] at (0,1.75) {wall \(\Sigma\):\quad charge \(q\),\quad anomaly \(\nu\)};
 \node at (-2.85,1.15) {region \(M_-\)};
 \node at (2.85,1.15) {region \(M_+\)};
 \node at (-2.85,0.4) {flux \(n^-\)};
 \node at (2.85,0.4) {flux \(n^+=n^-+q\)};
 \node at (-2.85,-0.3) {effective level \(K^-\)};
 \node at (2.85,-0.3) {effective level \(K^+=K^--\nu\)};
 \node at (-2.85,-1.0) {energy density \(\varepsilon(n^-)\)};
 \node at (2.85,-1.0) {energy density \(\varepsilon(n^+)\)};
\end{tikzpicture}
\caption{The matching conditions across a wall \(\Sigma\) of charge \(q\) whose worldsheet theory has the anomaly \(\nu\). The wall is oriented as the boundary of \(M_-\). For a minimal wall, \(\nu=q_aP^a\).}
\label{fig:wall}
\end{figure}

To find the jumps across such a wall, consider the action \eqref{eq:action} with bare levels \(K_0^\pm\) on \(M_\pm\), supplemented by the wall terms \(q_a\int_\Sigma\bar B^a+W_\Sigma[\bar A]\). Varying the \(\bar B^a\) as in \cref{ssec:twoforms}, we find that the fluxes are constant on either side of the wall, with values \(n^\pm\) on \(M_\pm\) and
\begin{equation}\label{eq:matchflux}
 n^+_a=n^-_a+q_a.
\end{equation}
By \eqref{eq:fluxlevel}, the effective levels on the two sides are \(K^\pm=K_0^\pm-n^\pm_aP^a\), and \eqref{eq:wallcondition} together with \eqref{eq:matchflux} implies
\begin{equation}\label{eq:matchlevel}
 K^--K^+=\nu.
\end{equation}
Equations \eqref{eq:matchflux} and \eqref{eq:matchlevel} are the matching conditions across the wall, cf.~\cref{fig:wall}. They no longer refer to the bare levels: the flux jumps by the charge of the wall and the effective level by the anomaly of its worldsheet theory, in agreement with \eqref{eq:levelchange}.

Two special cases deserve names. A \emph{minimal wall} has a uniform bare level, \(K_0^+=K_0^-\), and hence \(\nu=q_aP^a\): its worldsheet theory cancels the anomaly of the Wilson surface; both jumps are fixed by the wall charge. This is the natural situation if the walls are dynamical objects that are minimally coupled to the two-form potentials. A \emph{flux wall} carries no anomalous degrees of freedom, \(\nu=0\), and hence \(K_0^+-K_0^-=q_aP^a\): it changes the flux but not the effective level. Using \eqref{eq:reducedfields} and Stokes' theorem, we can write it as
\begin{equation}\label{eq:fluxwall}
 \exp\mleft(\mathrm{i}q_a\int_\Sigma\bar B^a-\mathrm{i}q_a\int_{M_-}\operatorname{CS}_{P^a}(\bar A)\mright)=\exp\mleft(\mathrm{i}q_a\int_{M_-}\bar H^a\mright),
\end{equation}
which is manifestly gauge-invariant. A flux wall amounts to a shift of the theta angles by \(2\pi q\) in the region \(M_-\); it is the direct analogue of the Brown--Teitelboim membranes \cite{Brown:1988kg}, which couple to the top-form field strength only. A minimal wall is the product of a flux wall and a level-changing interface of the one-form gauge theory of the type reviewed in \cref{ssec:interfaces}. The adjustment thus ties the two types of walls together: it prescribes the anomaly with which an object charged under the two-form potentials must be dressed.

The energy densities on the two sides of the wall differ by\footnote{The Yang--Mills--Chern--Simons theories at different levels also differ in their vacuum energy densities, which are of order \(e^6\). This shifts the values of the theta angles at which two sectors are degenerate, but it does not affect the discussion otherwise.}
\begin{equation}\label{eq:pressure}
 \varepsilon(n^+)-\varepsilon(n^-)=(g^2)^{ab}q_a\left(\bar n_b-\frac{\theta_b}{2\pi}\right),\quad\bar n\coloneqq\tfrac12(n^++n^-).
\end{equation}
The wall experiences the corresponding pressure. A planar wall is static if and only if the right-hand side of \eqref{eq:pressure} vanishes. For \(r=1\) and a wall of unit charge, this is the case for \(\theta=2\pi(n^-+\tfrac12)\), where the two adjacent sectors are degenerate, cf.~\cref{fig:sectors}. Chern--Simons theories whose effective levels differ by \(\nu\) then coexist. Away from these values, a region of higher energy density that is enclosed by a wall collapses. If the charged walls are dynamical, the sectors with \(n\neq n_*\) are metastable and decay via the Brown--Teitelboim mechanism \cite{Brown:1988kg}. Here, each nucleation event changes the effective level by \(\nu\), relaxing it towards \(K(n_*)\). If the charges of the dynamical walls generate only a sublattice \(Q\subset\mathbb Z^r\), nucleation preserves the class of the flux in \(\mathbb Z^r/Q\), cf.~\cite[\S2]{Komargodski:2020mxz} for charged particles in two dimensions. These classes still label superselection sectors; the effective level relaxes only within a class.

Below the mass gap of the gauge field, each side of the wall is described by the Chern--Simons theory at its effective level; the wall becomes an interface between two topological field theories, to which the discussion of interfaces in \cref{ssec:interfaces} applies. Here, however, the effective levels are not parameters but set by the fluxes: the flux on one side and the charge of a minimal wall determine which interface arises.

The matching conditions extend to junctions, i.e.\ to lines along which several walls meet. Since the fluxes are constant between the walls, the charges of the walls that meet at a junction, counted with the orientations that are induced by a small loop around it, must add up to zero. Because the level shift \(q_aP^a\) is linear in the wall charge, the effective levels of the regions between the walls are then automatically consistent; the anomalies of minimal walls add up to zero, so that no anomaly flows into the junction. What remains is the problem of joining the worldsheet theories along the junction, which is a question about these two-dimensional theories and not about the fluxes and effective levels: by the stacking identity \eqref{eq:stacking} below, for instance, two of the walls of \cref{ssec:worldvolume} with charges \(q\) and \(q'\) merge into a wall of charge \(q+q'\) together with a neutral sigma model; for walls with chiral currents at the levels \(\nu\) and \(\nu'\), the neutral sector contains the coset \((\hat{\mathfrak g}_\nu\oplus\hat{\mathfrak g}_{\nu'})/\hat{\mathfrak g}_{\nu+\nu'}\) \cite{Goddard:1986ee}. Junctions do not affect the flux--level relation \eqref{eq:fluxlevel}.

Finally, we comment on the case in which \((A,B)\) is not dynamical but a background field for a continuous 2-group global symmetry of a three-dimensional quantum field theory.\footnote{
    The one-form symmetry group \(\pi_1(\mathcal G)\) is Abelian, as required by the Eckmann--Hilton argument; the zero-form symmetry group \(\pi_0(\mathcal G)\) need not be.
} The condition \eqref{eq:wallcondition} then still applies, with the Chern--Simons terms now being contact terms: the strings that are charged under the symmetry either carry the 't~Hooft anomaly \(q_aP^a\), as in four dimensions \cite{Cordova:2018cvg}, or they are accompanied by a jump of the contact term.

\subsection{Worldsheet theories from the 2-group}\label{ssec:worldvolume}

The 2-group itself provides a worldsheet theory for every wall charge: the Wess--Zumino term of a minimal wall is the finite gauge transformation of the two-form potential, with the gauge parameter promoted to a field on the wall. In ordinary Chern--Simons theory, by contrast, the anomaly \(\nu\) of the model \eqref{eq:wallaction} is a parameter. The matching conditions only require a worldsheet theory with a prescribed anomaly, which is \(q_aP^a\) for a minimal wall. Chiral fermions provide such theories for particular groups and levels, cf.~\cref{ssec:string}. The model \eqref{eq:wallaction} with gauge group \(\pi_0(\mathcal G)\) and gauge field \(\bar A\), or its reduction to a smaller target if the level shift is indefinite, exists for all of them.

Explicitly, let \(g\) be a lift of the \(\pi_0(\mathcal G)\)-valued field on the wall to \(G\), let \((A^g,B^g)\) be the gauge transform \eqref{eq:finitegauge} of the connection with parameter \(g\), and let
\begin{equation}\label{eq:dressedsurface}
    \mathcal{W}_q[g]\coloneqq\exp\mleft(\mathrm{i}q_a\int_\Sigma\bar B^a_g\mright)
    \quad\text{with}\quad
    \bar B^a_g\coloneqq\chi^a(B^g)+\tfrac12\omega_{\chi^a}(A^g,A^g).
\end{equation}
That is, \(\bar B^a_g\) is the two-form \eqref{eq:levelform} for the transformed connection. Since gauge transformations compose by the second axiom in \eqref{eq:adjustment}, the pair \((A^g,B^g)\) is invariant under a gauge transformation with parameter \(a\) combined with \(g\mapsto a^{-1}g\), and so is the dressed Wilson surface \eqref{eq:dressedsurface}. The gauge invariance of \(\chi^a(H)\) and \eqref{eq:levelform} imply that
\begin{equation}\label{eq:dressedWZ}
    \mathrm{d}\mleft(\bar B^a_g-\bar B^a\mright)=\operatorname{CS}_{P^a}(\bar A^g)-\operatorname{CS}_{P^a}(\bar A).
\end{equation}
By \eqref{eq:WZCS}, we have
\begin{equation}\label{eq:dressedwall}
 \mathcal{W}_q[g]=\exp\mleft(\mathrm{i}q_a\int_\Sigma\bar B^a+\mathrm{i}q_a\Gamma_{P^a}[g,\bar A]\mright)
\end{equation}
if the field on the wall extends to a three-dimensional manifold as in \eqref{eq:WZterm}. The dressed Wilson surface thus consists of the Wilson surface \eqref{eq:wilsonsurface} and the gauged Wess--Zumino term, whose anomaly \(q_aP^a\) cancels that of the former. Together with a kinetic term for \(\bar A^g\), it describes a minimal wall. Finally, two lifts differ by \(g\mapsto g\mathsf{t}(h)\) for some \(h\) with values in \(H\), which may exist only patchwise; \(\bar B^a_g\) then changes by a closed form with periods in \(2\pi\mathbb Z\).\footnote{Since gauge transformations compose, this change of the lift is a gauge transformation of \((A^g,B^g)\) with parameter \(\mathsf{t}(h)\). By \eqref{eq:crossedmodule} and the first axiom in \eqref{eq:adjustment}, such a transformation acts on a connection \((A,B)\) as \(A\mapsto A+\mathsf{t}(\lambda)\) and \(B\mapsto h^{-1}Bh-h^{-1}(F\acton h)\) with \(\lambda\coloneqq h^{-1}(\mathrm{d}h+A\acton h)\). A direct computation using the invariance of \(\chi\) then yields \(\bar B_\chi\mapsto\bar B_\chi-\mathrm{d}\chi(\lambda)\), which is \eqref{eq:btrafo} with \(\alpha=0\) and \(\Lambda=-\lambda\). If \(h\) exists only patchwise, it is determined up to functions with values in \(\pi_1(\mathcal G)\); by \eqref{eq:chargequantisation}, \(\chi^a(\lambda)\) is then a connection on a principal \(\operatorname U(1)\)-bundle.} Hence, \eqref{eq:dressedsurface} only depends on the image of \(g\) in \(\pi_0(\mathcal G)\).

The worldsheet theories behave as expected under the stacking of walls. For two coincident minimal walls with charges \(q\) and \(q'\) and worldsheet fields \(g\) and \(g'\), the composition rule \eqref{eq:composition} yields
\begin{equation}\label{eq:stacking}
 q_a\Gamma_{P^a}[g,\bar A]+q'_a\Gamma_{P^a}[g',\bar A]=(q+q')_a\Gamma_{P^a}[g,\bar A]+q'_a\Gamma_{P^a}\mleft[g^{-1}g',\bar A^g\mright]
\end{equation}
modulo \(2\pi\). The first term on the right-hand side is the Wess--Zumino term of a minimal wall of charge \(q+q'\); the second term involves only the gauge-invariant combinations \(g^{-1}g'\) and \(\bar A^g\). The stack is thus a wall of charge \(q+q'\) together with a neutral sigma model.

If \(\pi_0(\mathcal G)\) is not simply connected, the multiplicative gerbe that the Wess--Zumino term requires, cf.~\cref{ssec:interfaces}, is already part of the data: for every wall charge, it is defined by the 2-group; the adjustment provides its connection \cite{Tellez-Dominguez:2023wwr}. Concretely, the dressed Wilson surface \eqref{eq:dressedsurface} does not refer to an extension of \(g\). If the field on the wall does not admit a global lift to \(G\), \eqref{eq:dressedsurface} is defined patchwise in the same way as the Wilson surface \eqref{eq:wilsonsurface} itself; it is well-defined because the wall charges are quantised. Globally, the field on the wall is a section \(s\) over \(\Sigma\) of the principal \(\pi_0(\mathcal G)\)-bundle \(\mathcal P\) on which \(\bar A\) is a connection. It reduces the adjusted connection over \(\Sigma\) to a gerbe with connection for \(\pi_1(\mathcal G)\), whose local two-forms are the \(\bar B^a_g\). The dressed Wilson surface, which we then denote by \(\mathcal W_q[s]\), is the surface holonomy of this gerbe for the character \(q\). A change of section \(s\mapsto su\) by a function \(u\) on \(\Sigma\) with values in \(\pi_0(\mathcal G)\) multiplies it by the gauged Wess--Zumino term of \(u\) for the connection \(\bar A^s\) in the trivialisation \(s\); this is the factor in \eqref{eq:dressedwall} if \(u\) extends to a three-dimensional manifold. The worldsheet theory, its reductions to smaller targets, and the stacking identity \eqref{eq:stacking} are thus available for all compact groups \(\pi_0(\mathcal G)\). In the T-duality example of \cref{ssec:TD}, for instance, the adjustment itself is the integral bilinear form of \cref{ssec:interfaces}: the dressed Wilson surface contains the minimal coupling through \(\chi(\kappa(-,-))\), which is integral by \cref{prop:commutator}, whereas its symmetric part \(P_\chi\) is not for walls of odd charge.

A reduction to the target \(\pi_0(\mathcal G)/L\) exists if and, by anomaly matching, only if the class in \(\operatorname H^4(\mathrm B\pi_0(\mathcal G);\mathbb Z)\) that corresponds to the level shift \(q_aP^a\) vanishes upon restriction to the subgroup \(L\); its Wess--Zumino term is then unique up to theta angles and discrete torsion for \(L\) (\cref{prop:reduced}). For the converse, let the gauge field be reduced to \(L\). The base point of \(\pi_0(\mathcal G)/L\) then defines a configuration of the field on the wall, on which the reduced Wess--Zumino term is a local functional of the gauge field alone. Such a functional cannot cancel a non-trivial anomaly of the Wilson surface for \(L\). This is the two-dimensional case of the matching of anomalies by sigma models on coset spaces \cite{Yonekura:2020upo}; \(L\) is the gauge group that remains unbroken on the wall.

\section{Disconnected gauge groups}\label{sec:disconnected}

\Crefrange{ssec:fluxsectors}{ssec:worldvolume} assume that \(\pi_0(\mathcal G)\) is connected and only consider the wall charges of the maximal torus of \(\pi_1(\mathcal G)\). In non-simply-connected spacetimes or in the presence of vortices, disconnected gauge 2-groups become relevant: we now allow \(\pi_0(\mathcal G)\) and \(\pi_1(\mathcal G)\) to be disconnected (e.g.\ after gauging a discrete symmetry or in a Higgs phase) and, for simplicity, take \(\pi_1(\mathcal G)\) to be compact.\footnote{A suitable adjustment of the connected part of \(\mathcal G\), i.e.\ of its restriction to the preimage in \(G\) of the identity component of \(\pi_0(\mathcal G)\), extends essentially uniquely to all of \(\mathcal G\); see \cref{app:existence}. We choose the splitting of \(\mathfrak h\) in \cref{ssec:fluxsectors} to be invariant under all of \(\pi_0(\mathcal G)\), so that wall charges transform like characters of \(\pi_1(\mathcal G)\).} From now on, a wall charge need only be invariant under the connected part of \(\mathcal G\); the results of \cref{ssec:levelforms} use only the infinitesimal form of \eqref{eq:invariantcharge} and carry over. It is now a consistency requirement that the theta angles \(\theta_a\) and the bare level \(K_0\) be invariant under the group \(\pi_0(\mathcal G)/\pi_0(\mathcal G)_0\) of connected components up to the identification \eqref{eq:periodicity}, namely
\begin{align}\label{eq:shiftedparameters}
    \theta_a-(d\acton\theta)_a&=2\pi \tau(d)_a,&
    K_0-d\acton K_0&=\tau(d)_aP^a
\end{align}
for \([d]\in\pi_0(\mathcal G)/\pi_0(\mathcal G)_0\) with an arbitrary representative \(d\in\pi_0(\mathcal G)\), where \(d\) acts on \(\theta\) and on the characters of \(\pi_1(\mathcal G)\) as on a wall charge, cf.~\cref{ssec:components}, and on \(K_0\) by the adjoint action, \((d\acton K_0)(x,y)\coloneqq K_0(d^{-1}xd,d^{-1}yd)\), and where \(\tau\) is a cocycle of characters of \(\pi_1(\mathcal G)\), i.e.\ \(\tau(dd')=\tau(d)+d\acton \tau(d')\). The first relation determines \(\tau(d)\) on the identity component of \(\pi_1(\mathcal G)\). Its extension to \(\pi_1(\mathcal G)\) is an additional datum, which must again be a cocycle and need not exist. We set \(\tau=0\) in \crefrange{ssec:components}{ssec:vortexend} for simplicity; \cref{ssec:shifted} treats the general case.

\subsection{Wall charges, sectors, and effective levels}\label{ssec:components}

Compared with \cref{ssec:fluxsectors}, three things change.
\begin{itemize}
    \item Wall charges and fluxes are characters of \(\pi_1(\mathcal G)\), on which \(\pi_0(\mathcal G)\) acts. The integers \(q_a\) are the charges under the \(\bar B^a\) and determine a character \(q\) on the identity component of \(\pi_1(\mathcal G)\). We denote the induced action of \(d\in\pi_0(\mathcal G)\) on the characters by \(q\mapsto d\acton q\) and the stabiliser of \(q\) by \(\operatorname{Stab}(q)\subseteq\pi_0(\mathcal G)\).\footnote{Explicitly, \(q(\exp(y))=q_a\chi^a(y)\) for \(y\in\pi_1(\mathfrak G)\) and \(d\acton q=q\circ(d^{-1}\acton)\). The action factors through the finite group \(\pi_0(\mathcal G)/\pi_0(\mathcal G)_0\) of connected components of \(\pi_0(\mathcal G)\).}
    \item A sector is labelled by an orbit of fluxes; its gauge group is the stabiliser of the flux. Locally, the action is still \eqref{eq:action}, together with a discrete two-form potential valued in \(\pi_1(\mathcal G)/\pi_1(\mathcal G)_0\). Around a non-contractible loop, however, \(\bar B^a\) and \(n\) can return transformed by an element of \(\pi_0(\mathcal G)\).\footnote{That is, they take values in flat bundles that are associated with the principal \(\pi_0(\mathcal G)\)-bundle of \(\bar A\).} Integrating out the two-form potentials as in \eqref{eq:sectoraction} and \cref{ssec:discrete} then forces \(n\) to be covariantly constant, which reduces the gauge group to \(\operatorname{Stab}(n)\). Note that, if \(\pi_1(\mathcal G)\) is disconnected, several fluxes share the same integers \(n_a\); the corresponding sectors have the same energy density but can differ in their gauge groups and topological orders.
    \item The effective level of a sector is a class in \(\operatorname H^4(\operatorname{BStab}(n);\mathbb Z)\), whose torsion part is not determined by the bilinear form \(K(n)\). The flux--level relation \eqref{eq:fluxlevel} generalises to
    \begin{equation}\label{eq:torsionlevels}
        \mathsf k(n)=\mathsf k_0-n(\beta)\in\operatorname H^4(\operatorname{BStab}(n);\mathbb Z),
    \end{equation}
    where the bare level \(\mathsf k_0\in\operatorname H^4(\mathrm B\pi_0(\mathcal G);\mathbb Z)\) is the class of the Chern--Simons term in \eqref{eq:action} and \(n(\beta)\) is the image of the Postnikov class \(\beta\) of \(\mathcal G\) under the character \(n\), both restricted to \(\operatorname{Stab}(n)\). For a finite 2-group, this is \eqref{eq:universetwist}.
\end{itemize}
We now derive this relation. The action of a sector is \eqref{eq:sectoraction}, but its effective level is now a class \(\mathsf k(n)\in\operatorname H^4(\operatorname{BStab}(n);\mathbb Z)\) that refines the bilinear form \(K(n)\), i.e.\ whose image in real cohomology is represented by \(K(n)\). The effective level depends on the flux through the term \(n_a\bar H^a=n_a(\mathrm d\bar B^a-\operatorname{CS}_{P^a}(\bar A))\) in \eqref{eq:action}. This term is the analogue of \(\rho\mathbin\smile(\delta_AB-A^*\beta)\) in \cref{ssec:discrete}, with the Chern--Simons forms \(\operatorname{CS}_{P^a}(\bar A)\) in place of \(A^*\beta\). Accordingly, the level shift \(q_aP^a\) of a wall charge is refined by the Postnikov class \(\beta\) of \(\mathcal G\). Since the character \(q\colon\pi_1(\mathcal G)\to\operatorname U(1)\) is invariant under \(\operatorname{Stab}(q)\), it maps \(\beta\), restricted from \(\pi_0(\mathcal G)\) to \(\operatorname{Stab}(q)\), to a class
\begin{equation}\label{eq:chargeclass}
    q(\beta)\in\operatorname H^3(\operatorname{Stab}(q);\operatorname U(1))\cong\operatorname H^4(\operatorname{BStab}(q);\mathbb Z),
\end{equation}
whose image in real cohomology is represented by \(q_aP^a\). For the gauge group \(\operatorname{Stab}(q)\), the term \(q_a\bar H^a\) is the Chern--Simons term of the class \(-q(\beta)\), including its torsion part; see \cref{prop:fluxterm}, which holds under the assumption on the adjustment that is stated in \cref{app:global}. As in \eqref{eq:fluxlevel}, the sector with flux \(n\) thus has the effective level \eqref{eq:torsionlevels}. The flux thus sets the discrete part of the effective level as well. The torsion part of \(\mathsf k_0\) is an additional parameter, like the twist \(\omega_0\) in \eqref{eq:twogroupaction}.\footnote{This torsion part is defined up to \(\rho(\beta)\) for the invariant characters \(\rho\) of \(\pi_1(\mathcal G)/\pi_1(\mathcal G)_0\).}

To see this, we integrate out the two-form potentials on a closed, connected, and oriented manifold \(M\) for a fixed gauge field \(\bar A\), as in \cite{Kapustin:2013uxa} for finite 2-groups. The integral over the \(\bar B^a\) forces the flux \(n\) to be covariantly constant, with integer components \(n_a\). If \(\pi_1(\mathcal G)\) is disconnected, the discrete two-form potential acts as a further Lagrange multiplier: the sum over it removes the fluxes that do not extend to a covariantly constant character of all of \(\pi_1(\mathcal G)\), which we again denote by \(n\).\footnote{Let \(\mathcal P\) be the principal \(\pi_0(\mathcal G)\)-bundle of \(\bar A\), cf.~\cref{app:global}, let \(C\coloneqq\pi_1(\mathcal G)/\pi_1(\mathcal G)_0\), and let a subscript \(\mathcal P\) denote the local system associated with \(\mathcal P\). A class \(\mathsf b\in\operatorname H^2(M;C_{\mathcal P})\) of the discrete potential carries a magnetic flux of the \(\bar B^a\) that is fractional in general and thus contributes a phase. Relative to a reference lift of \(\mathcal P\) to a principal \(\mathcal G\)-2-bundle, this phase is the pairing of \(\mathsf b\) with the class in \(\operatorname H^1(M;\hom(C,\operatorname U(1))_{\mathcal P})\) that obstructs the extension of \(n\) from \(\pi_1(\mathcal G)_0\) to a covariantly constant character of \(\pi_1(\mathcal G)\). By Poincaré duality, the sum over \(\mathsf b\) vanishes unless \(n\) extends. The fluxes that survive are thus the differentials of covariantly constant characters \(n\), i.e.\ of sections of \(\mathcal P\times_{\pi_0(\mathcal G)}\hom(\pi_1(\mathcal G),\operatorname U(1))\); the characters with \(n_a=0\) arise from the condition that \(\mathcal P\) lift to a principal \(\mathcal G\)-2-bundle, as for \eqref{eq:universetwist}. Such a character reduces \(\mathcal P\) to a principal \(\operatorname{Stab}(n)\)-bundle \(\mathcal P_n\), so that \cref{prop:fluxterm} applies; in a lattice regularisation, each of them contributes with the weight \(\exp\mleft(-\varepsilon(n)\operatorname{vol}(M)\mright)\) times the phase \eqref{eq:fluxterm}, where \(\varepsilon(n)\) is the energy density \eqref{eq:energy} for the integers \(n_a\). For instance, let \(d\in\pi_0(\mathcal G)\) act on \(\pi_1(\mathcal G)=\operatorname U(1)\times\mathbb Z_2\) by \((u,x)\mapsto(u+\pi x,x)\). A flux \(m\) of the \(\operatorname U(1)\) two-form potential then induces the discrete theta term \(m\pi\int_Ma\mathbin\smile b\), cf.~\eqref{eq:twogroupaction}, where \(a\) is the \(\mathbb Z_2\) gauge field for \(d\) and \(b\) is the discrete two-form potential. For odd \(m\), integrating out \(b\) forces \(a\) to be trivial: \(d\) is broken although it leaves \(m\) invariant.} A surviving character reduces the gauge group to \(\operatorname{Stab}(n)\). Its flux term is the Chern--Simons term of the class \(-n(\beta)\) for this group (\cref{prop:fluxterm}). Its energy density \(\varepsilon(n)\) is \eqref{eq:energy} for the integers \(n_a\). Since a gauge field for \(\pi_0(\mathcal G)\) with a covariantly constant character in the orbit of \(n\) is the same as a gauge field for \(\operatorname{Stab}(n)\), the Euclidean partition function is
\begin{equation}\label{eq:globalpartition}
    Z(M)=\sum_{[n]}\exp\mleft(-\varepsilon(n)\operatorname{vol}(M)\mright)Z_{\operatorname{Stab}(n),\mathsf k_0-n(\beta)}(M),
\end{equation}
where the sum runs over the orbits of \(\pi_0(\mathcal G)\) on the characters of \(\pi_1(\mathcal G)\) and \(Z_{D,\mathsf k}\) denotes the partition function of the Yang--Mills--Chern--Simons theory with gauge group \(D\) at the level \(\mathsf k\). This generalises \eqref{eq:partitionfunction} and shows \eqref{eq:torsionlevels}.

\subsection{Effective-level-changing gauge symmetries}\label{ssec:gauging}

In a Chern--Simons theory, an automorphism of the gauge group is a global symmetry only if it preserves the level. Here, an automorphism that changes the effective level of a sector can still be a symmetry of the full theory, which maps this sector to another one, and can be gauged. The constraint is instead on the level shifts, cf.~\eqref{eq:equivariance}: a transformation that reverses a wall charge must reverse the corresponding level shift.

The action on the wall charges is tied to the action on the gauge algebra because the field strengths \(\bar H^a\) contain the Chern--Simons forms \(\operatorname{CS}_{P^a}(\bar A)\): for all \(d\in\pi_0(\mathcal G)\), all wall charges \(q\), and all \(x,y\in\pi_0(\mathfrak G)\), we have\footnote{Let \(g\in G\) represent \(d\). Expanding \(\kappa(g\exp(\epsilon x),v)=\kappa(\exp(\epsilon gxg^{-1})g,v)\) to first order in \(\epsilon\) by means of the second axiom in \eqref{eq:adjustment} and applying \(d\acton_\kappa\chi\coloneqq\chi\circ(d^{-1}\acton_\kappa)\) for \(\chi=q_a\chi^a\), which is invariant under the connected part of \(\mathcal G\) and equals \((d\acton q)_a\chi^a\), we find \((d\acton_\kappa\chi)\mleft(\kappa(gxg^{-1},gvg^{-1})\mright)=\chi\mleft(\kappa(x,v)\mright)+(d\acton_\kappa\chi)\mleft(\kappa(g,[x,v])\mright)\) for all \(x,v\in\mathfrak g\). The symmetric part of this relation is \eqref{eq:equivariance}.}
\begin{equation}\label{eq:equivariance}
    (d\acton q)_aP^a\mleft(dxd^{-1},dyd^{-1}\mright)=q_aP^a(x,y).
\end{equation}
Discrete global symmetries of the one-form gauge theory therefore cannot be combined with an action on the two-form potentials at will: an Alice version of the \(\operatorname{String}_k(G)\) gauge theory does not exist for \(k\neq0\) (cf.~\cref{ssec:string}); worldsheet parity for \(\operatorname{TD}_d\) and the evident automorphism of \(\operatorname{String}_{(k,-k)}(G\times G)\) necessarily act as charge conjugations (cf.~\cref{ssec:TD,ssec:doubled}).

Furthermore, for \(d\in\pi_0(\mathcal G)\), the effective level of the sector with flux \(d\acton n\) is the image of \(K(n)\) under the adjoint action of \(d\). If \(d\) does not preserve \(K(n)\), it is not a global symmetry of this sector, i.e.\ of the Chern--Simons theory at this level. Nevertheless, the full theory with all its sectors is invariant under \(d\), which can be gauged: it maps the sector with flux \(n\) to that with flux \(d\acton n\); the two-form potentials compensate the change of the effective level.

\subsection{Inter-sector and intra-sector walls}\label{ssec:disconnectedwalls}

The charged walls of \cref{ssec:walls} can now be inter-sector or intra-sector as in \cref{ssec:discrete} according to whether the fluxes on the two sides lie in different orbits of \(\pi_0(\mathcal G)\) or in the same orbit. Both are subject to the matching conditions of finite 2-groups, cf.~\eqref{eq:matchtwist}, with effective levels \(\mathsf k(n)\) in place of twists \(\omega(\rho)\): the flux jumps by the wall charge as in \eqref{eq:matchflux}; the condition \eqref{eq:matchlevel} becomes
\begin{equation}\label{eq:matchclass}
    \mathsf k(n^-)-\mathsf k(n^+)=\nu\quad\text{on}\quad\operatorname{Stab}(n^-)\cap\operatorname{Stab}(n^+),
\end{equation}
where \(\nu\) is the anomaly of the worldsheet theory, now a class for the group \(\operatorname{Stab}(n^-)\cap\operatorname{Stab}(n^+)\), which acts on the wall. (For a minimal wall, we have \(\nu=q(\beta)\) by \eqref{eq:torsionlevels}.) If the level shift \(q_aP^a\) of a minimal wall vanishes, e.g.\ if \(\pi_0(\mathcal G)\) is finite, the effective level's bilinear form \(K(n)\) does not change across the wall, as for fluxes in the kernel of \(n\mapsto n_aP^a\) in \cref{ssec:fluxsectors}, but the effective level \(\mathsf k(n)\) can still change by the torsion class \(q(\beta)\). An inter-sector wall can then be gapped: the torsion class \(q(\beta)\) restricts trivially to the identity component of \(\operatorname{Stab}(n^-)\cap\operatorname{Stab}(n^+)\), so that \cref{prop:reduced} yields a worldsheet theory with a finite target. Such a wall separates topological orders whose effective levels agree up to torsion; see \cref{ssec:string} for an example. If \(\pi_0(\mathcal G)\) is finite, the reduced worldsheet theories of \cref{ssec:worldvolume} are gapped walls, labelled up to conjugation by a subgroup \(L\subseteq\operatorname{Stab}(n^-)\cap\operatorname{Stab}(n^+)\) to which \(q(\beta)\) restricts trivially and by a trivialisation of this restriction, which is unique up to a class in \(\operatorname H^2(L;\operatorname U(1))\) \cite{Ostrik:2002ohv,Fuchs:2012dt,Fuchs:2013gha}.

An intra-sector wall separates gauge-equivalent fluxes within a single sector, cf.~\cref{ssec:discrete}. It can end on a vortex, just as the walls of \cref{ssec:levelforms} can end on Wilson lines. Consider a vortex in the sector with flux \(n\), i.e.\ a line around which \(\bar A\) has a holonomy \(d\in\pi_0(\mathcal G)\). Transporting the flux around the line, we return with \(d\acton n\), which is consistent only if the line bounds a wall of charge
\begin{equation}\label{eq:vortexwall}
    q=\pm(d\acton n-n).
\end{equation}
Vortices with holonomies outside \(\operatorname{Stab}(n)\) are thus confined by walls. Across such a wall, the effective level changes from \(K(n)\) to its image under the adjoint action of \(d\), i.e.\ by the anomaly \(q_aP^a\), which need not be torsion: unlike in \cref{ssec:walls}, a level-changing interface can end. This is possible because the Chern--Simons theories on its two sides, although at different effective levels, are related by the action of \(d\); in particular, they have the same energy density, so that the wall feels no pressure. \Cref{ssec:vortexend} gives a classical boundary condition for the worldsheet theories of \cref{ssec:worldvolume} at the vortex. Only inter-sector walls remain topologically protected.

\subsection{Effective-level-changing walls that end on vortices}\label{ssec:vortexend}

For an intra-sector wall, the worldsheet theories of \cref{ssec:worldvolume} can end on the vortex as well: for a vortex with holonomy \(d\), the action is well-defined and gauge-invariant if the field on the wall commutes with \(d\) at the vortex. The mechanism is that of \cref{ssec:levelforms}, where a wall ends on a Wilson line: the flux term, the wall, and a line term on the vortex combine into a manifestly gauge-invariant expression, cf.~\eqref{eq:vortexaction}.

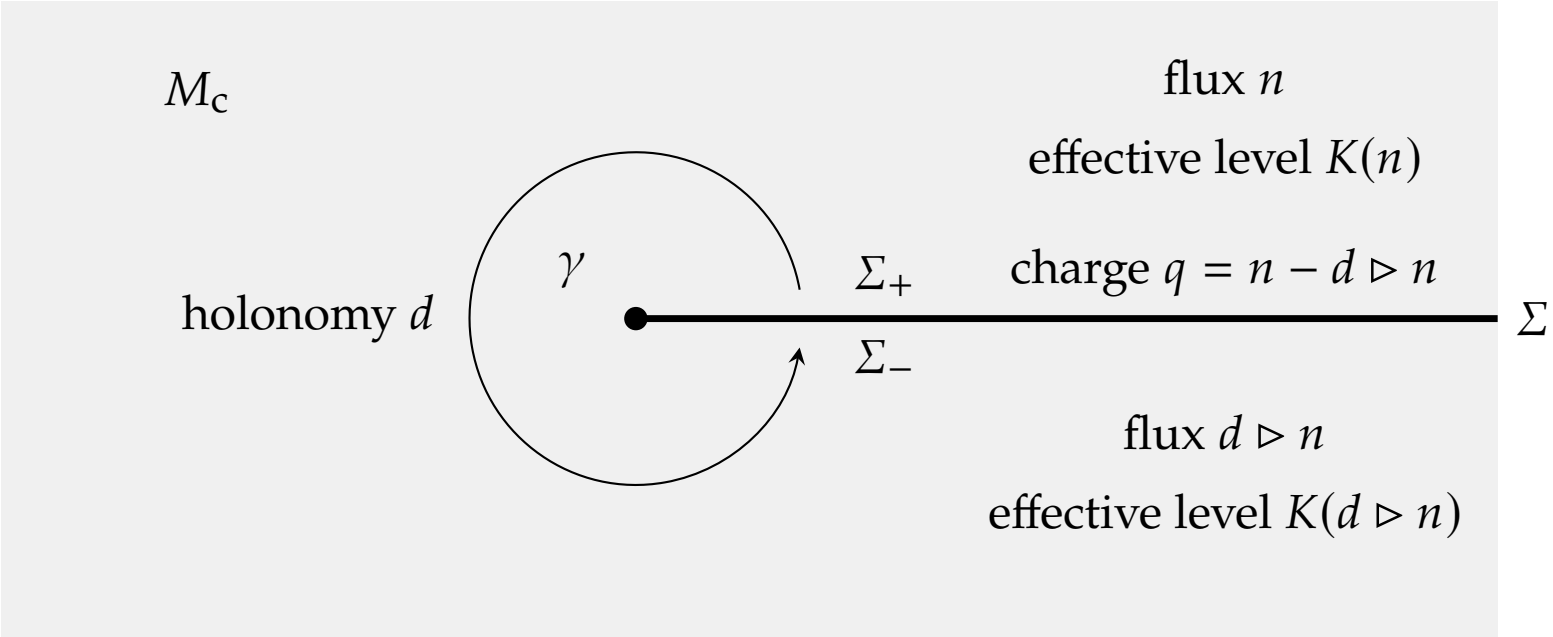
\begin{figure}[t]
\centering
\begin{tikzpicture}[font=\small,>=stealth]
 \fill[black!6] (-4.2,-2.1) rectangle (5.7,2.1);
 \draw[line width=1.3pt] (0,0) -- (5.7,0);
 \fill (0,0) circle (2.2pt);
 \draw[->] (10:1.1) arc[start angle=10,end angle=350,radius=1.1];
 \node[right] at (5.7,0) {\(\Sigma\)};
 \node[above] at (3.9,0.02) {charge \(q=n-d\acton n\)};
 \node at (-0.42,0.32) {\(\gamma\)};
 \node[left] at (-1.2,0) {holonomy \(d\)};
 \node at (-2.9,1.5) {\(M_{\mathrm c}\)};
 \node[above] at (1.65,0.02) {\(\Sigma_+\)};
 \node[below] at (1.65,-0.02) {\(\Sigma_-\)};
 \node at (3.9,1.6) {flux \(n\)};
 \node at (3.9,1.05) {effective level \(K(n)\)};
 \node at (3.9,-0.75) {flux \(d\acton n\)};
 \node at (3.9,-1.3) {effective level \(K(d\acton n)\)};
\end{tikzpicture}
\caption{An intra-sector wall \(\Sigma\) that ends on a vortex \(\gamma\) with holonomy \(d\), in a cross-section transverse to \(\gamma\). The boundary of the cut spacetime \(M_{\mathrm c}\) consists of the two faces \(\Sigma_\pm\) of the cut, which meet at \(\gamma\). The fields on \(\Sigma_-\) are the gauge transforms of those on \(\Sigma_+\) with \(d\). The fluxes and effective levels are those in the gauge that continues that of \(\Sigma_+\) across the cut.}
\label{fig:vortex}
\end{figure}

Let \(\gamma\) be a vortex with holonomy \(d\in\pi_0(\mathcal G)\) in the sector with flux \(n\in\hom(\pi_1(\mathcal G),\operatorname U(1))\), and let the wall lie on a surface \(\Sigma\subset M\) with \(\partial\Sigma=\gamma\), cf.~\cref{fig:vortex}. We cut spacetime \(M\) along \(\Sigma\) into \(M_{\mathrm c}\) (so \(M_{\mathrm c}=(M\setminus\Sigma)\sqcup(\Sigma_+\cup_\gamma\Sigma_-)\) as sets), with the two faces \(\Sigma_\pm\) of the cut, and consider vortices that admit a gauge on \(M_{\mathrm c}\) in which the fields on \(\Sigma_-\) are the transforms \eqref{eq:finitegauge} of those on \(\Sigma_+\) with a constant parameter in \(G\) that represents \(d\) and that we also denote by \(d\).\footnote{We orient \(\Sigma\) as the boundary of the region adjacent to \(\Sigma_-\) as in \cref{ssec:walls} and \(\gamma\) as the boundary of \(\Sigma\). We require \(A\), \(B\), and the curvature \(F\) to be bounded near \(\gamma\) with limits at \(\gamma\), so that the component of \(A\) along \(\gamma\) commutes with \(d\) there, and take \(M\) to be closed or the fields to be trivial at infinity. Such a gauge exists only if the 2-bundle is trivial over \(M_{\mathrm c}\). A gauge parameter \(a\) that preserves this gauge satisfies \(a|_{\Sigma_-}=d^{-1}a|_{\Sigma_+}d\) and is continuous at \(\gamma\) with bounded derivatives; a parameter \(\Lambda\) with values in \(\pi_1(\mathfrak G)\) satisfies \(\Lambda|_{\Sigma_-}=d^{-1}\acton\Lambda|_{\Sigma_+}\) and is likewise continuous at \(\gamma\). A parameter that satisfies the first condition only up to a function with values in \(\mathsf t(H)\), i.e.\ \(a|_{\Sigma_-}=d^{-1}a|_{\Sigma_+}d\,\mathsf t(f)\), leads to a gauge in which the constant \(d\) is replaced by the function \(c=d\,\mathsf t(f)\) on \(\Sigma\); the fields remain bounded.} Gauge parameters that preserve this gauge then commute with \(d\) on \(\gamma\). In the gauge that continues that of \(\Sigma_+\) across the cut, the fluxes on the two sides of \(\Sigma\) are \(n^+=n\) and \(n^-=d\acton n\), so that the wall has the charge \(q=n-d\acton n\) by \eqref{eq:matchflux}, in accordance with \eqref{eq:vortexwall}.

Let \(g\) be a lift of the \(\pi_0(\mathcal G)\)-valued field on the wall to \(G\) as in \cref{ssec:worldvolume}, defined on \(\Sigma_+\), and let the field take values in \(\operatorname{Stab}(n)\cap\operatorname{Stab}(d\acton n)\) and commute with \(d\) on \(\gamma\), so that \(d^{-1}g^{-1}dg\) takes values in \(\mathsf t(H)\) on \(\gamma\). We assume that it lifts to a function \(z\) with values in \(H\), \(d^{-1}g^{-1}dg=\mathsf t(z)\), which is then determined up to functions with values in \(\pi_1(\mathcal G)\). We extend \(g\) to a function \(\tilde g\colon M_{\mathrm c}\to G\) that is continuous at \(\gamma\) with bounded derivatives, whose image in \(\pi_0(\mathcal G)\) lies in \(\operatorname{Stab}(n)\), and that satisfies \(\tilde g|_{\Sigma_-}=d^{-1}\tilde g|_{\Sigma_+}d\,\mathsf t(z_\Sigma)\) for a function \(z_\Sigma\) on \(\Sigma\) with values in \(H\); we take \(z\) to be its restriction to \(\gamma\).\footnote{Since \(d^{-1}gd\,\mathsf t(z)=g\) on \(\gamma\), such a \(\tilde g\) is single-valued there. If \(\Sigma\) is a disc and the second homotopy group of \(G\) vanishes, as for finite-dimensional \(G\) and for the path groups of the loop model \cite{Baez:2005sn}, every such \(g\) admits such an extension, which can be taken to be constant away from \(\Sigma\): the loop \(d^{-1}g^{-1}dg\) on \(\gamma\) is contractible in \(G\) and hence in \(\mathsf t(H)\) because the second homotopy group of the Lie group \(\pi_0(\mathcal G)\) vanishes, so that it extends to a function on \(\Sigma\) with values in \(\mathsf t(H)\), which lifts to \(z_\Sigma\) because \(\Sigma\) is contractible; the functions \(g\) on \(\Sigma_+\) and \(d^{-1}gd\,\mathsf t(z_\Sigma)\) on \(\Sigma_-\) then define a map from a sphere to the preimage of \(\operatorname{Stab}(n)\), which is a union of connected components of \(G\) and in which the map is therefore null-homotopic. If the lift \(g\) commutes with \(d\) on \(\gamma\), we can take \(z_\Sigma=1\).} Integrating \eqref{eq:levelform} for the dressed connection \((A^{\tilde g},B^{\tilde g})\) (the gauge transform \eqref{eq:finitegauge} of \((A,B)\) with parameter \(\tilde g\)) over \(M_{\mathrm c}\) yields\footnote{Under a transformation \eqref{eq:finitegauge} with the constant parameter \(d\), we have \(n_a\bar B^a\mapsto(d\acton n)_a\bar B^a-n_a\,\mathrm d\chi^a\mleft(\kappa(d^{-1},A)\mright)\), which follows from \eqref{eq:adjustment} in the same way as \eqref{eq:equivariance}. Since gauge transformations compose, the dressed connection on \(\Sigma_-\) is the transform of that on \(\Sigma_+\) with \(d\) followed by \(\mathsf t(z_\Sigma)\). By the transformation of \(\bar B_\chi\) under a change of lift in \cref{ssec:worldvolume} and the axioms \eqref{eq:adjustment}, the second step replaces \(\kappa(d^{-1},A^g)\) by \(\kappa\mleft(\mathsf t(z_\Sigma)^{-1}d^{-1},A^g\mright)+z_\Sigma^{-1}\mathrm dz_\Sigma\); on \(\gamma\), \(\mathsf t(z)^{-1}d^{-1}=g^{-1}d^{-1}g\). Since \(n_a\bar H^a\) is invariant under \(\operatorname{Stab}(n)\), \eqref{eq:levelform} for the dressed connection reads \(n_a\,\mathrm d\bar B^a_{\tilde g}=n_a\bar H^a+n_a\operatorname{CS}_{P^a}(\bar A^{\tilde g})\). We integrate this relation over \(M_{\mathrm c}\) with a tube around \(\gamma\) removed, whose contribution vanishes as the tube shrinks because \(\bar B^a_{\tilde g}\) is bounded.}
\begin{equation}\label{eq:vortexaction}
    n_a\int_{M_{\mathrm c}}\bar H^a+q_a\int_\Sigma\bar B^a_g+n_a\int_\gamma\chi^a\mleft(\kappa\mleft(g^{-1}d^{-1}g,A^g\mright)+z^{-1}\mathrm dz\mright)=-n_a\int_{M_{\mathrm c}}\operatorname{CS}_{P^a}(\bar A^{\tilde g}).
\end{equation}
The left-hand side is the sum of the flux term of \eqref{eq:action}, the exponent of the dressed Wilson surface \eqref{eq:dressedsurface} of charge \(q\) for the field \(g\), and a line term on the vortex. The line term is the counterpart of the Wilson line in \cref{ssec:levelforms}; for a lift that commutes with \(d\) on \(\gamma\), it reduces to \(n_a\int_\gamma\chi^a\mleft(\kappa(d^{-1},A^g)\mright)\). Another choice of \(z\) changes it by a multiple of \(2\pi\) by \eqref{eq:chargequantisation}. The right-hand side is a Chern--Simons term for the dressed gauge field \(\bar A^{\tilde g}\): in the gauge \(\tilde g=1\), it shifts the bare level to the effective levels \(K(n)\) and \(K(d\acton n)\) on the two sides of \(\Sigma\). The same expression thus describes the effective-level-changing wall and its end. It only depends on the images of \(A\) and \(\tilde g\) in \(\pi_0(\mathfrak G)\) and \(\pi_0(\mathcal G)\) and is manifestly invariant under the transformations parametrised by \(\Lambda\) and under a gauge transformation with a parameter \(a\) with values in the preimage of \(\operatorname{Stab}(n)\) combined with \(\tilde g\mapsto a^{-1}\tilde g\).

The boundary condition makes the action a functional of the field on the wall and not of its lift \(g\): under a change of lift \(g\mapsto g\mathsf t(h)\), for which \(z\mapsto(d^{-1}\acton h)^{-1}zh\), the changes of the surface and line terms in \eqref{eq:vortexaction} cancel.\footnote{With \(\lambda=h^{-1}(\mathrm dh+A^g\acton h)\), the surface term changes by \(-q_a\int_\gamma\chi^a(\lambda)\) and the line term by \(n_a\int_\gamma\chi^a(\lambda)-(d\acton n)_a\int_\gamma\chi^a(\lambda)\); this uses \eqref{eq:twoactions} and that the component of \(A\) along \(\gamma\) commutes with \(d\). Gauge invariance holds term by term on the left-hand side; for the transformations parametrised by \(\Lambda\), this uses that the wall charge \(q_a\chi^a\) vanishes on the subspace of \(\pi_1(\mathfrak G)\) that is fixed by \(d\). Consequently, the right-hand side of \eqref{eq:vortexaction} depends on \(\tilde g\) only through the field on the wall modulo \(2\pi\).} As for any Wess--Zumino term on a surface with boundary, this is possible because the Wess--Zumino three-form vanishes on the boundary values of the field: by \eqref{eq:equivariance}, the level shift \(q_aP^a\) vanishes on the subalgebra of \(\pi_0(\mathfrak G)\) that is fixed by \(d\). The field on the wall thus obeys Dirichlet boundary conditions transverse to the centraliser of \(d\) in \(\pi_0(\mathcal G)\) and is free along it.

The torsion part of the anomaly vanishes at the vortex as well. Let \(L\) be the centraliser of \(d\) in \(\operatorname{Stab}(n)\), in which the field on the wall takes its values on \(\gamma\) and which is the gauge group at the vortex.\footnote{It lies in \(\operatorname{Stab}(n)\cap\operatorname{Stab}(d\acton n)\). The gauge parameters that preserve the gauges considered here take values at the vortex in the image of the centraliser of the lift of \(d\) in the preimage of \(\operatorname{Stab}(n)\) in \(G\), which depends on the lift and can be a proper subgroup of \(L\). The remaining elements of \(L\) are represented by parameters \(a\) with \(a|_{\Sigma_-}=d^{-1}a|_{\Sigma_+}d\,\mathsf t(f)\), which replace \(d\) by \(c=d\,\mathsf t(f)\). In such a gauge, \eqref{eq:vortexaction} holds with \(\kappa\mleft(g^{-1}c^{-1}g,A^g\mright)\) in the line term and \(d\,\mathsf t(z)=g^{-1}cg\) on \(\gamma\); since \(g^{-1}cg\) and \(A^g\) are invariant under a gauge transformation combined with \(g\mapsto a^{-1}g\), so is each term on the left-hand side. For \(\operatorname{TD}_1\) with gauged worldsheet parity (\cref{ssec:TD}) and \(n\neq0\), for instance, \(L\cong\operatorname U(1)\times\mathbb Z_2\), whereas the centraliser of every lift of \(d\) in the preimage of \(\operatorname{Stab}(n)\) has the image \(\operatorname U(1)\).} The classes \(n(\beta)\) and \((d\acton n)(\beta)\) agree on \(L\), so that the anomaly \(q(\beta)\) of the wall vanishes on \(L\).\footnote{Conjugation by \(d^{-1}\), combined with the action of \(d\) on \(\pi_1(\mathcal G)\), acts trivially on the cohomology of \(\pi_0(\mathcal G)\) with coefficients in \(\pi_1(\mathcal G)\) and thus preserves \(\beta\). Applying \(d\acton n=n\circ(d^{-1}\acton)\), we find that the pullback of \(n(\beta)\) along this conjugation, which is the identity on \(L\), is \((d\acton n)(\beta)\).} As in the proof of \cref{prop:reduced}, the multiplicative gerbe of \(q(\beta)\) then admits a flat trivialisation over \(L\) that is compatible with its multiplicative structure. Two such trivialisations differ by a class in \(\operatorname H^2(\mathrm BL;\operatorname U(1))\), i.e.\ by a further line term on \(\gamma\); for fields with a global lift, \eqref{eq:vortexaction} corresponds to the trivialisation that is defined by conjugation with \(d\).\footnote{The map \((h,x)\mapsto(d^{-1}\acton h,d^{-1}xd)\) is an automorphism of the crossed module. It identifies the multiplicative gerbe of \((d\acton n)(\beta)\) with the pullback of that of \(n(\beta)\) along the conjugation, which is the identity on \(L\), and hence trivialises the gerbe of \(q(\beta)\) over \(L\). Accordingly, the surface and line terms in \eqref{eq:vortexaction} add up to \(-n_a\int_{\partial M_{\mathrm c}}\bar B^a_{\tilde g}\), which only involves the gerbe of \(n(\beta)\), on the closed surface \(\Sigma_+\cup_\gamma\Sigma_-\).}

The derivation of \eqref{eq:vortexaction} is classical and assumes \(\tau=0\); for fields without a global lift, it does not construct the boundary condition for the torsion part of the anomaly \(q(\beta)\) from such a trivialisation. We expect \(L\) to act projectively on the vortex in general, as on the magnetic fluxes of a Dijkgraaf--Witten theory with twist \cite{Roche:1990hs}: the torsion part of \(\mathsf k_0\) contributes its slant product with \(d\); the class shifts with the choice of trivialisation.

\subsection{Theta-angle- and bare-level-changing gauge symmetries}\label{ssec:shifted}

We now allow for a non-zero cocycle \(\tau\) in \eqref{eq:shiftedparameters}, as for the charge conjugation of \cref{ssec:discrete} at \(\theta=\pi\). The fluxes then transform by an affine action; it can happen that no sector retains the full gauge group. Since the identity component \(\pi_0(\mathcal G)_0\) preserves the representative \((\theta_a,K_0)\), this is an effect of the group \(\pi_0(\mathcal G)/\pi_0(\mathcal G)_0\) of connected components, which is why it did not arise in \cref{sec:levelchange}. The relabellings of the fluxes that realise \eqref{eq:periodicity} relate descriptions of the same theory and are not gauged; \(\pi_0(\mathcal G)\) is. An element \([d]\in\pi_0(\mathcal G)/\pi_0(\mathcal G)_0\) then acts on the theory as follows.
\begin{itemize}
    \item The representative \((\theta_a,K_0)\) transforms as \((\theta_a,K_0)\mapsto((d\acton\theta)_a,d\acton K_0)=(\theta_a-2\pi \tau(d)_a,K_0-\tau(d)_bP^b)\) by \eqref{eq:shiftedparameters}. The cocycle \(\tau\) is the analogue of a non-trivial \(\theta\) in \eqref{eq:twogroupaction}.
    \item The fluxes transform by an affine action, as in \cref{ssec:discrete},
    \begin{equation}\label{eq:affineaction}
        n\mapsto d\acton n+\tau(d),
    \end{equation}
    where the translation by \(\tau(d)\) is the relabelling that accompanies the identification of the two representatives. The wall charges, which are differences of fluxes, still transform as \(q\mapsto d\acton q\). The statements of \crefrange{ssec:components}{ssec:disconnectedwalls} about fluxes hold with this action in place of \(d\acton n\); in particular, \(\operatorname{Stab}(n)\) is now the stabiliser of \(n\) under it. A relabelling \(n\mapsto n+m\) of the fluxes changes \(\tau(d)\) by \(m-d\acton m\); an invariant flux exists if and only if \(\tau\) is of this form. By \eqref{eq:shiftedparameters}, the affine action preserves the energy density \(\varepsilon(n)\).
    \item By \eqref{eq:shiftedparameters} and \eqref{eq:equivariance}, the effective level of the sector with flux \(d\acton n+\tau(d)\) is the image of \(K(n)\) under the adjoint action of \(d\). Its torsion part is no longer given by \eqref{eq:torsionlevels}. The shift \((\theta_a,K_0)\mapsto(\theta_a-2\pi n_a,K_0-n_bP^b)\), cf.~\eqref{eq:periodicity}, relabels the flux \(n\) as zero and renders the representative invariant under \(\operatorname{Stab}(n)\), so that \cref{ssec:components} applies to this gauge group. The effective level \(\mathsf k(n)\in\operatorname H^4(\operatorname{BStab}(n);\mathbb Z)\) is then the class of the Chern--Simons term of the shifted action. The torsion part of the action is thus specified by a family of classes \(\mathsf k(n)\) that refine the \(K(n)\), are compatible with the action of \(\pi_0(\mathcal G)\), i.e.\ \(\mathsf k(d\acton n+\tau(d))\) is the image of \(\mathsf k(n)\) under conjugation by \(d\), and satisfy
    \begin{equation}\label{eq:shiftedlevels}
        \mathsf k(n)-\mathsf k(n+q)=q(\beta)\quad\text{on}\quad\operatorname{Stab}(n)\cap\operatorname{Stab}(n+q)
    \end{equation}
    for all wall charges \(q\). A bare level \(\mathsf k_0\) on all of \(\pi_0(\mathcal G)\) need not exist, just as \(\omega_0\) in \eqref{eq:twogroupaction} is not a class for non-trivial \(\theta\).
\end{itemize}

The existence of such a family is a condition on the parameters, which plays the role of \(\delta\omega_0=\theta\mathbin\smile\beta\) in \cref{ssec:discrete}. If it fails, \(\pi_0(\mathcal G)/\pi_0(\mathcal G)_0\) is a global symmetry of the classical action of the connected part of \(\mathcal G\) that cannot be gauged with this gauge 2-group, as for a 't~Hooft anomaly. The partition function takes the form \eqref{eq:globalpartition} with a sum over the orbits of the affine action \eqref{eq:affineaction} and with \(Z_{\operatorname{Stab}(n),\mathsf k(n)}\).

The walls of \cref{ssec:disconnectedwalls} satisfy the matching condition \eqref{eq:matchclass}, with \(\nu=q(\beta)\) for a minimal wall by \eqref{eq:shiftedlevels}; they are inter-sector or intra-sector walls according to the orbits of the affine action. A vortex with holonomy \(d\) in the sector with flux \(n\) bounds an intra-sector wall of charge \(\pm(d\acton n+\tau(d)-n)\) instead of \eqref{eq:vortexwall}. We have not extended the boundary condition of \cref{ssec:vortexend} to \(\tau\neq0\). If no flux is invariant under a component of \(\pi_0(\mathcal G)\) (so that \(\pi_0(\mathcal G)\) is broken in every sector), then every vortex of this component bounds a wall; for \(r=1\) and a component that reverses the wall charge, this is the case for \(\theta=\pi\), as in Alice two-form theory.

\section{Examples}\label{sec:examples}

We now illustrate the general discussion by three examples. In each of them, \(r=1\): there is a single two-form potential with flux \(n\), theta angle \(\theta\), and level shift \(P\), so that a wall of charge \(q\) has the level shift \(qP\), and the energy density of a sector is \(\varepsilon(n)=\tfrac{g^2}{2}(n-\tfrac{\theta}{2\pi})^2\).

\subsection{The string 2-group}\label{ssec:string}

Let \(G\) be a compact, simple, and simply connected Lie group, and consider the string 2-group \(\operatorname{String}_k(G)\). We have \(\pi_0(\mathcal G)=G\) and \(\pi_1(\mathcal G)=\operatorname{U}(1)\), the wall charges are integers \(q\), and \((\bar A,\bar B)\) are the fields \((A,B)\) of \eqref{eq:string}.\footnote{As a strict model of the string 2-group, we can take the loop model \cite{Baez:2005sn} with its adjustment \cite{Rist:2022hci,LudewigWaldorf2025}, \cite[eq.~(4.35)]{Gagliardo:2025sgx}. The strict and minimal models thus give rise to equivalent physics.} Comparing with \eqref{eq:levelform}, we read off the level shift
\begin{equation}
 P=k\langle-,-\rangle.
\end{equation}

With the bare level \(K_0=k_0\langle-,-\rangle\) and the inner product \(\langle-,-\rangle\) in the kinetic term, the action \eqref{eq:actionsecondorder} reads as
\begin{equation}\label{eq:stringaction}
 S[A,B]=-\frac{1}{2g^2}\int_MH\wedge\star H+\frac{\theta}{2\pi}\int_MH-\frac{1}{2e^2}\int_M\langle F,\star F\rangle+k_0\int_M\operatorname{CS}(A)
\end{equation}
with \(H=\mathrm{d}B-k\operatorname{CS}(A)\). By \eqref{eq:sectoraction}, the sector with flux \(n\) is the Yang--Mills--Chern--Simons theory with gauge group \(G\) at the effective level \(K(n)=\ell(n)\langle-,-\rangle\) with
\begin{equation}\label{eq:stringlevels}
 \ell(n)=k_0-kn.
\end{equation}
At low energies, the theory is the disjoint union of the Chern--Simons theories \(G_{\ell(n)}\), \(n\in\mathbb{Z}\), with vacuum energy densities \(\varepsilon(n)\). For \(k=1\), all integers appear as effective levels. The identification \eqref{eq:periodicity} reads as \((\theta,k_0)\sim(\theta+2\pi,k_0+k)\). As \(\theta\) is increased, the effective level of the sector of lowest energy decreases in steps of \(k\). For \(k_0=0\) and \(k=1\), for instance, this sector is the confining pure Yang--Mills theory for \(|\theta|<\pi\); it flows to the Chern--Simons theory \(G_{-n}\) for \(|\theta-2\pi n|<\pi\). The theta angle thus selects the topological phase.

A wall of charge \(q\) increases the flux by \(q\) from \(M_-\) to \(M_+\), cf.~\eqref{eq:matchflux}; a minimal wall changes the effective level by \(\ell^--\ell^+=kq\), consistent with \eqref{eq:stringlevels}. Its worldsheet theory must carry the anomaly \(kq\) for \(G\). We know of two realisations. For \(G=\operatorname{SU}(N)\), we can take \(|kq|\) multiplets of \(N\) complex chiral fermions in the fundamental representation (which requires a spin structure on the wall), with the chirality fixed by the sign of \(kq\); these are the level-changing interfaces of \cite{Fujita:2016gmu}. For general \(G\), we can take the Wess--Zumino--Witten model at level \(|kq|\) with the gauged left action, as constructed in \cref{ssec:worldvolume}.

Consider now \(G=\operatorname{SU}(N)\) and \(k=q=1\) with one multiplet of chiral fermions on the wall, and let the effective levels on the two sides be \(\ell\) and \(\ell+1\) with \(\ell\geq1\).\footnote{The case of negative effective levels is related to this one by a reversal of orientation. We do not discuss walls across which the effective level changes its sign.} The fermions form the affine Lie algebra \(\hat{\mathfrak u}(N)_1=\widehat{\mathfrak{su}}(N)_1\oplus\hat{\mathfrak u}(1)_N\). By the discussion in \cref{ssec:interfaces}, the natural candidate for the chiral algebra of the wall in the infrared is
\begin{equation}\label{eq:stringcoset}
 \hat{\mathfrak u}(1)_N\oplus\frac{\widehat{\mathfrak{su}}(N)_\ell\oplus\widehat{\mathfrak{su}}(N)_1}{\widehat{\mathfrak{su}}(N)_{\ell+1}}.
\end{equation}
The second summand is a \(\mathcal{W}_N\) minimal model. For \(\operatorname{SU}(2)\), it is the unitary Virasoro minimal model with central charge \(c=1-\tfrac{6}{(\ell+2)(\ell+3)}\): the Ising model between the levels \(1\) and \(2\), the tricritical Ising model between the levels \(2\) and \(3\), and so on. Interfaces of precisely this type between Chern--Simons theories at fixed adjacent levels were proposed and studied in \cite{Gaiotto:2017euk,Gaiotto:2026qai,Kannagi:2026zhm}. What the adjusted higher gauge theory adds is that the effective levels are not parameters. All of them are realised as flux sectors of a single theory, the fluxes are tied to the effective levels by \eqref{eq:stringlevels}, and consecutive sectors are separated by walls of unit charge, which are expected to carry consecutive members of the minimal series. At \(\theta=2\pi(n+\tfrac12)\), the two sectors at the effective levels \(\ell(n)\) and \(\ell(n+1)\) are degenerate; the wall between them is static. Otherwise, the wall is pushed towards the sector of higher energy density.

For \(k=1\) and a wall of charge \(q>1\) built from \(q\) multiplets of fermions, the \(Nq\) complex fermions form the affine Lie algebra \(\hat{\mathfrak u}(Nq)_1\supset\widehat{\mathfrak{su}}(N)_q\oplus\hat{\mathfrak u}(q)_N\). The commutant \(\hat{\mathfrak u}(q)_N\) of the gauge currents is a flavour symmetry of the wall; it is related to the gauge currents by level--rank duality \cite{Naculich:1990hg}. For the Wess--Zumino--Witten wall, which exists for general \(G\), the currents that couple to the gauge field are those of one chirality; one expects the coset \eqref{eq:coset} for this chirality together with the full current algebra of the other chirality.

The string 2-group also provides the simplest examples for the discussion of \cref{sec:disconnected}. First, for general \(G\), the level shifts \(qk\langle-,-\rangle\) are invariant under all automorphisms of \(\mathfrak g\), so that \(d\acton q=q\) by \eqref{eq:equivariance} if \(k\neq0\): however the gauge group is extended by further components, the two-form potential cannot be charge-conjugated. Second, let \(G=\operatorname{SU}(2)\), and suppose that the gauge group is broken to a finite subgroup \(D\subset\operatorname{SU}(2)\) by scalar fields, so that the gauge 2-group is restricted to the preimage of \(D\). Since \(D\) acts freely on \(\operatorname{SU}(2)\cong\mathbb S^3\), the group \(\operatorname H^4(\mathrm BD;\mathbb{Z})\cong\mathbb{Z}_{|D|}\) is generated by the restriction of the generator of \(\operatorname H^4(\operatorname{BSU}(2);\mathbb{Z})\).\footnote{The Gysin sequence of the associated sphere bundle over \(\mathrm BD\), whose total space is homotopy-equivalent to \(\mathbb S^3/D\), shows that the cup product with the Euler class, which is the restriction of the generator, maps \(\operatorname H^0(\mathrm BD;\mathbb Z)\cong\mathbb Z\) onto \(\operatorname H^4(\mathrm BD;\mathbb Z)\). Its kernel is the image of \(\operatorname H^3(\mathbb S^3/D;\mathbb Z)\cong\mathbb Z\) under integration over the fibre, which is \(|D|\mathbb Z\) because \(\mathbb S^3\to\mathbb S^3/D\) is a covering of degree \(|D|\).} By \eqref{eq:stringlevels}, the sector with flux \(n\) then flows to the Dijkgraaf--Witten theory with gauge group \(D\) and twist \(k_0-kn\) modulo \(|D|\), cf.~\cref{ssec:discrete}. The bilinear forms \(K(n)\) vanish. Locally, the theory consists of a two-form potential with \(H=\mathrm{d}B\) and a flat connection, which do not interact; the flux enters only through the torsion class in \eqref{eq:torsionlevels}. For \(D=\operatorname Z(\operatorname{SU}(2))\cong\mathbb Z_2\) and odd \(k\), the sectors alternate between the toric code and the double semion model; at \(\theta=2\pi(n+\tfrac12)\), a static wall of unit charge separates the two. The Wess--Zumino--Witten wall discussed above remains a possible worldsheet theory, in which only the subgroup \(D\) of the left symmetry is gauged; a gapless domain wall between the toric code and the double semion model with the spectrum of the \(\widehat{\mathfrak{su}}(2)_1\) Wess--Zumino--Witten model was found in a lattice model in \cite{Bao:2018ewo}. As reviewed in \cref{ssec:discrete}, the wall can also be gapped, in contrast to the walls of the unbroken phase; its anomaly, the class \(kq\) modulo \(|D|\), then forces the gauge symmetry to be broken on the worldsheet to a subgroup on which this class vanishes.

\subsection{The T-duality 2-group}\label{ssec:TD}

Our second example is the T-duality 2-group \(\operatorname{TD}_d\) \cite{Nikolaus:2018qop,Kim:2022opr,Borsten:2024gox}, which appears in discussions of T-duality.
Concretely, it is the crossed module
\begin{equation}
    \operatorname{TD}_d=\left((2\pi\mathbb{Z})^{2d}\times\operatorname{U}(1)\xrightarrow{(m,\phi)\mapsto m}\mathbb{R}^{2d}\right),\quad\xi\acton(m,\phi)=\left(m,\phi-\tfrac{1}{2\pi}\langle\xi,m\rangle\right),
\end{equation}
where \(\langle(v,w),(v',w')\rangle=w\cdot v'\) for \(v,v',w,w'\in\mathbb{R}^d\). Its homotopy groups are \(\pi_0(\operatorname{TD}_d)=\mathbb{R}^{2d}/(2\pi\mathbb{Z})^{2d}\cong\operatorname{U}(1)^{2d}\) and \(\pi_1(\operatorname{TD}_d)=\operatorname{U}(1)\), where we write \(\operatorname{U}(1)\cong\mathbb{R}/(2\pi\mathbb{Z})\) additively. The (unique, cf.~\cref{app:existence}) adjustment is \(\kappa(\xi,\zeta)=\tfrac{1}{2\pi}\langle\zeta,\xi\rangle\) \cite{Kim:2022opr}.\footnote{Our conventions differ from those of \cite{Nikolaus:2018qop,Kim:2022opr}, where the lattice is \(\mathbb Z^{2d}\) and the circle is \(\mathbb R/\mathbb Z\): we have rescaled the lattice and the circle by \(2\pi\), so that the adjustment acquires the factor \(\tfrac{1}{2\pi}\).} Since \(\mathsf{t}\) vanishes on the Lie algebra of \(H\), on which \(G\) acts trivially, we have \(F=\mathrm{d}A\) and \(H=\mathrm{d}B-\kappa(A,F)\). The unit wall charge \(\chi\) is the identity on \(\pi_1(\mathfrak G)\cong\mathbb R\). In terms of the components \(a^i\) and \(\tilde a_i\), \(i\in\{1,\dotsc,d\}\), of \(A\), whose magnetic fluxes are quantised in units of \(2\pi\) like those of \(B\), the curvature \(\bar H=\chi(H)=H\) and the gauge transformations read as
\begin{equation}\label{eq:TDcurvature}
 \bar H=\mathrm{d}B-\frac{1}{2\pi}a^i\wedge\mathrm{d}\tilde a_i,\quad\delta a^i=\mathrm{d}\alpha^i,\quad\delta\tilde a_i=\mathrm{d}\tilde\alpha_i,\quad\delta B=\mathrm{d}\Lambda+\frac{1}{2\pi}\alpha^i\,\mathrm{d}\tilde a_i.
\end{equation}
Up to a redefinition of \(B\), this is the familiar structure of the Kalb--Ramond field strength in a toroidal compactification \cite{Maharana:1992my}, in which the \(a^i\) are the Kaluza--Klein gauge fields and the \(\tilde a_i\) are the gauge fields that arise from the Kalb--Ramond field with one leg along the torus. The symmetric part of the bilinear form \(\chi(\kappa(-,-))\) is the level shift \(P\) with
\begin{equation}\label{eq:TDlevelform}
 \operatorname{CS}_{P}(a,\tilde a)=\frac{1}{4\pi}\left(a^i\wedge\mathrm{d}\tilde a_i+\tilde a_i\wedge\mathrm{d}a^i\right),
\end{equation}
that is, the \(K\)-matrix \(\eta=(\begin{smallmatrix}0&1\\1&0\end{smallmatrix})\otimes\mathbb{1}_d\) of signature \((d,d)\). The antisymmetric part accounts for the difference between \(B\) and the two-form \(\bar B=B+\tfrac{1}{4\pi}a^i\wedge\tilde a_i\) of \eqref{eq:levelform}. A wall of charge \(q\) has the level shift \(q\eta\), which is an even symmetric bilinear form, in accordance with \eqref{eq:levelquantisation}.

We choose the bare level \(K_0=k_0\eta\) and the standard inner product in the kinetic term, so that the action \eqref{eq:actionsecondorder} reads as
\begin{equation}\label{eq:TDaction}
\begin{aligned}
 S[a,\tilde a,B]={}&-\frac{1}{2g^2}\int_M\bar H\wedge\star\bar H+\frac{\theta}{2\pi}\int_M\bar H\\
 &-\frac{1}{2e^2}\int_M\left(\mathrm{d}a^i\wedge\star\mathrm{d}a^i+\mathrm{d}\tilde a_i\wedge\star\mathrm{d}\tilde a_i\right)+\frac{k_0}{2\pi}\int_Ma^i\wedge\mathrm{d}\tilde a_i.
\end{aligned}
\end{equation}
In the sector with flux \(n\), the one-form gauge theory then has the \(K\)-matrix \(\ell(n)\eta\) with
\begin{equation}\label{eq:TDlevels}
 \ell(n)=k_0-n,
\end{equation}
which corresponds to the Chern--Simons term \(\tfrac{\ell(n)}{2\pi}a^i\wedge\mathrm{d}\tilde a_i\). For \(\ell(n)\neq0\), the sector flows to the \((\mathbb{Z}_{|\ell(n)|})^d\) gauge theory, cf.~\cref{ssec:interfaces}; for \(\ell(n)=0\), the gauge fields are massless. The order of the discrete gauge group is thus set by the flux of the two-form potential and selected by the theta angle.

A minimal wall of charge \(q\) separates the \((\mathbb{Z}_{|\ell|})^d\) gauge theory from the \((\mathbb{Z}_{|\ell-q|})^d\) gauge theory. Its worldsheet theory must carry the mixed anomaly \(q\eta\) between the two sets of \(\operatorname{U}(1)\) symmetries. Since \(\eta\) is indefinite, no chiral matter is needed. The construction of \cref{ssec:worldvolume}, applied to the maximal isotropic subgroup \(L\cong\operatorname{U}(1)^d\) of \(\pi_0(\mathcal G)\) that is parametrised by the \(\tilde\alpha_i\), yields \(d\) compact bosons \(\varphi^i\) with \(\delta\varphi^i=-\alpha^i\) and the action
\begin{equation}\label{eq:TDwall}
 W_\Sigma[\varphi;a,\tilde a]=-\frac{R^2}{4\pi}\int_\Sigma(\mathrm{d}\varphi^i+a^i)\wedge\star(\mathrm{d}\varphi^i+a^i)-\frac{q}{2\pi}\int_\Sigma\mathrm{d}\varphi^i\wedge\tilde a_i,
\end{equation}
where the coupling \(R\) is the radius of the bosons. By \eqref{eq:TDcurvature}, \(q\int_\Sigma B+W_\Sigma\) is gauge-invariant. The second term in \eqref{eq:TDwall} is what the dressed Wilson surface \eqref{eq:dressedsurface} provides: for a lift of the field on the wall with components \(\varphi^i\) and \(\tilde\varphi_i\), the two-form \(\bar B_g+P\mleft((\bar A^g)_{\mathfrak{l}},(\bar A^g)_{\mathfrak{p}}\mright)\) of the reduced model, cf.~\eqref{eq:reducedWZ}, is \(B+\tfrac{1}{2\pi}\varphi^i\,\mathrm{d}\tilde a_i\), which does not depend on the \(\tilde\varphi_i\) and which yields the coupling in \eqref{eq:TDwall} after an integration by parts. It is the minimal coupling built from the full bilinear form \(q\chi(\kappa(-,-))\) rather than from its symmetric part \(qP\), cf.~\cref{ssec:worldvolume}. The difference matters: since \(\eta\) has odd off-diagonal entries, the symmetric coupling would not be invariant under large gauge transformations for odd \(q\), whereas \(\chi(\kappa(\lambda,\mu))=\tfrac{1}{2\pi}\langle\mu,\lambda\rangle\in2\pi\mathbb{Z}\) for all \(\lambda,\mu\in(2\pi\mathbb{Z})^{2d}\), as \cref{prop:commutator} requires for Abelian \(H\). The shift symmetries of the bosons are gauged by the \(a^i\), and their winding currents couple to the \(\tilde a_i\): the anomaly of the wall is the familiar mixed anomaly between the momentum and winding symmetries of compact bosons. For \(q=1\), the action \eqref{eq:TDwall} has the form of the coupling of the worldsheet of a fundamental string to the gauge fields of a toroidal compactification, with the \(\varphi^i\) being the coordinates of the torus, as expected from the origin of \(\operatorname{TD}_d\) in T-duality \cite{Nikolaus:2018qop,Kim:2022opr}. The other evident maximal isotropic subgroup, which is parametrised by the \(\alpha^i\), leads to bosons that are charged under the \(\tilde a_i\); for \(q=1\), this is the T-dual description of the same worldsheet theory.

We comment on the infrared behaviour of these walls for \(d=1\), assuming \(\ell\notin\{0,q\}\). Both sides of the wall are then discrete gauge theories, for which gapped interfaces exist. Folding spacetime along the wall turns a gapped interface between the \(\mathbb{Z}_{|\ell|}\) and the \(\mathbb{Z}_{|\ell-q|}\) gauge theory into a gapped boundary condition of the gauge theory with gauge group \(\mathbb{Z}_{|\ell|}\times\mathbb{Z}_{|\ell-q|}\). Gapped boundary conditions of a gauge theory with finite gauge group are labelled by a subgroup \(D\) together with a class in \(\operatorname H^2(D;\operatorname{U}(1))\) \cite{Ostrik:2002ohv,Fuchs:2012dt,Fuchs:2013gha}. If \(\ell\) and \(q\) are coprime, then \(\mathbb{Z}_{|\ell|}\times\mathbb{Z}_{|\ell-q|}\cong\mathbb{Z}_{|\ell(\ell-q)|}\). Every subgroup \(D\) is then a product of subgroups of the two factors; since \(\operatorname H^2(D;\operatorname{U}(1))=0\), no class couples them. Hence, every gapped wall is a product of gapped boundary conditions for the two sides, which no line operator can cross. In particular, this holds for all walls of unit charge. We do not expect, however, that the wall \eqref{eq:TDwall} flows to one of these gapped walls by itself. The operators that could gap a compact boson are the exponentials of \(\varphi\) and of its dual. Here, they carry charges under \(a\) and \(\tilde a\), respectively, so that they can appear on the wall only at the endpoints of Wilson lines. In the absence of further ingredients, such as monopole operators of the bulk theory, the wall should therefore support a gapless compact boson, whose radius is renormalised by the coupling to the bulk gauge fields; we leave a detailed analysis for future work.

The T-duality 2-group also illustrates the equivariance \eqref{eq:equivariance} of the level shifts. The map \((a^i,\tilde a_i,B)\mapsto(a^i,-\tilde a_i,-B)\) is an adjustment-preserving automorphism of \(\operatorname{TD}_d\); it is the action of worldsheet parity on the fields of a toroidal compactification. It maps the level shift \(P\) to \(-P\) and accordingly the wall charge \(q\) to \(-q\). If it is gauged as in \cref{ssec:gauging}, there is no invariant distinction between the two orientations of a wall, as for the unoriented strings that arise when worldsheet parity is gauged in string theory.

\subsection{The doubled string 2-group}\label{ssec:doubled}

Our last example combines features of the previous two: a non-Abelian \(\pi_0(\mathcal G)\) with an indefinite level shift \(P\). Let \(G\) be as in \cref{ssec:string}, and consider the doubled string 2-group \(\mathcal G=\operatorname{String}_{(k,-k)}(G\times G)\), i.e.\ a 2-group with \(\pi_0(\mathcal G)=G\times G\) and \(\pi_1(\mathcal G)=\operatorname{U}(1)\) whose Postnikov class is \((k,-k)\in\operatorname H^4(\mathrm B(G\times G);\mathbb{Z})\cong\mathbb{Z}^2\).\footnote{Such a 2-group with an adjustment is provided by the evident generalisation of the loop model \cite{Baez:2005sn} to the group \(G\times G\) with the indefinite invariant form \(k(\langle-,-\rangle_1-\langle-,-\rangle_2)\); see also the existence criterion of \cite{LudewigWaldorf2025}.} The fields \((\bar A,\bar B)\) consist of two \(\mathfrak{g}\)-valued one-forms \(A_1\) and \(A_2\) and a two-form \(B\) with
\begin{equation}
 H=\mathrm{d}B-k\operatorname{CS}(A_1)+k\operatorname{CS}(A_2),
\end{equation}
so that \(P=k\left(\langle-,-\rangle_1-\langle-,-\rangle_2\right)\), where the subscripts refer to the two factors.

With the bare level \(K_0=k_0\left(\langle-,-\rangle_1-\langle-,-\rangle_2\right)\), the sector with flux \(n\) flows to the Chern--Simons theory
\begin{equation}\label{eq:doubledlevels}
 G_{\ell(n)}\times G_{-\ell(n)},\quad\ell(n)=k_0-kn.
\end{equation}
This doubled Chern--Simons theory is non-chiral; it is the Turaev--Viro theory \cite{Turaev:1992hq} of the fusion category of integrable representations of \(\hat{\mathfrak g}_{|\ell(n)|}\) \cite{Guan:2026zsk}. A minimal wall of charge \(q\) changes \(\ell\) by \(kq\). Its worldsheet theory must carry the anomaly \(qP\). The diagonal subgroup \(L\cong G\) of \(G\times G\) is isotropic with respect to this form; the construction of \cref{ssec:worldvolume} then yields a sigma model with target \((G\times G)/G\cong G\). In terms of the field \(u=g_1g_2^{-1}\), which transforms as \(u\mapsto a_1^{-1}ua_2\), it is the Wess--Zumino--Witten model at level \(|kq|\) whose left and right symmetries are gauged by \(A_1\) and \(A_2\), respectively. The anomalies of the two chiralities do not cancel each other because \(A_1\) and \(A_2\) are independent, but they are compensated by the inflow from the two factors of the bulk theory.

In the infrared, the discussion of \cref{ssec:interfaces} applies to each chirality separately; the natural candidate for the worldsheet theory is the coset model \eqref{eq:coset} with left- and right-movers paired diagonally. For \(G=\operatorname{SU}(2)\) and \(|kq|=1\), these are again the unitary minimal models, now with both chiralities. Precisely these cosets were put forward in \cite{Guan:2026zsk} as candidates for gapless interfaces between doubled \(\operatorname{SU}(2)\) Chern--Simons theories at adjacent levels, where the construction of the coupling to the two bulk theories was left open. Gapped interfaces also exist in this case, for instance products of gapped boundary conditions for the two sides. It was shown in \cite{Guan:2026zsk} that, under certain consistency conditions, a gapped interface between adjacent levels necessarily changes the labels of the line operators that cross it by a finite amount. Which of these possibilities the wall constructed here realises is a dynamical question, left for future work.

For \(G=\operatorname{SU}(2)\), there is an intriguing reinterpretation. Chern--Simons theory with gauge group \(\operatorname{SU}(2)\times\operatorname{SU}(2)\) at the levels \((\ell,-\ell)\) is the Chern--Simons formulation of Euclidean three-dimensional gravity with positive cosmological constant \cite{Witten:1988hc}, in which large \(\ell\) corresponds to a small cosmological constant in Planck units \cite{Guan:2026zsk}. From this perspective, the flux of the two-form potential sets the cosmological constant; the walls change it in discrete steps. This is the Brown--Teitelboim mechanism \cite{Brown:1988kg}, with the top-form field strength now being part of an adjusted connection. Domain walls across which a flux and, with it, the level jump are also familiar from string-theoretic models of three-dimensional gravity \cite{Maloney:2007ud}. However, the relation between Chern--Simons theory and quantum gravity is subtle \cite{Witten:2007kt,Yamazaki:2026hai}. It would be interesting to study how our walls appear in the metric formulation.

The doubled string 2-group illustrates the remaining points of \cref{sec:disconnected}. Let \(\sigma\) be the exchange of the two factors of \(G\times G\). It maps the level shift \(P\) to \(-P\). By \eqref{eq:equivariance}, it can thus only be gauged together with a charge conjugation, \(\sigma\acton q=-q\). The gauge 2-group then has \(\pi_0(\mathcal G)=(G\times G)\rtimes\mathbb{Z}_2\), where \(\sigma\) acts on \(\pi_1(\mathcal G)=\operatorname{U}(1)\) by inversion. It admits an adjustment by the results of \cref{app:existence}. The action is invariant under \(\sigma\) for \(\theta=0\) and \(k_0=0\).\footnote{For even \(k\) and a bare level of the form above, it is also invariant for \(\theta=\pi\) and \(k_0=\tfrac k2\), up to the identification \eqref{eq:periodicity}. The exchange then identifies the fluxes \(n\) and \(1-n\), so that it is broken in every sector; a vortex of \(\sigma\) is always attached to a wall of odd charge.} The fluxes \(n\) and \(-n\) are then identified.
\begin{itemize}
    \item In the \(n=0\) sector, the gauge group is all of \((G\times G)\rtimes\mathbb{Z}_2\); the bare level can contain a twist in \(\operatorname H^3(\mathbb Z_2;\operatorname U(1))\cong\mathbb Z_2\), which is not visible in the other sectors. Since both effective levels vanish, the gauge fields of \(G\times G\) are those of pure Yang--Mills theory, which is expected to confine; what remains at low energies is a \(\mathbb Z_2\) gauge theory for \(\sigma\), namely the toric code or, for the non-trivial twist, the double semion model.
    \item In the \(n\neq0\) sectors, the gauge group is broken to \(G\times G\), and we obtain the doubled Chern--Simons theories \eqref{eq:doubledlevels} with \(\ell=-kn\). The exchange \(\sigma\) reverses the sign of \(\ell\). By itself, it is therefore not a global symmetry of any of these theories; it becomes one only in combination with a reversal of the orientation. It can be gauged nevertheless because the effective level is dynamical: the two-form potential compensates the change of sign.
\end{itemize}
Finally, a vortex around which the two factors are exchanged is unconfined only in the \(n=0\) sector. In the sector with flux \(n\), it bounds an intra-sector wall of charge \(\pm2n\) by \eqref{eq:vortexwall}, across which the two effective levels are exchanged. With the boundary condition of \cref{ssec:vortexend}, the field on the wall commutes with \(\sigma\) at a vortex with holonomy \(\sigma\), i.e.\ \(g_1=g_2\) and hence \(u=1\), which is compatible with the reduction to \(u\) because the diagonal subgroup \(L\) commutes with \(\sigma\); this boundary condition of the Wess--Zumino--Witten model reflects the currents of one chirality into those of the other and preserves the diagonal subgroup, which is the gauge group at the vortex. A general holonomy that exchanges the two factors is conjugate to \((w,1)\sigma\in(G\times G)\rtimes\mathbb Z_2\) for some \(w\in G\). In a gauge in which the fields are glued across the cut by \((w,1)\sigma\), the boundary condition is again \(u=1\); the gauge group at the vortex is the diagonal copy of the centraliser of \(w\), to which the redundancy \(g\mapsto g(h,h)\) is restricted on \(\gamma\). Explicitly, for the holonomy \(\sigma\), if \(\sigma\) acts across the cut as \((A_1,A_2,B)\mapsto(A_2,A_1,-B)\) without a further shift of \(B\), the line term in \eqref{eq:vortexaction} is absent for a lift that commutes with \(\sigma\) on \(\gamma\), and the identity reads
\begin{equation}
    n\int_{M_{\mathrm c}}H+2n\int_\Sigma B_g=-kn\int_{M_{\mathrm c}}\left(\operatorname{CS}\mleft(A_1^{\tilde g_1}\mright)-\operatorname{CS}\mleft(A_2^{\tilde g_2}\mright)\right),
\end{equation}
where \((\tilde g_1,\tilde g_2)\) restricts to \((g_1,g_2)\) on \(\Sigma_+\) and to \((g_2,g_1)\) on \(\Sigma_-\). After the addition of the local term of \eqref{eq:reducedWZ}, the right-hand side depends on \(g\) only through \(u\). Since \(u=1\) on the vortex, \(u\) descends to the closed surface obtained from \(\Sigma\) by collapsing its boundary; its Wess--Zumino term at level \(kq=2kn\) is therefore well-defined modulo \(2\pi\), as for a brane on the identity of the group \cite{Alekseev:1998mc}. For \(\theta=0\) and \(k_0=0\), a wall between the fluxes \(n\) and \(-n\) can thus end, at least classically, whereas all other walls, in particular all walls of odd charge, remain topologically protected.

\section*{AI usage statement}
The author used large language models (LLMs) as an aid in developing and checking some of the proofs and calculations and in improving the clarity of the exposition. He verified every LLM-assisted argument, revised the final text, and takes full responsibility for the contents of the manuscript.

\appendix

\section{Quantisation of the level shifts}\label{app:adjustments}
This appendix proves the quantisation condition \eqref{eq:levelquantisation} for the level shifts and a technical generalisation thereof.

\begin{proposition}\label{prop:commutator}
Let \(\chi\) be a wall charge that satisfies \eqref{eq:chargequantisation}, and let \(\rho_\chi\) be the character of \(\pi_1(\mathcal G)_0\) defined by \(\rho_\chi(\exp(y))=\exp(\mathrm{i}\chi(y))\). Let \(x,v\in\mathfrak{g}\) commute and satisfy \(\exp(x)=\mathsf{t}(h_x)\) and \(\exp(v)=\mathsf{t}(h_v)\) for some \(h_x,h_v\in H\). Then
\begin{equation}\label{eq:commutator}
    \exp\mleft(\mathrm{i}\chi(\kappa(v,x))\mright)=\rho_\chi\mleft(h_vh_xh_v^{-1}h_x^{-1}\mright).
\end{equation}
In particular, \(\chi(\kappa(v,x))\in2\pi\mathbb{Z}\) if \(h_x\) and \(h_v\) commute.
\end{proposition}

\begin{proof}
It suffices to show that
\begin{equation}\label{eq:app_commutator}
 \exp\mleft(\kappa(\exp(v),x)\mright)=h_vh_xh_v^{-1}h_x^{-1}\quad\text{and}\quad\chi\mleft(\kappa(\exp(v),x)\mright)=\chi\mleft(\kappa(v,x)\mright),
\end{equation}
where \(\kappa(\exp(v),x)\in\pi_1(\mathfrak G)\).

For the first statement, consider the curve
\begin{equation}
 c(s)\coloneqq h_v\left(\exp(sx)\acton h_v^{-1}\right)
\end{equation}
in \(H\). By \eqref{eq:crossedmodule-equivariance}, \(\mathsf{t}(c(s))=\exp(v)\exp(sx)\exp(-v)\exp(-sx)=1\), so that \(c\) takes values in \(\pi_1(\mathcal G)\) and, since \(c(0)=1\), in its identity component. We have \(c(s+u)=c(s)(\exp(sx)\acton c(u))=c(s)c(u)\) because the identity component of \(G\) acts trivially on \(\pi_1(\mathcal G)\), cf.~\cref{ssec:adjusted}. Hence, \(c(s)=\exp(sy)\) with \(y\coloneqq\dot c(0)\in\pi_1(\mathfrak G)\). By the first axiom in \eqref{eq:adjustment}, \(y=\kappa(\exp(v),x)\); by the Peiffer identity \eqref{eq:peiffer}, \(c(1)=h_v(\mathsf{t}(h_x)\acton h_v^{-1})=h_vh_xh_v^{-1}h_x^{-1}\).

For the second statement, let \(f(s)\coloneqq\kappa(\exp(sv),x)\). Since \(x\) and \(v\) commute, the second axiom in \eqref{eq:adjustment} with \(g'=\exp(\epsilon v)\) and \(g=\exp(sv)\) yields, to first order in \(\epsilon\),
\begin{equation}
 \dot f(s)=v\acton f(s)+\kappa\mleft(v,x-\mathsf{t}(f(s))\mright).
\end{equation}
We apply \(\chi\) and use the invariance of \(\chi\) in the form \(\chi(v\acton f)=\chi(\kappa(v,\mathsf{t}(f)))\), after which the terms containing \(f\) cancel and \(\chi(\dot f(s))=\chi(\kappa(v,x))\). Since \(f(0)=0\) by the first axiom in \eqref{eq:adjustment} with \(h=1\), the claim follows by integration.
\end{proof}

The lifts \(h_x\) and \(h_v\) are unique up to elements of \(\pi_1(\mathcal G)\), which is central in \(H\), so that their commutator does not depend on the choice.

\begin{corollary}\label{cor:quantisation}
Let \(\chi\) be a wall charge that satisfies \eqref{eq:chargequantisation}. Then \(P_\chi(\lambda,\lambda)\in2\pi\mathbb{Z}\) for all \(\lambda\in\pi_0(\mathfrak G)\) with \(\exp(\lambda)=1\) in \(\pi_0(\mathcal G)\).
\end{corollary}

\begin{proof}
Every such \(\lambda\) is the image of some \(x\in\mathfrak{g}\) with \(\exp(x)=\mathsf{t}(h_x)\) for some \(h_x\in H\). Since \(h_x\) commutes with itself, \eqref{eq:app_commutator} with \(v=x\) and \(h_v=h_x\) yields \(\kappa(\exp(x),x)\in\Pi\) and \(\chi(\kappa(\exp(x),x))=P_\chi(x,x)\), which equals \(P_\chi(\lambda,\lambda)\) because \(P_\chi\) descends to \(\pi_0(\mathfrak G)\).
\end{proof}

\section{Existence and uniqueness of adjustments}\label{app:assumptions}\label{app:existence}
This appendix shows that a strict 2-group \(\mathcal G\) with compact \(\pi_0(\mathcal G)\) admits an adjustment if and only if the identity component of \(G\) acts trivially on \(\pi_1(\mathcal G)\) and that the adjustment is then essentially unique, extending the result of \cite{Tellez-Dominguez:2023wwr}, which further assumed that all of \(\pi_0(\mathcal G)\) acts trivially on \(\pi_1(\mathcal G)\).

Let \(G^\circ\subseteq G\) be the preimage of the identity component of \(\pi_0(\mathcal G)\), and let \(\mathcal G^\circ\coloneqq(H\xrightarrow{\mathsf{t}}G^\circ)\) be the \emph{connected part} of \(\mathcal G\), so that \(\pi_0(\mathcal G^\circ)\) is the identity component of \(\pi_0(\mathcal G)\) and \(\pi_1(\mathcal G^\circ)=\pi_1(\mathcal G)\). The connected part can only admit an adjustment if the identity component of \(G\) acts trivially on \(\pi_1(\mathcal G)\), i.e.\ if \(\mathcal G^\circ\) is central \cite[rem.~2.2]{LudewigWaldorf2025}. For compact \(\pi_0(\mathcal G)\), this is also sufficient, and the adjustment is then essentially unique, by the results of \cite{Tellez-Dominguez:2023wwr} on multiplicative gerbes.\footnote{A multiplicative gerbe over a compact group admits a connective structure, which is unique up to isomorphism \cite[prop.~3.2 and cor.~3.6]{Tellez-Dominguez:2023wwr}. For the multiplicative gerbe defined by a central crossed module, connective structures are equivalent to adjustments that are adapted to a splitting of \(\mathfrak h\) \cite[prop.~3.9]{Tellez-Dominguez:2023wwr}. For crossed modules of Lie algebras, the uniqueness of adjustments up to weak isomorphisms was shown in \cite[prop.~2.15]{Rist:2022hci}.}

We now assume that \(\mathcal G^\circ\) admits an adjustment \(\kappa^\circ\) and ask to what extent \(\kappa^\circ\) extends to the rest of \(\mathcal G\). The further components of \(\pi_0(\mathcal G)\) can act non-trivially on \(\pi_1(\mathcal G)\), so that they could obstruct the extension or lead to additional choices. For compact \(\pi_0(\mathcal G)\), neither is the case.

\begin{proposition}\label{prop:extension}
Let \(\pi_0(\mathcal G)\) be compact, let \(\kappa^\circ\) be an adjustment of \(\mathcal G^\circ\), and let \(R\) be a representation of \(\pi_0(\mathcal G)\) on \(\mathfrak g\) that reduces to the adjoint action on \(\pi_0(\mathfrak G)\) and whose restriction to \(\pi_0(\mathcal G^\circ)\) is the representation \eqref{eq:twoactions} induced by \(\kappa^\circ\). Then \(\kappa^\circ\) extends to an adjustment of \(\mathcal G\) that induces \(R\). Any two adjustments \(\kappa\) and \(\kappa'\) of \(\mathcal G\) that induce \(R\) are related by
\begin{equation}\label{eq:redefinition}
    \kappa'(g,v)=\kappa(g,v)+g\acton\psi(v)-\psi(R_gv)
\end{equation}
for some linear map \(\psi\colon\mathfrak g\to\pi_1(\mathfrak G)\).
\end{proposition}

\begin{proof}
We first extend \(\kappa^\circ\) to a map that need not satisfy the second axiom in \eqref{eq:adjustment} and then correct it. We choose a representative \(d\in G\) for each of the finitely many components of \(\pi_0(\mathcal G)\) and a linear map \(\kappa_1(d,-)\colon\mathfrak g\to\mathfrak h\) with \(\mathsf t(\kappa_1(d,v))=dvd^{-1}-R_dv\), which exists because the right-hand side lies in \(\mathsf t(\mathfrak h)\). For the identity component, we take \(d=1\) and \(\kappa_1(1,-)=0\). Then
\begin{equation}\label{eq:app_kappa1}
    \kappa_1(dg,v)\coloneqq d\acton\kappa^\circ(g,v)+\kappa_1(d,R_gv)\quad\text{for}\quad g\in G^\circ
\end{equation}
defines an extension of \(\kappa^\circ\) to \(G\) with \(\mathsf t(\kappa_1(g,v))=gvg^{-1}-R_gv\) for all \(g\in G\). The failure of the second axiom is measured by
\begin{equation}
    \zeta(g',g)(v)\coloneqq\kappa_1(g'g,v)-g'\acton\kappa_1(g,v)-\kappa_1(g',R_gv),
\end{equation}
which takes values in \(\pi_1(\mathfrak G)\) and vanishes for \(g\in G^\circ\). A direct computation shows that
\begin{equation}\label{eq:app_zeta}
    g''\acton\zeta(g',g)(v)-\zeta(g''g',g)(v)+\zeta(g'',g'g)(v)-\zeta(g'',g')(R_gv)=0,
\end{equation}
and that \(\zeta\) depends on its arguments only through their images in \(\pi_0(\mathcal G)\).\footnote{For the second argument, this follows from \eqref{eq:app_zeta} with \(g\in\mathsf t(H)\). For the first argument, \eqref{eq:app_zeta} with \(g'=\mathsf t(h)\) reduces the claim to \(\zeta(\mathsf t(h),g)=0\), which follows from \(\mathsf t(h)g=g\mathsf t(g^{-1}\acton h)\) and the relations \(g\acton\kappa^\circ(\mathsf t(g^{-1}\acton h),v)=\kappa^\circ(\mathsf t(h),gvg^{-1})\) and \(\kappa^\circ(\mathsf t(h),\mathsf t(y))=hyh^{-1}-y\), which are consequences of the first axiom in \eqref{eq:adjustment} and of \eqref{eq:crossedmodule}.} Hence, \(\zeta\) is a 2-cocycle of the compact group \(\pi_0(\mathcal G)\) with values in the linear maps \(\mathfrak g\to\pi_1(\mathfrak G)\). Such a cocycle is a coboundary. We obtain a primitive by averaging: with the normalised Haar measure \(\mathrm dk\) on \(\pi_0(\mathcal G)\), we set
\begin{equation}\label{eq:app_average}
    \kappa(g,v)\coloneqq\kappa_1(g,v)+\int_{\pi_0(\mathcal G)}\mathrm{d}k\,k^{-1}\acton\zeta(k,g)(v).
\end{equation}
Acting with \((g'')^{-1}\) on \eqref{eq:app_zeta} and integrating over \(g''\), we find that \(\kappa\) satisfies the second axiom; it induces \(R\) because the integral takes values in \(\pi_1(\mathfrak G)\). Since the integral vanishes for \(g\in G^\circ\), \(\kappa\) restricts to \(\kappa^\circ\) and therefore also satisfies the first axiom.

For uniqueness, let \(\kappa\) and \(\kappa'\) be two adjustments of \(\mathcal G\) that induce \(R\). The difference \(\delta\coloneqq\kappa'-\kappa\) then takes values in \(\pi_1(\mathfrak G)\). By the axioms \eqref{eq:adjustment}, it depends on \(g\) only through its image in \(\pi_0(\mathcal G)\) and satisfies \(\delta(g'g,v)=g'\acton\delta(g,v)+\delta(g',R_gv)\). Replacing \(v\) by \(R_g^{-1}v\) and averaging over \(g\), we obtain \eqref{eq:redefinition} with \(\psi(v)\coloneqq-\int_{\pi_0(\mathcal G)}\mathrm{d}k\,\delta(k,R_k^{-1}v)\).
\end{proof}

Every adjustment of \(\mathcal G\) that extends \(\kappa^\circ\) induces a representation \(R\) as in \cref{prop:extension}, so that the existence of \(R\) is necessary; it can always be achieved by a suitable choice of \(\kappa^\circ\).\footnote{Let \(p\colon\mathfrak g\to\pi_0(\mathfrak G)\) be the projection, let \(\sigma\) be a linear right inverse of \(\mathsf t\colon\mathfrak h\to\mathsf t(\mathfrak h)\), and let \(s\colon\pi_0(\mathfrak G)\to\mathfrak g\) be a linear right inverse of \(p\) that intertwines the adjoint action of \(\pi_0(\mathcal G^\circ)\) on \(\pi_0(\mathfrak G)\) with the representation \eqref{eq:twoactions} of \(\kappa^\circ\) on \(\mathfrak g\), which exists by averaging over the compact group \(\pi_0(\mathcal G^\circ)\). Then \((g,v)\mapsto\kappa^\circ(g,s(p(v)))+g\acton\sigma(w)-\sigma(w)\) with \(w\coloneqq v-s(p(v))\) is an adjustment of \(\mathcal G^\circ\). It induces the representation \(v\mapsto w+s(\operatorname{Ad}_gp(v))\), which is defined for all \(g\in\pi_0(\mathcal G)\). For infinite-dimensional Lie groups, the existence of continuous maps \(s\) and \(\sigma\) is an additional assumption, which holds for the loop models of \cref{sec:examples}. For a given \(\kappa^\circ\), the representation \(R\) need not exist: for the crossed module \((V\hookrightarrow K\times V)\) of a vector space \(V\) and a compact group \(K\) with trivial action, \(\kappa((c,u),(x,w))=w-\rho(c)w\) is an adjustment for every representation \(\rho\) of \(K\) on \(V\); a representation of the identity component of \(K\) need not extend to \(K\).} In particular, \(\mathcal G\) admits an adjustment if and only if its connected part does. The relation \eqref{eq:redefinition} is precisely the change of the adjustment under the field redefinition \(B\mapsto B+\psi(F)\), which does not affect \(F\). The remaining freedom, the choice of \(R\), only concerns the components of \(F\) along \(\mathsf t(\mathfrak h)\), which are massive or auxiliary in the theories of \cref{sec:levelchange}.

\section{Global formulation}\label{app:global}
This appendix defines the action of \cref{ssec:components} globally, shows that its flux term is a Chern--Simons term, and determines the reductions of the worldsheet theories of \cref{ssec:worldvolume} to smaller targets. Throughout, \(\mathcal G\) is smoothly separable \cite[\S2.1]{LudewigWaldorf2025}, which holds for all 2-groups discussed here, \(\pi_0(\mathcal G)\) and \(\pi_1(\mathcal G)\) are compact, \(M\) is closed, connected, and oriented, and the representation \eqref{eq:twoactions} on \(\mathfrak g\) is trivial on \(\mathsf t(\mathfrak h)\) and preserves a complement of it, which can be achieved as in \cref{app:existence}. The representation \(\acton_\kappa\) on \(\mathfrak h\) is then trivial on the invariant complement \(\mathfrak m\) of \cref{ssec:fluxsectors}, so that the adjustment induced on each central quotient \(\mathcal G_q\) below is an adjustment that is adapted to a splitting \cite{LudewigWaldorf2025,Waldorf2026}. We also take each \(\mathcal G_q\) to be smoothly separable.

A field configuration is a principal \(\mathcal G\)-2-bundle with adjusted connection \cite{Rist:2022hci}. On the patches \(U_i\) of a good cover of \(M\), it consists of connections \((A_i,B_i)\). On \(U_i\cap U_j\), the connection \((A_j,B_j)\) is obtained from \((A_i,B_i)\) by a transformation \eqref{eq:finitegauge} with parameter \(g_{ij}\colon U_i\cap U_j\to G\), followed by the transformation
\begin{align}\label{eq:finitelambda}
    A&\mapsto A-\mathsf t(\Lambda),&
    B&\mapsto B+\mathrm d\Lambda+A\acton\Lambda-\tfrac12[\Lambda,\Lambda]
\end{align}
with parameter \(\Lambda=\Lambda_{ij}\in\Omega^1(U_i\cap U_j,\mathfrak h)\), which leaves both curvatures invariant. On triple overlaps, \(g_{ik}=\mathsf t(h_{ijk})g_{ij}g_{jk}\) for functions \(h_{ijk}\) with values in \(H\); see \cite{Rist:2022hci,Borsten:2024gox} for the complete cocycle conditions. For a central crossed module, such cocycles classify the bundle gerbes with adjusted connection of \cite[thm.~4.1.3]{Waldorf2026}, which we use in the proof of \cref{prop:fluxterm}.

The \(g_{ij}\) define a principal \(\pi_0(\mathcal G)\)-bundle \(\mathcal P\), on which \(\bar A\) is a connection. Since the identity component of \(\pi_0(\mathcal G)\) acts trivially on \(\pi_1(\mathfrak G)\), the associated vector bundle \(E\coloneqq\mathcal P\times_{\pi_0(\mathcal G)}\pi_1(\mathfrak G)\) is flat. By \eqref{eq:curvaturetrafo}, the \(\bar H^a\) are the components of a three-form with values in \(E\) because \(\mathfrak m\) is invariant. Accordingly, the fluxes \(n_a\) are the components of a section \(n\) of the dual bundle \(E^*\), so that the term \(n_a\bar H^a\) and with it the action \eqref{eq:action} are globally defined. Here, we set \(\tau=0\) in \eqref{eq:shiftedparameters} as in \crefrange{ssec:components}{ssec:vortexend}, so that the \(\theta_a\) and \(K_0\) are invariant under \(\pi_0(\mathcal G)\) like the couplings \((g^2)^{ab}\). The Chern--Simons term is the action \(S_{\mathsf k_0}[\mathcal P,\bar A]\) of a class \(\mathsf k_0\in\operatorname H^4(\mathrm B\pi_0(\mathcal G);\mathbb Z)\) that refines \(K_0\) \cite{Dijkgraaf:1989pz}; in general, \(S_{\mathsf k}\) denotes the Chern--Simons action of a class \(\mathsf k\). For \(\tau\neq0\), the local Lagrangians on overlapping patches differ by the exact terms \(\tau(d)_a\,\mathrm d\bar B^a\), so that the action requires transition terms analogous to \(A^*\theta\mathbin\smile B\) in \eqref{eq:twogroupaction}. We do not construct them; \cref{ssec:shifted} instead defines the theory sector by sector.

\begin{proposition}\label{prop:fluxterm}
Let \(q\) be a character of \(\pi_1(\mathcal G)\), and let a reduction of \(\mathcal P\) to a principal \(\operatorname{Stab}(q)\)-bundle \(\mathcal P_q\) be given, so that \(q_a\bar H^a\) is a globally defined three-form. Then
\begin{equation}\label{eq:fluxterm}
    \exp\mleft(\mathrm i\int_Mq_a\bar H^a\mright)=\exp\mleft(-\mathrm iS_{q(\beta)}[\mathcal P_q,\bar A]\mright).
\end{equation}
\end{proposition}

\begin{proof}
First, let \(G_q\subseteq G\) be the preimage of \(\operatorname{Stab}(q)\). Since \(q\) is invariant under \(\operatorname{Stab}(q)\), the quotient \(\mathcal G_q\coloneqq(H/\ker q\xrightarrow{\mathsf t}G_q)\) is a central crossed module with \(\pi_0(\mathcal G_q)=\operatorname{Stab}(q)\) and \(\pi_1(\mathcal G_q)\cong q(\pi_1(\mathcal G))\subseteq\operatorname U(1)\). Its Postnikov class is \(q(\beta)\), whose image in real cohomology is represented by \(q_aP^a\), cf.~\cref{ssec:levelforms}. The adjustment descends to \(\mathcal G_q\).

Second, the 2-bundle with its connection, reduced along \(\mathcal P_q\), pushes forward to \(\mathcal G_q\): we apply the quotient map \(H\to H/\ker q\) to \(B_i\), \(\Lambda_{ij}\), and \(h_{ijk}\), cf.~\cite[\S4.4]{Waldorf2026} for central crossed modules; this does not change the three-form \(q_a\bar H^a\). Let \(\sigma\colon\mathsf t(\mathfrak h)\to\mathfrak m\) be the inverse of the restriction of \(\mathsf t\) to \(\mathfrak m\), and let \(F_{\mathsf t(\mathfrak h)}\) be the component of \(F\) along \(\mathsf t(\mathfrak h)\). The shift \(B\mapsto B-\sigma(F_{\mathsf t(\mathfrak h)})\) is compatible with the transition functions: \(F_{\mathsf t(\mathfrak h)}\) agrees on overlaps because \(\acton_\kappa\) is trivial on \(\mathsf t(\mathfrak h)\) and preserves its complement; \(\sigma(F_{\mathsf t(\mathfrak h)})\) is then invariant because \(\acton_\kappa\) is trivial on \(\mathfrak m\). Since the \(\chi^a\) vanish on \(\mathfrak m\), it leaves \(q_a\bar H^a\) unchanged; it removes \(F_{\mathsf t(\mathfrak h)}\), so that the connection is adapted \cite[rem.~2.3.4]{Waldorf2026}.

Third, if not all \(q_a\) vanish, then \(\pi_1(\mathcal G_q)\cong\operatorname U(1)\). Such a connection for \(\mathcal G_q\) is the same as the connection \(\bar A\) on \(\mathcal P_q\) together with a trivialisation of the Chern--Simons 2-gerbe of \(q(\beta)\) with connection \cite{Tellez-Dominguez:2023wwr}, \cite[thm.~6.2.3]{Waldorf2026}. In our conventions, the three-form of this trivialisation is \(-q_a\bar H^a\).\footnote{The two-form of \cite{Waldorf2026} is \(-B\), so that its adjusted curvature, which is the covariant derivative of the trivialisation by \cite[thm.~6.2.3]{Waldorf2026}, is \(-H\). Our three-forms are \(2\pi\) times those of \cite{Waldorf2010}.} The holonomy of the 2-gerbe around \(M\) is \(\exp(\mathrm iS_{q(\beta)}[\mathcal P_q,\bar A])\): this is \cite[prop.~4.13]{Waldorf2010} if \(\mathcal P_q\) has a section or bounds and the definition of the Chern--Simons action of the class \(q(\beta)\) in general \cite[\S4.2]{Waldorf2010}. By definition \cite[eq.~(53)]{Waldorf2010}, it is the exponentiated integral of the three-form of any trivialisation. If all \(q_a\) vanish, the left-hand side of \eqref{eq:fluxterm} is \(1\), and \(\exp(\mathrm iS_{q(\beta)}[\mathcal P_q,\bar A])\) is the evaluation on \(M\) of the obstruction to lifting \(\mathcal P_q\) to a principal \(\mathcal G_q\)-2-bundle, which is trivial because such a lift exists.
\end{proof}

We turn to the worldsheet theories of \cref{ssec:worldvolume}, where the dressed Wilson surface \(\mathcal W_q[s]\) of a section \(s\) of \(\mathcal P\) over \(\Sigma\) is defined. Let the structure group of \(\mathcal P\) lie in \(\operatorname{Stab}(q)\). A change of section \(s\mapsto su\) by a function \(u\) on \(\Sigma\) with values in the structure group then multiplies \(\mathcal W_q[s]\) by the gauged Wess--Zumino term of \(u\) that is defined by the multiplicative gerbe of \(q(\beta)\), cf.~\cref{ssec:interfaces}.

\begin{proposition}\label{prop:reduced}
Let \(D\subseteq\operatorname{Stab}(q)\) and \(L\subseteq D\) be closed subgroups. If \(q(\beta)\) vanishes upon restriction to \(\operatorname H^4(\mathrm BL;\mathbb Z)\), then, whenever \(\mathcal P\) is reduced to \(D\), the addition of a local term turns the dressed Wilson surface \(\mathcal W_q[s]\) into a functional of the sections of \(\mathcal P/L\) over \(\Sigma\). This functional is unique up to gauge-invariant local terms and up to the theta angles and discrete torsion for \(L\), i.e.\ a class in \(\operatorname H^2(\mathrm BL;\operatorname U(1))\).
\end{proposition}

\begin{proof}
The image of the restriction of \(q(\beta)\) in \(\operatorname H^4(\mathrm BL;\mathbb R)\) is represented by the restriction of \(q_aP^a\) to the Lie algebra \(\mathfrak l\) of \(L\), so that \(\mathfrak l\) is isotropic. Let \(\mathfrak p\) be a complement of \(\mathfrak l\) in \(\pi_0(\mathfrak G)\) that is invariant under the adjoint action of \(L\). As in \eqref{eq:reducedWZ}, we multiply \(\mathcal W_q[s]\) by \(\exp\mleft(\mathrm iq_a\int_\Sigma P^a\mleft((\bar A^s)_{\mathfrak l},(\bar A^s)_{\mathfrak p}\mright)\mright)\). Under \(s\mapsto su\) with \(u\colon\Sigma\to L\), the product changes only by the Wess--Zumino term of \(u\), i.e.\ by the holonomy of the multiplicative gerbe of \(q(\beta)\) restricted to \(L\). Since \(\mathfrak l\) is isotropic, both the curvature of this gerbe and the two-form of its multiplicative structure vanish. Such multiplicative gerbes over \(L\) are classified by \(\operatorname H^3(\mathrm BL;\operatorname U(1))\) \cite[prop.~3.5]{Waldorf2010}, which is the torsion subgroup of \(\operatorname H^4(\mathrm BL;\mathbb Z)\) because \(L\) is compact; the class of the gerbe at hand is the restriction of \(q(\beta)\). Since it vanishes, a flat trivialisation of the gerbe that is compatible with its multiplicative structure makes the product invariant under \(s\mapsto su\) for all \(u\colon\Sigma\to L\) and, applied to local lifts, defines the functional on all sections of \(\mathcal P/L\). Two such trivialisations differ by a flat multiplicative line bundle over \(L\), i.e.\ by a class in \(\operatorname H^2(\mathrm BL;\operatorname U(1))=\hom(\operatorname H_2(\mathrm BL;\mathbb Z),\operatorname U(1))\), again by \cite[prop.~3.5]{Waldorf2010}, which is a theta angle or a discrete torsion for the principal \(L\)-bundle that the section defines over \(\Sigma\).
\end{proof}

\bibliographystyle{unsrturl}
\bibliography{walls}

\end{document}